\documentclass[trackchanges]{aastex701}

\usepackage[T1]{fontenc}
\usepackage{ae,aecompl}
\usepackage{bm}
\usepackage{graphicx}	
\usepackage{amssymb}	
\usepackage{braket,physics}
\usepackage{amsmath}	
\newcommand{\appropto}{\mathrel{\vcenter{
  \offinterlineskip\halign{\hfil$##$\cr
    \propto\cr\noalign{\kern2pt}\sim\cr\noalign{\kern-2pt}}}}}

\begin{document}

\title{A Relativistic Velocity Aberration-Free Window into Measuring Gravitational Waves with Astrometry}

\author{Christopher Anderson}
\altaffiliation{Jet Propulsion Laboratory, California Institute of Technology, 4800 Oak Grove Dr., Pasadena, CA 91011, USA}
\affiliation{California Institute of Technology, 1200 California Blvd., Pasadena, CA 91125, USA}
\email[show]{christoa@caltech.edu}  

\author{Tzu-Ching Chang} 
\altaffiliation{California Institute of Technology, 1200 California Blvd., Pasadena, CA 91125, USA}
\affiliation{Jet Propulsion Laboratory, California Institute of Technology, 4800 Oak Grove Dr., Pasadena, CA 91011, USA}
\email{tzu-ching.chang@jpl.nasa.gov} 

\author{Kris Pardo}
\affiliation{University of Southern California, Los Angeles, CA 90089, USA}
\email{kmpardo@usc.edu} 

\begin{abstract}
Many modern photometric space telescopes, such as the \textit{Nancy Grace Roman Space Telescope}, the \textit{Kepler Space Telescope}, and \textit{Gaia}, repeatedly measure(d) the angular positions of millions of stars over multi-year missions with sampling cadences ranging from a few minutes to about a month, achieving $\sim$milli-arcsecond precision per sample per star. This raises the exciting possibility of astrometric gravitational wave (GW) detection at frequencies complementary to Pulsar Timing Arrays and laser interferometric detectors like LIGO, Virgo, KAGRA, and LISA. This paper develops a formalism for measuring gravitational waves with relative astrometry for fixed-field observations in the presence of the two leading systematic uncertainties: (1) uncertain absolute pointing direction and (2) relativistic aberration due to orbital velocity, which together are known as differential velocity aberration (DVA). We derive two spatial DVA-free modes that are sensitive to gravitational waves and insensitive to DVA. We demonstrate that, given a sufficiently accurate focal plane model, and assuming that any un-calibrated time-dependent fluctuations in the optics and focal plane couple minimally to the DVA-free modes, these modes cut through the $\sim10$ order-of-magnitude difference between the DVA systematic and the GW signal to place un-biased constraints on the amplitude of gravitational waves. This enables near-optimal GW constraints without requiring otherwise unrealistically precise modeling or measurement of orbital velocity and telescope pointing. Strain sensitivity curves, applicable to any general fixed-field astrometric observations, are presented. We also present simulations of observations applied to the Galactic Bulge Time Domain Survey (GBTDS) of the \textit{Nancy Grace Roman Space Telescope}. Though this paper focuses on the stochastic gravitational wave background (GWB), this technique is equally applicable to searches for single gravitational wave sources. 
\end{abstract}

\keywords{\uat{Cosmology}{343} --- \uat{Astrometry}{80}--- \uat{Gravitational wave astronomy}{675}}


\section{Introduction} 
Gravitational waves propagating at the speed of light have been predicted since the initial publication of Einstein's field equations of general relativity \citep{1916SPAW.......688E, 1918SPAW.......154E, Eddington:1922ds}. These waves famously have an extremely small magnitude, due to the weakness of the gravitational force, and are sourced by the second time derivative of the mass quadrupole moment. Consequently, only extreme astrophysical environments, with large masses moving at high velocities, can produce a potentially measurable (but still very small) signal at Earth. A natural such system, and the only kind to be definitively detected to date, is an orbiting binary system consisting of two stars and/or black holes. The first indirect measurement of gravitational waves in a binary system was made in 1974, by analyzing the changing arrival intervals of pulses from the Hulse–Taylor pulsar \citep{1975ApJ...195L..51H}. These were used to infer that the pulsar was in a binary orbit with another star (which turned out to be a neutron star). The orbital period was found to be slowly decaying, with a rate closely matching the predicted rate of energy loss to gravitational waves. This discovery earned Hulse and Taylor a Nobel prize. Four decades later, the first direct detection of gravitational waves was made by the Laser Interferometer Gravitational-Wave Observatory (LIGO) \citep{LIGOScientific:2014pky}, when it measured the strain at Earth from gravitational waves emitted by a pair of extra-Galactic in-spiraling $\sim30\,\mathrm{M_\odot}$ black holes in a binary orbit and their subsequent coalescence into a single black hole \citep{LIGOScientific:2016aoc}. Since then, the LVK collaboration of ground-based laser interferometric detectors, comprising the American LIGO, European Virgo \citep{VIRGO:2014yos}, and Japanese KAGRA \citep{KAGRA:2018plz} detectors, has measured hundreds of gravitational wave events, all from the merger of binary systems of stellar origin black holes and/or neutron stars outside of our Milky Way galaxy. Their work has garnered a Nobel prize and ushered in the era of gravitational wave and multi-messager astronomy \citep{Cowperthwaite:2017dyu}. However, despite their impressive sensitivities, ground-based interferometric detectors have a limited band of operational frequencies. They cannot measure frequencies lower than about $10\,\mathrm{Hz}$ due to confounding strain from changing gravity gradients caused by small seismic-wave-induced movements of nearby earth \citep{LIGOScientific:2014pky}. Since binary orbits primarily emit gravitational radiation at twice their orbital frequency, this $\sim10\,\mathrm{Hz}$ low-frequency cutoff means that terrestrial detectors only measure binary systems as they merge, at the very end of their long orbital lifetimes. The orbital frequency at Roche-lobe contact for a Keplerian orbit roughly sets a maximum in-spiral gravitational wave frequency that scales inversely with the mass of the binary system \citep{Phinney2001}. This sets the maximum mass of binary systems measurable by ground-based laser interferometers to a few hundred solar masses, limiting the detectable black holes almost entirely to those originating from a single dead star. 

There is, however, another expected population of rarer, much more massive black holes. For example, there is extremely strong evidence that a $\sim4\times10^6\,\mathrm{M_\odot}$ black hole occupies the center of our Galaxy, supported by measurements of the high orbital speeds of nearby stars, by several strong relativistic effects measured in the orbit of a star at closest approach \citep{GRAVITY:2018ofz, GRAVITY:2020gka}, and by direct imaging of its event horizon \citep{2022ApJ...930L..12E}. There is also strong observational evidence that such supermassive black holes are a ubiquitous feature of galaxies \citep{1995ARA&A..33..581K} and are intimately tied to their evolution \citep{Kormendy:2013dxa}. These observations, along with yet further observations of galaxies with dual active galactic nuclei and simulations of the dynamics of the central supermassive black holes in merging galaxies, point to the likely existence of supermassive black hole binary systems in the universe \citep{Krause:2025gkq}. These binary systems would produce high strain low frequency gravitational waves. Due to their long lifetime of stable low-frequency emission and their relatively low orbital frequency at the point of coalescence, they are expected to always emit gravitational waves at frequencies below the detectable window of Earth-based interferometers.

In order to access the wealth of gravitational wave sources at lower frequencies \citep{Hogan:2006va, Hughes:2007xm, Gair:2017ynp, Roy:2026uxq}, a space-based interferometer design, consisting of three drag-free test masses surrounded by three heliocentric orbiting spacecraft, was proposed by Peter Bender in the 1970s. This work eventually led to the Laser Interferometer Space Antenna (LISA), which is scheduled for launch in 2035 \citep{LISA:2024hlh}. LISA will operate between $\sim10^{-5}\,\mathrm{Hz}$ and $\sim10^{-1}\,\mathrm{Hz}$. Among the many sources LISA is expected to detect are: more than 10,000 stable Milky Way binary systems; nearby progenitors of coalescing extra-Galactic stellar mass black holes, whose coalescence will sometimes be subsequently measured by ground-based detectors; and massive black hole binary systems with masses between $10^{3}$ and $10^7$ solar masses during ring-down and coalescence. In addition to single sources, LISA is expected to detect the sum of many unresolved gravitational wave sources as stochastic noise-like signals. These include a foreground of relatively low mass Milky Way binary systems, a background from extra-Galactic stellar mass black holes, and potentially backgrounds of cosmological origin from beyond-Standard-Model physics. LISA is certain to revolutionize gravitational wave astronomy, but, due to the limited path length of human-built interferometers, even LISA cannot reach the lowest frequencies of interest, where the highest mass binary systems are expected to stably emit gravitational waves. 

In addition to human-built detectors, there is another class of techniques, capable of measuring even lower frequencies, that uses small perturbations to the spacetime paths of the Earth, celestial bodies, and the photons traveling between them as a gravitational wave detector. For instance, it has been recognized since the 1980s that a stochastic gravitational wave background, caused by a population of supermassive black hole binary systems, for example, would subtly alter the distance between pulsars and the Earth, imparting a particular large-angular-scale correlation to pulsar timing residuals \citep{1983ApJ...265L..39H}. This has led to several collaborations devoted to analyzing the timing residuals of $\sim$a hundred well-characterized pulsars over decades of observation by large radio telescopes all over the world. These pulsar timing arrays (PTAs) have recently found evidence of a stochastic gravitational wave background at the $\sim2$-$4\,\mathrm{\sigma}$ level \citep{EPTA:2023fyk, Nanograv2023, Reardon:2023gzh, Xu:2023wog, Miles:2024seg}, with angular correlations consistent with the Hellings--Downs prediction, and magnitudes consistent with estimates for a population of supermassive black hole binaries. 
PTAs generally measure gravitational wave frequencies as low as the decades-long period between first and last observation, $\sim10^{-9}\,\mathrm{Hz}$, to as high as the Nyquist frequency of half their approximately $1$ to $\frac{1}{2}\,\mathrm{week^{-1}}$ sampling rate, $\sim10^{-7}\,\mathrm{Hz}$. Bridging the gap to the higher frequencies measured by ground-based interferometers or LISA is difficult, since it would entail higher cadence observations of pulsars, which becomes impractical for large numbers of pulsars. It may be possible to extend the high frequency range without higher cadence sampling by exploiting staggered sampling of each pulsar \citep{Wang:2020hfh}, but the strain sensitivity of PTAs falls with increasing frequency.

A second technique that utilizes Milky Way stars, or even extra-Galactic quasars, as a gravitational wave detector is through astrometry. The simple idea of this technique is that passing gravitational waves subtly alter the trajectory of incoming light rays from distant stars or quasars, producing a small measurable shift in the apparent direction to the star or quasar. Similar to the large-scale angular correlation that gravitational waves impart on pulsar timing residuals, these astrometric gravitational wave deflections produce a particular pattern of angular motion on the sky, described mostly by vector spherical harmonics at $\ell=2$ \citep{Pyne:1995iy, Gwinn_1997, Book2011, Mihaylov:2018uqm, Qin2019}. The analogy to PTAs goes further: just as changing Doppler shifts and R{\o}mer delays from Earth's orbital motion impart a large systematic effect on pulsar arrival times that must be carefully fitted and removed in PTA gravitational wave analyses (see \citealt{2020ApJ...893..112V}, for example), special relativity imparts an orbital velocity-dependent directional aberration that is $\sim10$ orders of magnitude larger than gravitational wave deflections.

We broadly divide astrometric measurements into two classes, which will naturally deal with orbital velocity aberration differently. The first class is that of full sky measurements, which are necessarily built up slowly from multiple partial sky measurements made at different times, each of which has a different observer velocity and thus a different relativistic aberration effect. To build a coherent single-frame catalog, both the relative orbital velocities and the relative telescope rotations between all observations must be precisely modeled, measured, or fit. The observations can then be stitched together into a common non-rotating constant-velocity global reference frame. The two most prominent examples of this are the International Celestial Reference Frame \citep{Ma_1998}, made from Earth-based radio very long baseline interferometric (VLBI) measurements of extra-Galactic quasars, and the Gaia Celestial Reference Frame, based on quasar observations from the optical space-based telescope \textit{Gaia} \citep{2016A&A...595A...1G}.
\textit{Gaia}, in particular, has had an enormous impact on precision astrometry, due to its large number of measured sources, its high astrometric precision, its spinning scan strategy that slowly mapped great circles every 6 hours and the full sky every $\sim2$ months, and its constant simultaneous measurement of 2 fields separated by a precisely characterized $106.5^{\circ}$ angle. \textit{Gaia} has measured the astrometric positions, proper motions, and parallaxes of about 1.8 billion stars and galaxies, including more than 5 million extra-Galactic quasars \citep{2026arXiv261203167H}. Although \textit{Gaia} was not built to measure gravitational waves, it can constrain the magnitude of very low-frequency gravitational waves \citep{2023MNRAS.524.3609J, Darling:2024myz} via the proper motion fits obtained on quasars with its global sky solution \citep{2012A&A...538A..78L}. Gravitational waves with frequencies higher than $0.1 yr^{-1}$ can also in principle be resolved by \textit{Gaia} with a modified form of its global solution. However, the accuracy of \textit{Gaia}'s global solution depends on its orbital ephemeris model, which has an estimated orbital velocity accuracy of $\sim 1\,\mathrm{mm/s}$. Naively, this could result in aberration errors on the order of $\sim1\,\mathrm{\mu as} $ at each time-step, about 3 orders of magnitude larger than the expected amplitude of gravitational wave background deflections inferred from PTAs. It remains to be seen to what degree and at what frequencies a \textit{Gaia} time-stream analysis can leverage its slow scan of the full sky to separate gravitational wave deflections at the $\sim106.5^{\circ}$-scale from errors in the velocity aberration model due to orbital velocity inaccuracy.

The second class of astrometric measurements are fixed-field telescopes, like \textit{Roman} \citep{2024SPIE13092E..0SS} and \textit{Kepler} \citep{borucki2016kepler}, that take or took snapshots of the same field(s) of stars over years. Their high astrometric precision and frequent measurements of the same fields, designed to detect exoplanets orbiting stars, make them ideal candidates for measuring gravitational waves via the technique of relative astrometry \citep{Wang2021, Wang2022, 2023arXiv230614968P,2025PhRvD.112d2002Z}. Their range of accessible gravitational wave frequencies, covered with nearly uniform sensitivity, is $1/T$ to $1/(2\Delta t)$, where $T$ is the multi-year mission lifetime and $\Delta t$ is the several-minute sampling cadence. This band conveniently overlaps with both LISA and PTAs, and it bridges the gap between them. The aberration effect for these telescopes is in one way simpler than for \textit{Gaia}, since all star position measurements in a single snapshot are essentially simultaneous and are therefore aberrated by the same spacecraft velocity. However, the lack of full sky coverage makes it impossible to distinguish small telescope rotations or velocity aberration from a large portion of the gravitational wave signal. Furthermore, the enormous size of aberration compared to potential gravitational waves is a considerable challenge, because second- and even third-order effects can dwarf the remaining signal. The main result of this paper is a surprisingly simple technique for entirely avoiding this aberration effect with fixed-field telescopes, based on a fortuitous cancellation in certain spherical harmonic modes of high-order terms from relativistic aberration and small rotations from guide star tracking.

This paper is organized as follows. In Section~\ref{sec:GBTDS}, we briefly review \textit{Roman}'s Galactic Bulge Time Domain Survey. In Section~\ref{section:GWB_astrometric}, we present equations for the expected stellar deflections due to a gravitational wave background (GWB), the astrometry data model, and the astrometric noise model. We compute the sensitivity for an idealized experiment that simultaneously views the entire sky, using a vector spherical harmonic formalism. In Section~\ref{section:DVA}, we derive the vector spherical harmonic representation of the combined effect of aberration and rotation to third order, and we compute its effect on fixed-field partial sky observations with realistic orbits. We show that guide star tracking cancels the relativistic velocity aberration effect to below the level of the expected GWB in $|m|\geq2$ spherical harmonic modes. This removes otherwise (currently) impractical requirements for precise knowledge or fitting of spacecraft velocity ($\sim\mu m/s$ level) and pointing direction ($\sim nas$ level), providing a practical window to placing astrometric gravitational wave constraints with any fixed-field telescope. In Section~\ref{section:accurate_sensitivity_curves}, we derive realistic sensitivity curves for any partial-sky fixed-field telescope using these DVA-free modes. In Section~\ref{section:Simulations}, we present simulations of gravitational wave background observations with 4th order accurate relativistic aberration for the \textit{Roman} Galactic Bulge Time Domain Survey (GBTDS), demonstrating un-biased results with the DVA-free modes. In Section~\ref{section:other_systematics}, we briefly discuss techniques for reducing sensitivity to other potential systematic effects. In Section~\ref{section:discussion}, we discuss the prospects for astrometric gravitational wave measurements in the context of other established techniques. We conclude in Section~\ref{section:conclusion}. 

\section{Roman's Galactic Bulge Time Domain Survey}\label{sec:GBTDS}

The \textit{Nancy Grace Roman Space Telescope} (formerly known as \textit{WFIRST}) \citep{2019arXiv190205569A} launched in late of August of 2026. Its Galactic Bulge Time Domain Survey \citep{Roman_GBTDS} is scheduled to observed six closely spaced dense stellar fields near the center of the Milky Way. The observations are scheduled to take place over six continuous $\sim70.5$-day observing seasons, spaced out over a nominal mission lifetime of five years. During these observing seasons, \textit{Roman}'s Wide Field Instrument (WFI) \citep{2024SPIE13092E..0SS} will measure the positions of tens of millions of stars in each of the six $0.53^{\circ}$-wide fields every 12.1 minutes. 
Each individual measurement is expected to achieve $\sim1.1\,\textrm{mas}$ positional precision an AB magnitude $<22$ \citep{2026PASP..138d4507M}. There should be on the order of $10^7$ such stars in each \textit{Roman} field \citep{2026arXiv260824998L}. The high cadence, relatively large field of view, and high astrometric precision make $\textit{Roman}$'s GBTDS an excellent candidate for measuring gravitational waves astrometrically.

\section{Detecting Gravitational Waves Astrometrically}\label{section:GWB_astrometric}

\subsection{Star Deflections Due to a Gravitational Wave Background}

In this section, we provide mathematical expressions describing the astrometric deflections that a population of supermassive black hole binaries would produce. We will relate the scale, frequency, and angular dependence of the astrometric deflections to fundamental quantities describing the energy density of gravitational wave metric perturbations. 
To facilitate comparison to pulsar timing array measurements, we also relate the expressions to some quantities typically measured by PTA analyses. 

We begin by defining $\theta_{\mathrm{GWB}}^2$ as the instantaneous mean squared deflection of star positions (or the positions of any distant objects farther away than a gravitational wavelength) due to a gravitational wave background (GWB), averaged uniformly over the entire $4\pi$ steradians of the sky and over time
\begin{equation}
   \theta_{\mathrm{GWB}}^2 \equiv \left< \int \delta \vec{r}(\hat{r}, t) \cdot \delta \vec{r}(\hat{r}, t)\frac{d\Omega}{4\pi} \right>_t .
\end{equation}
In the above equation, $\hat{r}$ is the unit vector pointed toward the star direction in the absence of gravitational waves, and $\delta\vec{r}(\hat{r}, t)$ is the small change of the apparent stellar direction imparted by the gravitational wave background. Given the reasonable assumptions that (i) gravitational waves contributing to the background have a wavelength shorter than the current horizon scale, $cH_0^{-1}$, and (ii) contributing modes have a wavelength that is short compared to the distance to the stars, \cite{Book2011} derive a simple relationship between $\theta_{\mathrm{GWB}}^2$ and the dimensionless quantity $\Omega_{\mathrm{gw}}(f)$, which is defined as the gravitational wave background energy density per logarithmic frequency interval, expressed as a fraction of the closure density of the Universe
\begin{equation} \label{eq:GW_real_space_deflection_variance}
    \theta_{\mathrm{GWB}}^2 = \frac{1}{4\pi^2}\int \frac{df}{f}  \frac{H_0^2}{f^2}\Omega_{\mathrm{gw}}(f) = \frac{1}{6}\int S_h(f) df \; .
\end{equation}
In the last equality, we have introduced $S_h(f)$, the 1-sided gravitational wave strain power spectral density, given by 
\begin{equation}
S_h(f) = \frac{3H_0^2}{2\pi^2}\frac{\Omega_{\mathrm{gw}}(f)}{f^3} \; .
\end{equation}
Equation \ref{eq:GW_real_space_deflection_variance} can equivalently be written in terms of the mean squared value of angular velocities. A squared time derivative of Fourier modes cancels two factors of $1/(2\pi f)$ to give
\begin{equation}\label{eq:GW_real_space_deflection_velocities_variance}
    \left(\dot{\theta}_{\mathrm{GWB}}\right)^2 = H_0^2\int \frac{df}{f} \Omega_{\mathrm{gw}}(f) = \frac{2\pi^2}{3}\int f^2 S_h(f) df.
\end{equation}
$S_h(f)$ is related to the characteristic strain $h_c(f)$, often quoted by PTA analyses, via
\begin{equation}
S_h(f) = f^{-1}h_c^2(f).
\end{equation}
It is also related to the 1-sided pulsar timing residual power spectral density $S_{\delta t}(f)$ via
\begin{equation}
    S_{\delta t}(f) = \frac{S_h(f)}{12\pi^2f^2}.
\end{equation}
\cite{Book2011} also compute the angular power spectrum of astrometric deflections from a gravitational wave background. They show that it has equal, un-correlated, power in E and B vector spherical harmonics, with $\frac{5}{6}$ of the power in the quadrupole $\ell=2$ modes, and with higher angular modes dropping off approximately as a steep power-law (resulting in a similar angular dependence to the Hellings--Downs curve for pulsar timing difference correlations):
\begin{equation} \label{eq:gwb_angular_power_law}
    (\theta^E_{\ell})^2= (\theta^B_{\ell})^2 \appropto \ell^{-4.921},
\end{equation}
where $(\theta^E_{\ell})^2$ and $(\theta^B_{\ell})^2$ represent the power in the E and B modes respectively. The angular dependence is the same for each frequency. We define the angular power spectrum of the 1-sided gravitational wave background deflection spectral density, $C^{\rm GWB}_{\ell}(f)$, so that 
\begin{equation} \label{eq:sum_over_ell}
    \theta_{\mathrm{GWB}}^2 = \int \left[ \sum_{\ell}\frac{2(2\ell+1)}{4\pi} C^{\rm GWB}_{\ell}(f)df \right].
\end{equation}
Then, from equations \ref{eq:GW_real_space_deflection_variance}, \ref{eq:gwb_angular_power_law}\footnote{To better match the approximate formula, $(\theta^E_{\ell})^2= (\theta^B_{\ell})^2 \appropto \ell^{-4.921}$, to the exact values at $\ell=2$ and other low-$\ell$ modes listed in Table 1 of \cite{Book2011}, we find that 25.25 works better for the pre-factor than their quoted value of 32.34.}, and \ref{eq:sum_over_ell},
\begin{equation} \label{eq:full_cl_eq}
    C^{\rm GWB}_{\ell}(f) = C^E_{\ell}(f) = C^B_{\ell}(f) =\frac{\pi}{3(2\ell+1)}S_h(f)25.25\ell^{-4.921}\;. 
\end{equation}

If one assumes that there are many contributing sources, then the GWB deflections will be Gaussian distributed, so that Equation \ref{eq:full_cl_eq}, combined with a model for $\Omega_{\mathrm{gw}}(f)$, fully describes the predicted stellar deflections that an isotropic gravitational wave background would impart. Since stable orbits emit gravitational waves at primarily double the orbital frequency, it can be shown that a population of circularly orbiting supermassive black hole binaries (SMBHB) produces a gravitational wave background with $\Omega_{\mathrm{gw}}(f)\propto f^{2/3}$ \citep{Phinney2001} due to energy conservation and Kepler's third law. Since $C_{\ell}(f)\propto \Omega_{\mathrm{gw}}(f)f^{-3}\ell^{-4.921}$,
\begin{equation}
C^{SMBHB}_{\ell}(f)\propto f^{-7/3}\ell^{-4.921}.
\end{equation}
A power-law fit to the 15-year NANOGrav data from pulsar timing arrays found a somewhat less red frequency spectrum \citep{Nanograv2023}, in slight tension with simple black hole binary models, but fully consistent with more detailed simulations that include, for instance, stellar and gas interactions with the binary environment that can flatten the low-frequency spectrum \citep{NANOGrav:2023hfp}:
\begin{equation}
C^{NGPL}_{\ell}(f)\propto f^{-1.2}\ell^{-4.921}.
\end{equation}
For simplicity, and since the spectral dependence is very sensitive to
minor details in the data model of a few pulsars, we use the $C^{SMBHB}_{\ell}(f)$ model as our fiducial signal, but our conclusions are not sensitive to this choice. 

\begin{figure*}[ht!]
    \centering
    \includegraphics[width=\textwidth]{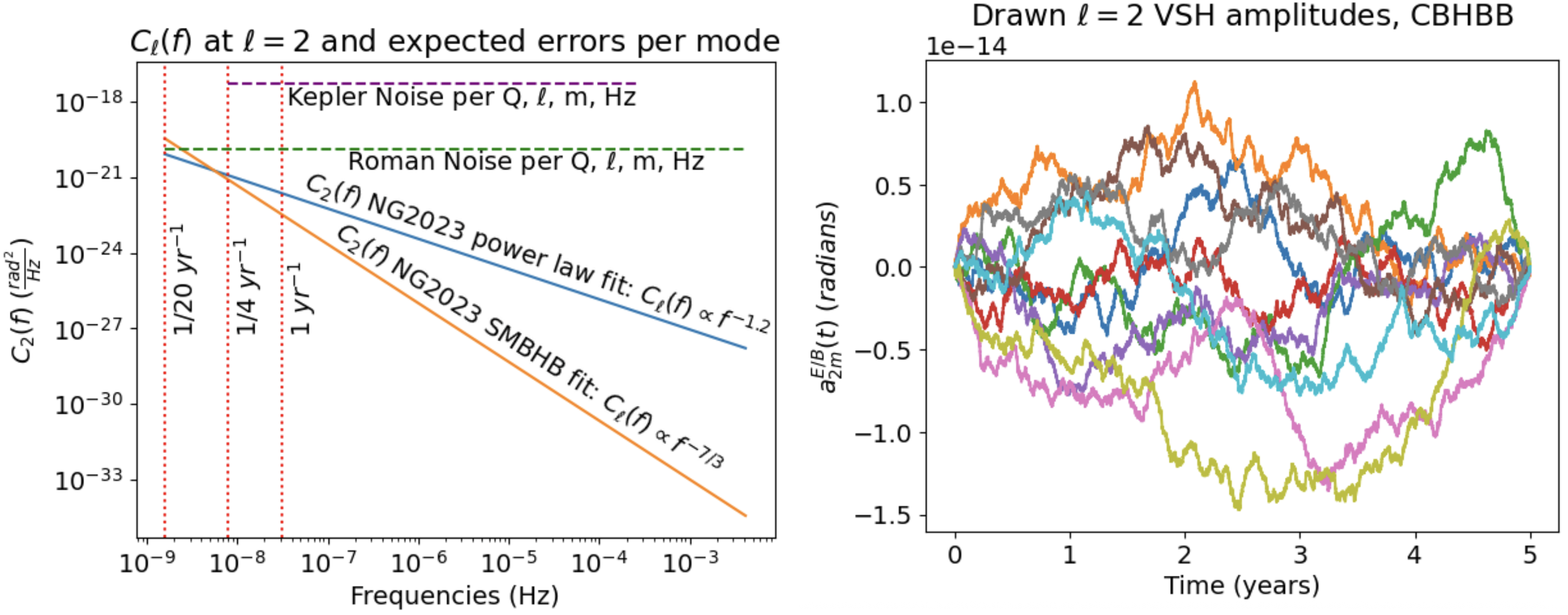}
    \caption{\label{fig:GWB_cl(f)_and_draw} The left plot shows the angular power spectrum of the 1-sided gravitational wave background deflection spectral density, $C^{\rm GWB}_{\ell}(f)$, at $\ell=2$ (accounting for 5/6 of the total GWB power) for the two 2023 NANOGrav fits to pulsar timing residuals (blue for the shallower free-index power-law fit, and orange for the constrained-index circular supermassive black hole binary fit). The dashed horizontal lines show the idealized full-sky astrometric noise contribution to the uncertainty on $C^{\rm GWB}_{\ell}(f)$ for each spatial and frequency mode (the square root of equation \ref{eq:var_per_mode_full_sky}, ignoring the cosmic variance term on the left) for observations with \textit{Kepler} and \textit{Roman}. For \textit{Kepler}, the noise level reflects an expected $\sqrt{2}\times0.74\,\mathrm{mas}$ astrometric uncertainty per star per sample on $1.6\times10^5$ stars, sampled once per $30$ minutes. For \textit{Roman}, it reflects an expected $\sqrt{2}\times1.1\,\mathrm{mas}$ astrometric uncertainty per star per sample on an expected $10^7$ stars per field, with a field sampled once per $2$ minutes. Though \textit{Roman} appears more sensitive, this plot does not reflect either telescope's sensitivity loss due to their partial sky coverage, which is more severe for \textit{Roman} (see Equation \ref{eq:instantaneous_sensitivity_DVA_free} and Figure \ref{fig:instantaneous_sensitivity} for a much more realistic sensitivity estimate). The right plot shows a realization of vector spherical harmonic amplitudes from the NANOGrav SMBHB GWB model, computed by drawing individual frequency amplitudes from a zero-mean Gaussian distribution with variance $C^{\rm GWB}_{\ell}(f)\Delta f$, and then Fourier transforming from frequency to time. Although \textit{Roman} may conduct observations for more than 20 years, allowing it to access higher amplitude lower frequencies, this realization is for a 5-year period corresponding to \textit{Roman}'s nominal mission. The expected mean squared deflections over the full sky due to GWB, with a lowest frequency of $\frac{1}{5\,\mathrm{yr}}$, can be approximated as the sum of the variance of the ten drawn $a^{E/B}_{2 m}(t)$ amplitudes, divided by $4\pi$. This comes out to roughly $10^{-29}\,\mathrm{rad^2}$, or about $0.5\,\mathrm{nas^2}$.}     
\end{figure*}

\begin{figure*}[ht!]
    \centering
    \includegraphics[width=\textwidth]{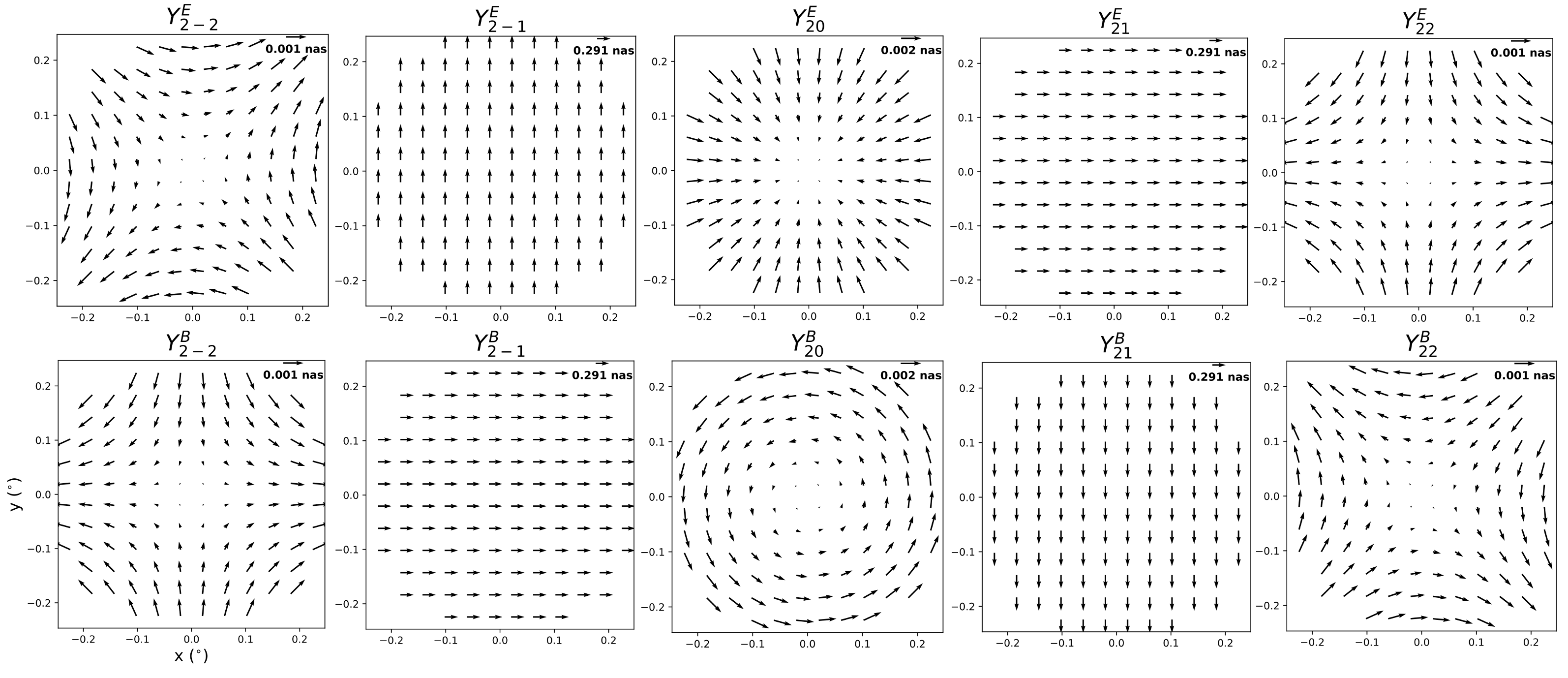}
    \caption{The ten $\ell=2$ E- (top) and B- (bottom) modes, as they would be seen by a \textit{Roman}-like $\sim0.5$ degree field of view. The $m$ values of the modes increase from -2 (left) to 2 (right). The z-axis points out of the page and corresponds to \textit{Roman}'s field center. The amplitudes of the modes are r.m.s. values of a 5-year draw from the NANOGrav SMBHB model. The typical amplitudes are fractions of nanoarcseconds, illustrating the sensitivity challenge of GWB measurement (though the amplitudes grow considerably if the mission is extended to longer times). Several interesting conclusions can be deduced from these modes. First, it is clear that on small fields of view like \textit{Roman}'s, E- and B-modes with $|m|>0$ and with opposite $m$ signs are nearly indistinguishable from each other (modulo a factor of $-1$ for $\vec{Y}^E_{2-|m|}$ and $\vec{Y}^B_{2|m|}$). Second, modes with $|m|\leq1$ appear to be nearly indistinguishable from rotations about the x, y, or z axis, or, in the case of $\vec{Y}^E_{20}$, relativistic aberration due to a velocity in the $\hat{z}$ direction. We will show that, on a small field of view, all low $\ell$ modes with $|m|\leq1$ are highly degenerate with first order rotations (which occupy $\vec{Y}^B_{1m}$ modes) and first order relativistic aberrations (which occupy $\vec{Y}^E_{1m}$ modes). However, the $\vec{Y}^{E/B}_{2\pm2}$ modes are easily distinguishable from first order rotation and aberration, due to their more complex azimuthal structure. We will further show that a telescope that actively tracks guide stars to remain on a fixed field will almost perfectly cancel the 2nd and 3rd order contributions of rotation and aberration to these modes. This makes them ideal candidates for un-biased gravitational wave measurements.}\label{fig:Ell2_modes_Roman_FOV}
\end{figure*}

Figure \ref{fig:GWB_cl(f)_and_draw} plots $C^{\rm GWB}_{\ell=2}(f)$, the expected angular power spectrum of the 1-sided gravitational wave background deflection spectral density at $\ell=2$, for both NANOGrav models. Also plotted are amplitudes of the ten $\ell=2$ vector spherical harmonics for a simulated 5-year observation, equal to the nominal mission time for \textit{Roman}'s Galactic Bulge Time Domain Survey (GBTDS). A plot of the spatial pattern of deflections for those ten $\ell=2$ vector spherical harmonic modes on \textit{Roman}'s $0.53^{\circ}$ field of view is shown in Figure \ref{fig:Ell2_modes_Roman_FOV}, with amplitudes equal to the root mean square (r.m.s.) amplitudes of the simulation.


Since the coming analysis will feature both Fourier transforms and vector spherical harmonic transforms of a real signal, we will use the real Fourier transform and the real vector spherical harmonic basis (details in appendix \ref{appendix:real_vector_spherical_harmonics}). Throughout the text, we will refer to E-, B-, and R- mode vector spherical harmonics, which are defined in appendix \ref{appendix:real_vector_spherical_harmonics} via an angular gradient, curl, or radial projection of real scalar spherical harmonics.

\subsection{Relative Astrometry}
Without a major engineering effort, it is impossible for a space telescope to stay precisely in a non-rotating frame, due to torque imparted on the spacecraft by solar wind forcing and gravitational perturbations. Consequently, telescopes that focus on fixed fields for long periods of time, such as \textit{Kepler} and \textit{Roman}, must use their reaction wheels to explicitly minimize motions of guide stars on the edges of the field, guaranteeing that any common motion of all the stars in the field of view due to gravitational waves will not be visible. In principle, the torque imparted by the reaction wheels to counter coherent star motions due to gravitational waves will be measured, but it is well below the expected level of reaction wheel noise and stochasticity in solar wind forcing models.\footnote{Eric Stoneking, private communication} Furthermore, even if there were no external radiation torque, for small single fields of view, bulk motion of stars across the field due to relativistic velocity aberration cannot be separated from bulk motion due to gravitational waves without an unrealistically precise model of the spacecraft's orbital velocity. For these reasons, we will focus on measuring gravitational waves with relative astrometry \citep{Wang2021, Wang2022, 2023arXiv230614968P, 2025PhRvD.112d2002Z, 2025arXiv250718593V}, where coherent motion across the field of view due to gravitational waves is considered unmeasurable, and only changes in distances between stars in the same field of view are considered. 

In order to observe deflections in star positions due to gravitational waves, one must measure positions of the same set of stars over a period of time. In the simplest scenario, a patch of sky is observed continuously over a total time $T$. If these observations are sub-divided into short snapshots of length $\Delta t$, then the resolvable frequencies are bounded, at the low frequency end, by the total period and, at the high frequency end, by the Nyquist frequency
\begin{equation}
    \frac{1}{T}\leq f_{\mathrm{resolved}} \leq \frac{1}{2\Delta t}.
\end{equation}
GWB deflections over this frequency range will be resolved into frequency bandpowers of size $\Delta f =\frac{1}{T}$. In addition to this resolved signal, low out-of-band frequencies in the range spanning the inverse light travel time to the stars, $\frac{1}{t_{\mathrm{travel}}}$, to the lowest resolved frequency, $\frac{1}{T}$, will induce an apparent constant velocity secular drift on the star positions, with a GWB angular dependence. For \textit{Roman}, the light travel time to the Galactic bulge is about $26{,}000\,\mathrm{ly}$, which sets the measurable low out-of-band frequency range to approximately $10^{-12}\,\mathrm{Hz}\leq f \leq 10^{-8}\,\mathrm{Hz}$. This low-frequency contribution can be roughly computed by integrating equation \ref{eq:GW_real_space_deflection_velocities_variance} from $\frac{1}{t_{\mathrm{travel}}}$ to $\frac{1}{T}$. Combining in and out of band terms, the expected GWB deflections, as a function of time after the initial observation, are

\begin{equation} \label{eq:GW_int_with_freq_limits}
    \left<\theta_{\mathrm{GWB}}^2(t) \right> = \frac{1}{6}\int_{\frac{1}{T}}^{\frac{1}{2 \Delta t}} S_h(f) df + H_0^2t^2\int_{\frac{1}{t_{\mathrm{travel}}}}^{\frac{1}{T}}\frac{df}{f} \Omega_{\mathrm{gw}}(f).
\end{equation}
The low out-of-band frequency term is similar in magnitude to the entire in-band term, but it is also difficult to distinguish from proper motion of stars. For this reason, we will not consider it here, but we note that an upper bound on the magnitude of GWB-induced secular drifts of distant quasars, measured by \textit{Gaia} and by VLBI, has constrained the integrated GWB energy to very low frequencies ($\sim10^{-18}\,\mathrm{Hz}$) \citep{2018ApJ...861..113D, 2023MNRAS.524.3609J, Darling:2024myz}. In principle, there will also be aliased power from higher frequencies, but $S_h(f)$ is generically red enough that their effect is negligible.

We will model astrometric noise as uncorrelated between stars, ignoring potential focal plane systematics except for a discussion in Section~\ref{section:other_systematics}.
We specifically model astrometric observations of the population of relatively bright stars, which are in the regime where statistical errors are dominated by sub-pixel centroiding. For these stars, statistical astrometric errors should be at approximately the same magnitude for each star, uncorrelated between stars, and should scale as $1/\sqrt{\Delta t}$, where $\Delta t$ is the exposure time. Assuming \textit{Roman} can achieve $1\%$ sub-pixel centroiding, we expect that, for each $\sim66\,\mathrm{s}$ snapshot of one of the six \textit{Roman} GBTDS fields (all six of which are observed once every 12.1 minutes during six continuous $\sim70$ day observing seasons), \textit{Roman} should achieve $1.1\,\mathrm{mas}$ un-correlated position uncertainties per star, in each of the 2 orthogonal focal plane directions, for all stars with an AB magnitude $<22$ \citep{2026PASP..138d4507M}. We expect on the order of $10^7$ such stars in each \textit{Roman} field \citep{2026arXiv260824998L}. Mathematically,
\begin{equation}
    \sigma^2_{i,j} \equiv \left< \vec{n}_i(t) \cdot \vec{n}_j(t)\right>_{\Delta t} = \sigma_{\theta}^2 \delta_{ij},
\end{equation}
where $i$ and $j$ index different stars. For the \textit{Roman} stars we are considering, $\sigma_{\theta} \approx \sqrt{2}\times1.1\,\mathrm{mas}$. We derive the single-star 1-sided astrometric noise spectral density  $S_N^*(f)$ by assuming the noise equally occupies all frequencies from 0 to the Nyquist sampling rate $1/(2\Delta t)$:
\begin{equation}
    \sigma_{\theta}^2 = \int_{0}^{1/(2 \Delta t)}S_N^*(f) df = \int_{0}^{1/(2 \Delta t)} 2 \sigma_{\theta}^2 \Delta t df.
\end{equation}
Therefore,
\begin{equation}
    S_N^*(f) = 2 \sigma_{\theta}^2 \Delta t.
\end{equation}
For each of the six \textit{Roman} fields, the sampling cadence is $\Delta t = 12.1$ minutes. If stellar deflections, projected onto spherical harmonics, are combined at the field level (rather than in power), then the six fields, each of which has $\sim10^7$ stars, can be approximated as a single field with $\sim10^7$ stars and $\Delta t \approx 2$ minutes.
Although our model assumes white noise, single-star frequency correlations can be included by adding a frequency dependent term to $S_N^*(f)$.

\subsection{Idealized Case: Full Sky Continuous Observations}
The ideal setup for astrometric gravitational wave detection would be a telescope that can accurately measure the positions of all stars in the full $4\pi$-steradian sky continuously over a long period of time, with a high and even density of stars in all directions. For illustrative purposes, we will show how a GWB search can be done with this idealized setup before focusing on a more realistic case, applicable to \textit{Roman}'s Galactic Bulge Time Domain Survey (GBTDS). 

The basic data set will be an array of star position unit vectors $\hat{r}_{i,t}$ in the telescope's reference frame as a function of time (with $i$ indexing star number, and $t$ indexing time). From these, one can construct an array of star position deflections, 
\begin{equation}
    \vec{d}_{i,t} = \hat{r}_{i,t} - \hat{r}_{i,t_0},
\end{equation}
by computing the difference in each star's position compared to its initial position. One might object to our calling this relative astrometry, since this step does not remove potential motion of the telescope. However, for a real survey of a single field, the telescope's field tracking, which minimizes the motion of guide stars located around the edge of the field, tends to cancel motion of stars at the center of the field (full cancellation of edge guide star motion is impossible), so that all deflections can be thought of as relative to stars at the field center. To retain all relevant information for separating the prime systematics from the signal, we project star motions onto the E- and B- vector spherical harmonics. In addition to extreme data compression, reducing millions of star deflections at each snapshot to $\sim10$ critical template amplitudes (recall that the ten $\ell=2$ E- and B- modes should contain $\sim83\%$ of the signal), the spherical harmonics will also serve as an excellent basis for separating signal from DVA, as we show in Section~\ref{section:DVA}.

We construct discrete real spherical harmonic templates from real spherical harmonic functions that follow the normalization condition (implied by equations \ref{eq:sum_over_ell} and \ref{eq:full_cl_eq}) 
\begin{equation}
    \int_{4\pi} \vec{Y}^Q_{\ell m}(\hat{r}) \cdot \vec{Y}^{Q'}_{\ell' m'}(\hat{r}) d\Omega = \delta_{QQ'}\delta_{\ell \ell'}\delta_{m m'}.
\end{equation}
In order for the discrete template $\vec{T}^Q_{\ell m}$ to generate a properly normalized estimate of spherical harmonic amplitudes, we would like for
\begin{equation}
  \sum_{i=1}^{i=N_*}\vec{T}^Q_{\ell m}(\hat{r}_i)\cdot \vec{Y}^{Q'}_{\ell' m'}(\hat{r}_i) = \delta_{QQ'}\delta_{\ell \ell'}\delta_{m m'},  
\end{equation}
 where $N_*$ is the total number of stars observed. On the full sky with isotropically distributed stars, this can be accomplished if
\begin{equation}
   \vec{T}^Q_{\ell m}(\hat{r}_i) = \frac{4\pi}{N_*}\vec{Y}^Q_{\ell m}(\hat{r}_i).
\end{equation}
For this idealized case of stars uniformly distributed across the whole sky, these discrete templates retain their orthogonality and are optimal estimators, from a signal-to-noise standpoint.
Amplitude estimates for each harmonic can be computed as a function of time via
\begin{equation}
   a^{Q}_{\ell m}(t) = \sum_{i=1}^{i=N_*}\vec{T}^Q_{\ell m}(\hat{r}_i)\cdot \vec{d}_{i,t}.
\end{equation}
Since each star position measurement in a single snapshot has uncorrelated variance in 2 orthogonal focal plane directions of $\frac{\sigma_{\theta}^2}{2}$, the expected noise contribution is
\begin{equation}
    \left< a^{Q}_{\ell m}(t)a^{Q'}_{\ell' m'}(t')\right>_{\mathrm{noise}} = \frac{2 \pi \sigma_{\theta}^2}{N_*}\delta_{tt'}\delta_{QQ'}\delta_{\ell \ell'}\delta_{m m'}
\end{equation}
Analogously, for the 1-sided power spectral density, the full expected signal is
\begin{equation}
     \left< a^{Q}_{\ell m}(f)a^{Q'}_{\ell' m'}(f')\right> = \left( C^{\rm GWB}_{\ell}(f) + \frac{4 \pi \sigma_{\theta}^2 \Delta t}{ N_*}\right) \delta_{QQ'}\delta_{\ell \ell'}\delta_{m m'}\delta_{f f'},
\end{equation}
where the first term is the contribution from the Gravitational Wave Background, and the second term is a noise bias from astrometric white noise.
Since the GWB exists on large scales and there are no correlations of astrometric errors between different stars, the noise bias can be fully removed with negligible loss of signal by subtracting the appropriate sum of individual star auto-correlations or power spectral densities so that effectively only pairs of different stars are used (see appendix \ref{Appendix:S_N_Orthogonal_Modes} for details). 

In order to compute the signal to noise ratio, we compute the variance of the above signal and then sum $S^2/N^2$ per mode over the total number of modes present in our observation. The variance will have contributions from astrometric noise and from GWB sample/cosmic variance. For Gaussian noise and signal models, the variance per spherical harmonic mode and per Fourier mode is
\begin{equation}\label{eq:var_per_mode_full_sky}
    \mathrm{Var}\left([a^Q_{\ell m}]^2(f)\right) = 2\left( C^{\rm GWB}_{\ell}(f) + \frac{4 \pi \sigma_{\theta}^2 \Delta t}{N_*}\right)^2.
\end{equation}
For white astrometric noise, there are no off-diagonal terms. Accounting for the number of Fourier modes per frequency ($dn_{modes} = 2Tdf$), the number of E- and B- spherical harmonics $2(2\ell+1)$, and approximating the sum of Fourier modes as an integral over frequency,
\begin{equation}\label{eq:full_sky_GWB_SN}
    \frac{S^2}{N^2} = \sum_{\ell}2T\frac{N_*^2}{\Delta t^2}(2\ell+1)\int_{1/T}^{1/(2\Delta t)}df\frac{\left[C^{\rm GWB}_{\ell}(f)\right]^2}{\left[4 \pi \sigma_{\theta}^2 +  C_{\ell}^{\rm GWB}(f)\frac{N_*}{\Delta t} \right]^2}
\end{equation}
The form of this equation agrees with the approximate correlation function formula derived in \cite{2025arXiv250718593V}, with 2 subtle differences. First, in the limit where astrometric noise dominates, our $S^2/N^2$ per $\ell$ is lower by a factor of $\sim2(2\ell+1)$, equal to the number of E- and B-modes at that $\ell$. This is because the relative phases of the GWB E-and B-modes cannot be known a priori, preventing a possible noise cancellation that could be performed if the phases were known.
Second, the sample variance term in our formula is higher. This is because each star pair does not measure separate realizations of the GWB, but instead measures the same realization of $2(2\ell+1)$ large-scale GWB modes per $\ell$ many times.

\section{The Prime Systematic: Differential Velocity Aberration}\label{section:DVA}
The largest source by far of apparent changing angular separations between distant stars is relativistic aberration, caused by the changing velocity of the spacecraft during its orbit. Fortunately, this effect depends only on changes to the observer's velocity, so one need not worry about changing star velocities (though of course proper motion and parallax effects will be visible).
The changing spacecraft velocity throughout its orbit will cause apparent shifts in star positions up to $\beta = \frac{v}{c}\approx10^{-4}$ radians for an Earth-like orbit. Using its reaction wheels, the spacecraft will actively rotate its pointing direction to minimize the motion of guide stars in the field of observation, roughly canceling the average relativistic aberration on the field of view. However, full cancellation is not possible, and what remains is the differential velocity aberration (DVA). DVA is $\sim10$ orders of magnitude larger than the expected GWB signal, though it should in principle be confined to specific spatial modes and harmonics of the orbital period. Given this huge size of DVA relative to the GWB, it is a worthwhile exercise to develop a precise model of the DVA in vector spherical harmonics, in the natural telescope observing frame. This model can be used for precise simulations and to guide intuition about what modes of the signal, if any, are un-biased when the spacecraft velocity vector and pointing direction are not precisely known.

We will work in the natural observer coordinate frame, where the telescope's boresight direction is always defined as the polar axis, $\hat{z}$. After the initial snapshot of the field, DVA shifts the stars in subsequent snapshots in two ways. 
\begin{itemize}
    \item First, relativistic aberration shifts apparent star positions relative to the initial coordinate frame as the spacecraft velocity changes. 
    \item Second, the telescope rotates to partially counter this motion by minimizing the movement of guide stars on the edge of the field. In the telescope frame, this is a rotation of both the star initial positions and their relativistic aberration vectors. 
    \end{itemize}
Mathematically,
\begin{equation}
    \vec{d}(t,i) = \bm{R}(t)\hat{r}(t_0,i) - \hat{r}(t_0,i)+ \bm{R}(t)\vec{\Delta r}_{\mathrm{VA}}(t,i).
\end{equation}
Our spherical harmonic analysis will be similar to that of \cite{2012A&A...547A..59M}, except that because of the small size of the GWB signal, we compute not just the effect of infinitesimal rotations on radial star positions, which are confined to $\ell=1$ B-modes, but their full spherical harmonic expansion, which also contains $\ell=2$ E-modes at second order (and all even orders). We also compute the effect of rotation on velocity aberration. Though velocity aberration is naturally described purely in E- and R- modes, rotation partially mixes these to B-modes.\footnote{This statement may seem surprising, since coordinate changes do not mix vector spherical harmonics of different types. However, a rotation of the aberration vector is not just a coordinate change, which would effectively rotate either the star's initial position or the velocity direction, while leaving the other fixed. Instead, we must rotate both the star's initial position and the velocity direction, and then express the resultant aberration vector in the spherical coordinate basis defined by the star's un-rotated and un-aberrated initial position.} For instance, first order rotation of first order aberration produces $\ell=2$ B-modes at second order. 

\subsection{Relativistic Aberration}
In the moving spacecraft coordinate frame, where the z-axis points along the direction of the spacecraft's peculiar velocity $\vec{v}$, the change in a star's apparent polar angle is
\begin{equation}\label{eq:basic_aberration_formula}
    \mu' = \frac{\mu + \beta}{1 + \beta \mu},
\end{equation}
 where $\beta = \frac{v}{c}$,  $\mu' = \cos{\theta'}$, $\mu = \cos{\theta}$, $\theta'$ is the star's apparent polar angle in the moving telescope's frame, and $\theta$ is the apparent polar angle in the rest frame. From this,
 \begin{equation} \label{eq:aberration_arccos}
    \Delta \theta \equiv \theta' - \theta = \arccos \left(\frac{\cos(\theta) + \beta}{1 + \beta \cos(\theta)} \right) - \theta.
\end{equation}
\begin{equation}
    \Delta \phi \equiv \phi' - \phi = 0.
\end{equation}
Qualitatively, each star will move slightly closer to the $\hat{z}$ velocity direction along a great circle from the star's un-aberrated position to the velocity direction. Since the change in azimuthal angle is zero and the change in polar angle is a function of the polar angle only (with no dependence on the azimuthal angle), it is immediately clear that motion tangential to the unit sphere due to velocity aberration will only occupy E-mode spherical harmonics, even in coordinates where $\hat{z}$ is not the spacecraft velocity direction. 

\begin{figure*}[ht!]
    \centering
    \includegraphics[width=\textwidth]{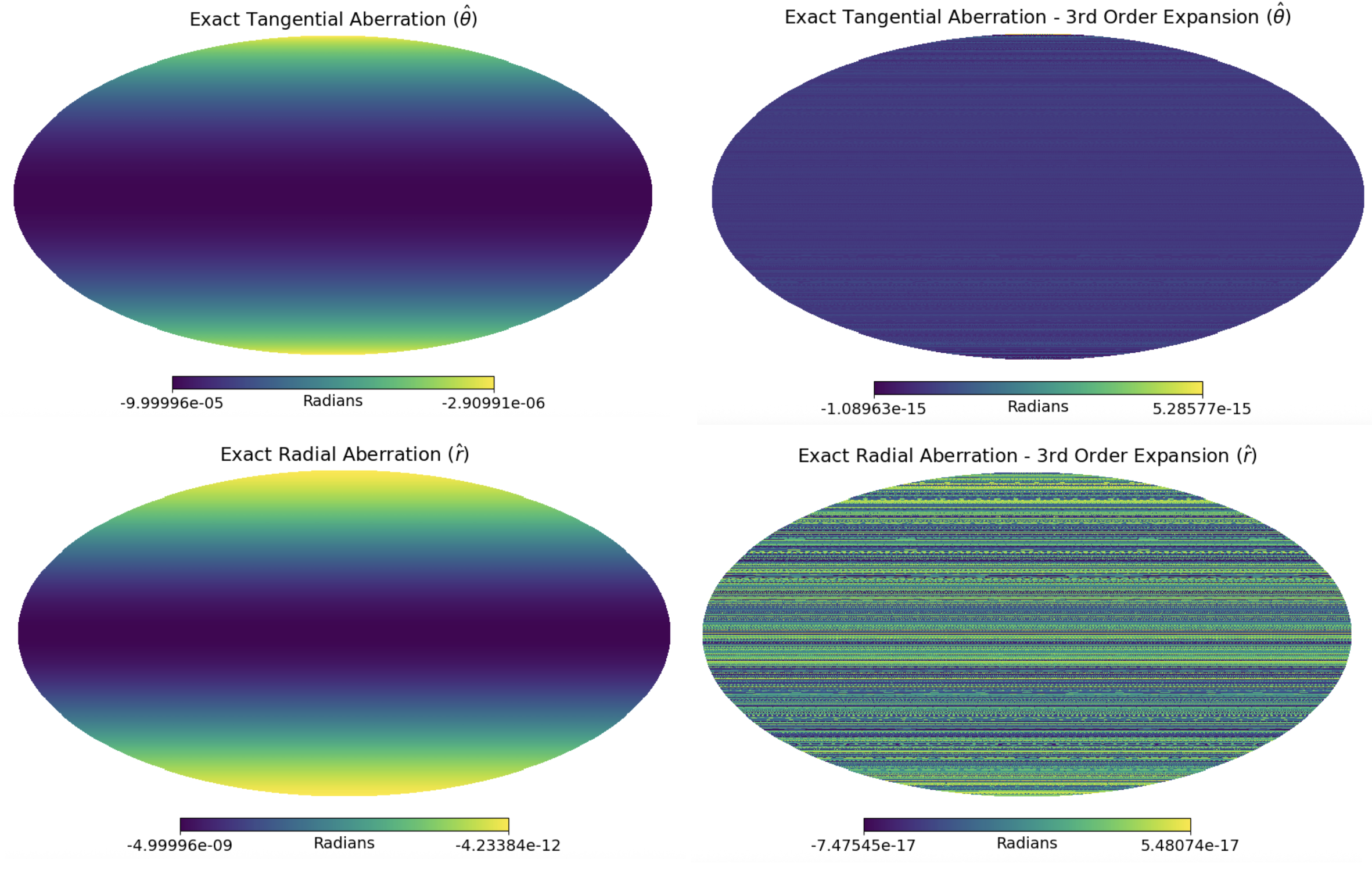}
\caption{\label{fig:Aberration_Exact_3rdOrder} Mollweide projections of: Left: the exact formula for relativistic aberration (equation \ref{eq:aberration_arccos}) for an Earth-like $30\,{km/s}$ ($\beta = 10^{-4}$) velocity  pointed in the $\hat{z}$ direction. The top plot shows the tangential $\hat{\theta}$ component, and the bottom plot shows the radial $\hat{r}$ component. Right: the exact formula minus its third order Taylor expansion. Although the relative difference between the two should be of order $10^{-12}$, well within the tolerance of double machine precision, the difference is clearly dominated by double machine precision errors, likely because the exact formula involves the difference of two nearly equal large numbers. Therefore, in order to take full advantage of double machine precision, we use the 4th order Taylor expansion formulas for simulations of aberration (Section~\ref{section:Simulations}) instead of the exact formula.}     
\end{figure*}

Star direction vectors must stay on the surface of the unit sphere by definition, so motion along a great circle with an angular magnitude $\Delta \theta$ will be mostly in the $\hat{r}_{\perp}$ direction, tangential to the unit sphere, but also with a small inward radial deflection:
 \begin{equation}\label{eq:aberration_radial_tangential_great_circle}
    \vec{\Delta r} = \vec{ \Delta r}_{\perp} +  \vec{\Delta r}_{\parallel} = \sin(\Delta\theta)\hat{r}_{\perp} + \left[\cos(\Delta\theta) - 1 \right]\hat{r}.
\end{equation}
 Therefore, we can compute the motion in the $\hat{r}_{\perp}$ direction by a Taylor expansion of $\sin(\Delta \theta)$ in the small parameter $\beta$, where $\Delta \theta$ follows equation \ref{eq:aberration_arccos}. To fourth order,
 \begin{equation} \label{eq:taylor_expanded_aberration}
 \begin{split}
   \vec{\Delta r}_{\perp \mathrm{VA-z}} =& \Bigl[ -\beta\sin{\theta} + \frac{1}{2}\beta^2\sin{\theta}\cos{\theta} - \frac{1}{2}\beta^3\sin{\theta}\cos^2{\theta}\\& + \frac{1}{2}\beta^4 \sin(\theta)\cos^3(\theta) - \frac{1}{8}\beta^4\sin(\theta)\cos(\theta) + \mathcal{O}(\beta^5) \Bigr] \hat{\theta}
\end{split}
\end{equation}
when velocity is in the $\hat{z}$ direction. A similar Taylor expansion of $\cos(\Delta \theta) - 1$ yields
\begin{equation} 
\label{eq:taylor_expanded_aberration_r}
 \begin{split}
    \vec{\Delta r}_{\parallel \mathrm{VA-z}} =& \Bigl[- \frac{1}{2}\beta^2\sin^2{\theta} + \frac{1}{2}\beta^3\sin^2{\theta}\cos{\theta} \\& - \frac{1}{2}\beta^4\sin^2(\theta)\cos^2(\theta) - \frac{1}{8}\beta^4\sin^2(\theta) + \mathcal{O}(\beta^5) \Bigr]\hat{r}.
    \end{split}
\end{equation}
For an Earth-like orbit, the velocity will be about $30 \,\mathrm{km/s}$, following a roughly circular orbit about the ecliptic plane, so $\beta\approx10^{-4}$. A comparison of this magnitude to the r.m.s $\sim10^{-14}$ $\ell=2$ spherical harmonic amplitudes from our 5-year simulation of a NANOGrav-like GWB (right plot of Figure \ref{fig:GWB_cl(f)_and_draw}) justifies the need for at least third order aberration terms. Figure \ref{fig:Aberration_Exact_3rdOrder} shows that the third order expansion is already at least as accurate as the exact formula for $\beta=10^{-4}$ in double machine precision. Since 4th order terms should all be smaller than the gravitational wave signal and since the number of terms grows quickly when rotations are also included (section \ref{subsec:rotation}), we derive the full DVA vector spherical harmonic expansion out to just third order. We will, however, conservatively use the 4th order expansion and exact Cartesian rotation matrices in simulations. Some authors have suggested that at this level of precision, general relativistic corrections from, for instance, the gravitation of nearby solar system masses, need to also be considered \citep{shuster2003stellar, 2017PhRvD..96j4030C}. We defer such considerations to future work, focusing here on demonstrating the (somewhat unexpected) feasibility of measuring gravitational waves on a small field of view in the presence of DVA without the need for precise modeling of the orbital velocity.

From our definition of real vector spherical harmonics (see appendix \ref{appendix:real_vector_spherical_harmonics}) and equations \ref{eq:taylor_expanded_aberration} and \ref{eq:taylor_expanded_aberration_r}, we can compute the real vector spherical harmonic coefficients of the velocity aberration. The non-zero amplitudes, up to third order in $\beta$, are
\begin{equation}\label{eq:aberration_z_sh_expansion}
\begin{split}
E_{10}^{VA-z} = \sqrt{\frac{8\pi}{3}}\beta + \frac{\sqrt{6\pi}}{15}\beta^3, \quad E_{20}^{VA-z} = -\frac{\sqrt{30\pi}}{15}\beta^2,\quad E_{30}^{VA-z}=\frac{4\sqrt{21\pi}}{105}\beta^3;\\
R_{00}^{VA-z} = -\frac{2\sqrt{\pi}}{3}\beta^2, \quad
R_{10}^{VA-z} = \frac{2\sqrt{3\pi}}{15}\beta^3, \quad R_{20}^{VA-z} = \frac{2\sqrt{5\pi}}{15}\beta^2,\quad R_{30}^{VA-z}=\frac{-2\sqrt{7\pi}}{35}\beta^3.
\end{split}
\end{equation}
All the $m\neq0$ amplitudes are zero when velocity is in the $\hat{z}$-direction. However, it is more convenient to work in observing coordinates where $\hat{z}$ is instead the direction of the telescope's boresight (roughly the center of the observation field) at time $t_0$. To convert to this frame, we use the Wigner D-matrix:
\begin{equation}\label{eq:DVA_v_z_to_theta_phi}
\begin{split}
    &\vec{\Delta r}_{\perp VA}(t) = \sum_{\ell m} D_{m0}^{\ell}(\theta_v(t),\phi_v(t))E_{\ell 0}^{VA-z}(\beta(t))\vec{Y}^E_{\ell m}(\theta,\phi),\\
    &\vec{\Delta r}_{\parallel VA}(t) = \sum_{\ell m} D_{m0}^{\ell}(\theta_v(t),\phi_v(t))R_{\ell 0}^{VA-z}(\beta(t))\vec{Y}^R_{\ell m}(\theta,\phi),
\end{split}
\end{equation}
where $\theta_v$ and $\phi_v$ are the directions of the spacecraft velocity in this new frame, $\beta(t)$ is $v/c$ in this coordinate frame, and
\begin{equation}\label{eq:Wigner_mat_mprime=0}
    D_{m0}^{\ell}(\theta_v,\phi_v) = \sqrt{\frac{4\pi}{2\ell+1}}Y_{\ell m}(\theta_v,\phi_v).
\end{equation}
Using this formula, first order aberration takes a particularly simple form:
\begin{equation}
    \vec{\Delta r}_{\perp VA}^{(1)}(t) = \sqrt{\frac{8\pi}{3}}\Biggl[\beta_x(t)\vec{Y}^E_{11} + \beta_y(t)\vec{Y}^E_{1-1} +\beta_z(t)\vec{Y}^E_{10}
    \Biggr],
\end{equation}
where $\beta_{x,y,z}(t)$ are defined as the components of the velocity in the $x,y,z$ directions, in units of $v/c$, in telescope coordinates. The full third order expansion (along with effects of rotation, discussed in the next section) can be found in appendix \ref{Appendix:full_3rd_order_expansion}.

\begin{figure*}[ht!]
    \centering
    \includegraphics[width=\textwidth]{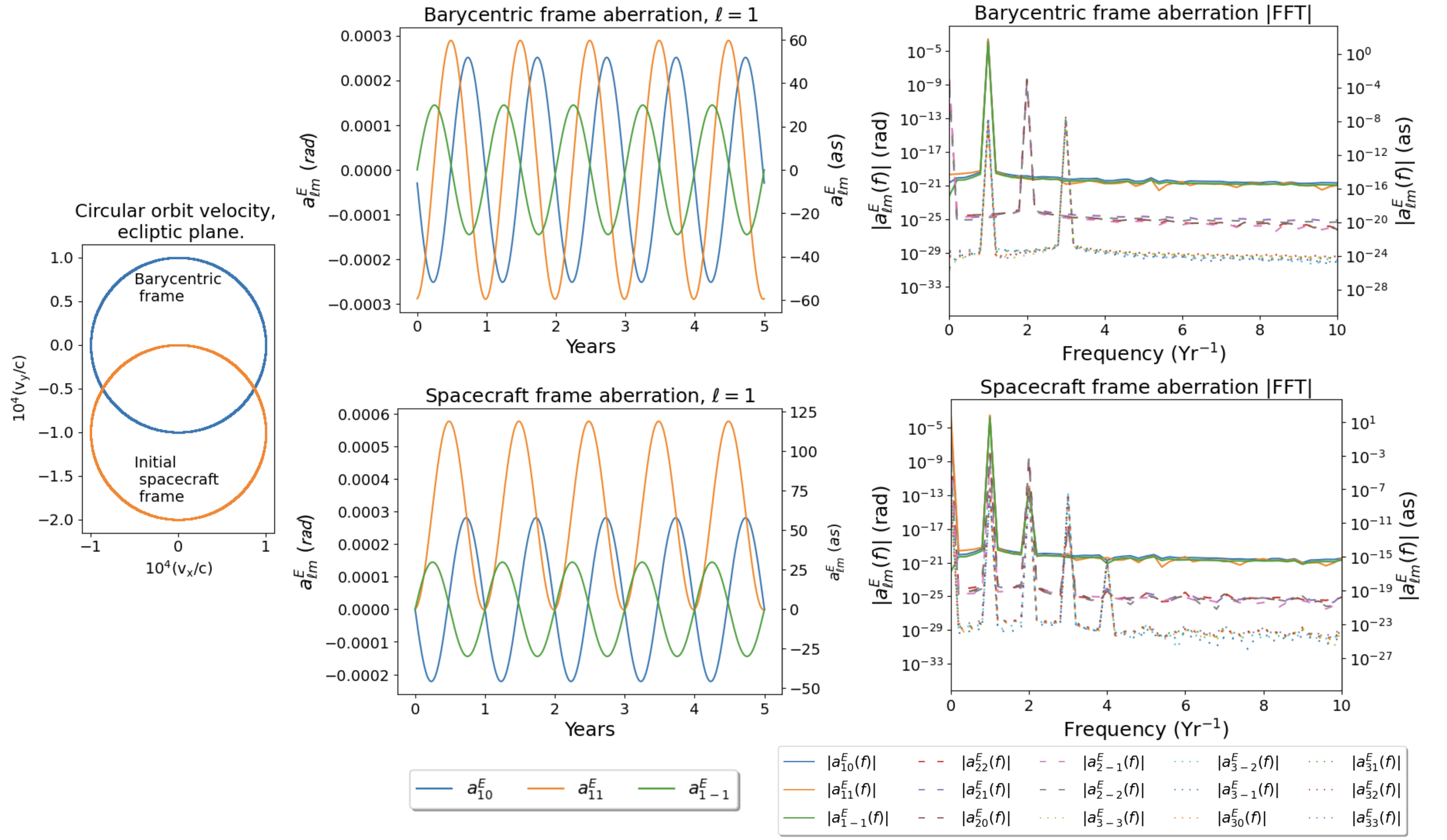}
\caption{\label{fig:Circular_Orbit_Aberration} A summary of relativistic aberration of apparent star positions for an idealized perfectly circular Earth-like spacecraft orbit with constant orbital speed. The top right plots show aberration relative to the (never observed) barycentric frame, and the bottom right plots show aberration relative to the natural observer frame, constructed by relativistically subtracting the spacecraft's velocity at the time of its initial science observation from its barycentric orbital velocity over the full mission. The modeled orbital velocity lies entirely in the Ecliptic plane, and the coordinate z-axis stays (unrealistically) fixed on the Galactic equator at longitude $0$. The middle plots show the time evolution of the tangential aberration of stars to first order, which consists solely of E-mode vector spherical harmonics at $\ell=1$. The right plots show the absolute value of a Discrete Fourier Transform of the tangential aberration modes up to third order. Solid lines show the first order $\ell=1$ E-mode amplitudes, dashed lines show the second order $\ell=2$ E-mode amplitudes, and dotted lines show the third order $\ell=3$ E-mode amplitudes. The time sampling was carefully chosen so that the frequencies correspond to precise multiples of fifths of a year. The top right plot clearly demonstrates, to double machine precision, the expected behavior that, in a barycentric frame, the highest frequency occupied by aberration modes at angular scale $\ell$ is $\ell/T$. In the more realistic spacecraft frame, the pattern is similar, but each angular mode picks up additional lower frequencies and an extra contribution at $f =(\ell+1)/T$, with an amplitude that is lower by a factor of $\beta^2$.}     
\end{figure*}

The time evolution of aberration, even up to third order, is also fairly simple for a precisely circular Earth-like orbit. In a barycentric reference frame, the circular orbit would have a constant $\beta\approx10^{-4}$, so that the only time dependence would come from $Y_{\ell m}(\theta_v(t),\phi_v(t))$ evaluated at the current velocity direction, which would span a great circle over the course of the full orbit. Since the Fourier transform of a spherical harmonic along a great circle has highest angular frequency $\ell$ (and potentially lower angular frequencies $\ell - 2n$, down to $\ell=0$ or $1$ \citep{pollaine2003measuring}), the highest temporal frequency at which modes at angular scales $\ell$ should vary is $\ell/T$, where $T$ is the spacecraft orbital period. In the actually observed coordinate frame referenced to the initial snapshot of star positions at time $t_0$, the spacecraft velocity is boosted by its (negative) initial velocity. The net result is similar to the barycentric frame, except that each angular mode has all lower frequency harmonics down to zero and also gains an extra high frequency component at $f=(\ell+1)/T$, with an amplitude reduced by $\sim\beta^2$. A summary is plotted in Figure \ref{fig:Circular_Orbit_Aberration}. Therefore, in the highly unrealistic scenario where one's orbit is precisely circular with an exactly known orbital period, and where the telescope is somehow pointing consistently in exactly the same direction, one can simply throw away a few $\ell=2$ E-mode measurements at low harmonics of the orbital period and keep all $\ell=2$ B-modes to fully remove the effect of aberration to well below the GWB. 

\begin{figure*}[ht!]
    \centering
    \includegraphics[width=\textwidth]{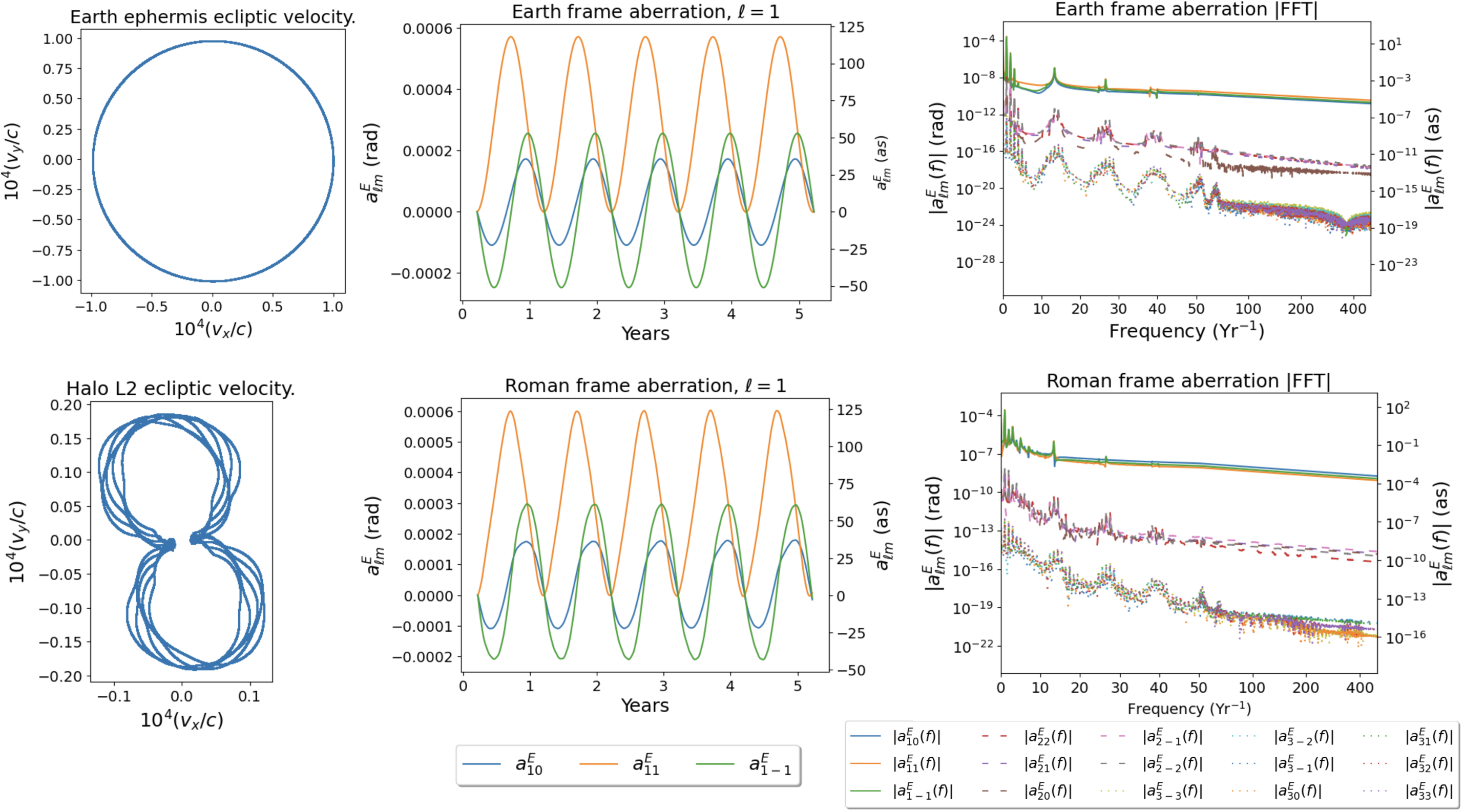}
\caption{\label{fig:Earth_Roman_Aberration} A summary of relativistic aberration of stars for a realistic Earth-like orbit computed from ephemerides (ecliptic velocity components plotted on the top left) and for \textit{Roman}'s orbit, computed as the relativistic sum of velocities from the Earth orbit and \textit{Roman}'s predicted L2 halo orbit (ecliptic velocity components of the L2 halo orbit plotted on the bottom left). The top middle and right plots show aberration for Earth's orbit in the natural observing frame, constructed by relativistically subtracting Earth's velocity at the time of its initial observation from its barycentric orbital velocity over the full 5 years considered. As in Figure \ref{fig:Circular_Orbit_Aberration}, the coordinate z-axis stays (unrealistically) fixed, but the orbital velocity is no longer in a single plane, since the Earth's orbit about the Earth-Moon center of mass perturbs it out of the ecliptic plane. The middle plots show the time evolution of the tangential aberration of stars to first order, which consists solely of E-mode vector spherical harmonics at $\ell=1$. Though they appear simply periodic by eye, a more complex picture emerges from the right plots, which show the absolute value of a Discrete Fourier Transform of the tangential aberration modes up to third order.  Both right-most plots use a mixed linear and log spacing on the frequency axis, which transitions to log spacing above a frequency of $50\,\mathrm{yr^{-1}}$. A few salient features are notable about the top-right plot. First, there are more harmonic spikes between $1\,\mathrm{yr^{-1}}$ and $10\,\mathrm{yr^{-1}}$, likely due to the ellipticity of Earth's orbit. Second, there are prominent broad spikes around $13.4\,\mathrm{yr^{-1}}$ and higher harmonics of that frequency. These come from small perturbations to the Earth's solar orbit from its 27.3 day orbit about the center of mass of the Earth-Moon system. Although an attempt was made to sample time so that a year corresponds precisely to a single Fourier mode, there is considerable spectral leakage, likely from the Moon-Earth orbital frequencies, leading to a floor of power at all frequencies. The bottom right plot, which includes \textit{Roman}'s halo orbit, has an even higher floor of spectral leakage, likely due to periodic components of the L2 orbit that are not exact multiples of the time sampling. Several extra poorly resolved spikes from the Halo orbit are visible on the bottom right plot between $\sim5\,\mathrm{yr^{-1}}$ and $\sim12\,\mathrm{yr^{-1}}$. Note that the magnitudes in these plots should not be taken as a straightforward prediction of the magnitude of measurable aberration, since they do not account for the considerable reduction induced by telescope counter-rotation to track guide stars (illustrated in Figure \ref{fig:dva-spatial_order1}) Also note that this model does not include centripetal acceleration of the solar system toward the Galactic center, which was measured by VLBI and by \textit{Gaia} \citep{Titov_2011, 2021A&A...649A...9G, 2026arXiv261203167H}, and should produce a secular drift of about $5\,\mathrm{\mu as/yr}$ in $\ell=1$ E-modes pointed towards the galactic center. }    
\end{figure*}

To achieve some semblance of realism, we must complicate this picture by three effects. First, Earth's true orbit is elliptical and not strictly periodic over a year, due to perturbations from other celestial bodies, primarily the Moon. Furthermore, \textit{Roman} is in an L2 halo orbit, which is even less periodic. Second, no telescope has yet been invented that can stay in a precisely non-rotating frame, and if we wish to retain full vector information about GWB deflections, then the effects of rotation on both the un-aberrated star positions and on their aberrations must be included to well beyond first order, due to the small size of the GWB. Third, all single field telescopes lack the angular resolution to separate large-scale $\ell$ modes at the same non-zero $|m|$ from each other without sacrificing nearly all of their astrometric statistical power. We will address issues 2 and 3 in the coming sections, but first, to address issue 1, Figure \ref{fig:Earth_Roman_Aberration} plots the expected magnitudes of aberration for a much more realistic Earth orbit, computed from ephemerides. It also plots a prediction of aberration for \textit{Roman}'s orbit, computed by relativistically adding the velocities of \textit{Roman}'s L2 Halo orbit to the Earth orbit.

\subsection{Including Telescope Rotation}\label{subsec:rotation}

Absent a major engineering effort, all telescopes are to some degree rotating, whether they are in space or on celestial bodies. We model rotation of both the velocity aberration term and the original star position with Rodrigues' formula. If $\hat{r}$ is the un-rotated star position, an arbitrary rotation can be written as
\begin{equation}\label{eq:rodrigues}
\begin{split}
    \hat{r}_{\mathrm{rot}} &= \hat{r}\cos(\omega) + (\hat{k} \times \hat{r}) \sin(\omega) + \hat{k}(\hat{k}\cdot\hat{r}) \left(1 - \cos(\omega) \right) \\
    &= \hat{r} + (\hat{k} \times \hat{r}) \sin(\omega) + \hat{k}\times(\hat{k} \times \hat{r}) \left(1 - \cos(\omega) \right),
\end{split}
\end{equation}
where $\omega$ is the rotation angle and $\hat{k}$ is the axis of rotation. The rotational axis unit vector $\hat{k}$ can be written in real vector spherical harmonics as 
\begin{equation}
    \hat{k} = \sqrt{\frac{4\pi}{3}}\left[ k_x(\vec{Y}^R_{11} + \sqrt{2}\vec{Y}^E_{11}) + k_y(\vec{Y}^R_{1-1} + \sqrt{2}\vec{Y}^E_{1-1}) + k_z(\vec{Y}^R_{10} + \sqrt{2}\vec{Y}^E_{10})\right].
\end{equation}
The un-rotated star positions can also be expanded in real vector spherical harmonics as $\hat{r}(t) = \sqrt{4\pi}\vec{Y}^R_{00} + \vec{\Delta r_{ VA}}(t)$, where the second term follows the aberration formulas \ref{eq:aberration_z_sh_expansion} and \ref{eq:DVA_v_z_to_theta_phi}. From these expansions and Rodrigues' rotation formula, it is clear that the rotated star positions will depend on the cross-product of vector spherical harmonics, which can be computed with the appropriate Wigner-j symbols, as detailed in appendix \ref{Appendix:VSH_cross_product_coupling}. 
For instance, the rotation of un-aberrated star positions can be computed via the action of Rodrigues' formula on $\sqrt{4\pi}\vec{Y}^R_{00}$. Following the formulas derived in appendix \ref{Appendix:VSH_cross_product_coupling}, a rotation about the z-axis yields
\begin{equation}
\begin{split}
    \hat{r}_{\mathrm{rot-z}} &=\sqrt{4\pi}\vec{Y}^R_{00} + \sqrt{\frac{8\pi}{3}}\vec{Y}^B_{10}\sin(\omega) 
    +\left( \frac{4\sqrt{5\pi}}{15}\vec{Y}^R_{20} - \frac{4\sqrt{\pi}}{3}\vec{Y}^R_{00} + \frac{2\sqrt{30\pi}}{15}\vec{Y}^E_{20}\right)\left(1 - \cos(\omega)\right).
\end{split}
\end{equation}
The Wigner-D matrix can then be used to generalize to an arbitrary rotational axis. The tangential component of apparent motion due to an arbitrary rotation is therefore equal to
\begin{equation}
\begin{split}
    &\vec{\Delta r}_{\perp \mathrm{rot}}(t) = \sin(\omega(t))\sum_{m} D_{m0}^{1}(\theta_k(t),\phi_k(t))\sqrt{\frac{8\pi}{3}}\vec{Y}^B_{1 m}(\theta,\phi)\\
    &+\left[1 - \cos(\omega(t))\right]\sum_{m} D_{m0}^{2}(\theta_k(t),\phi_k(t))\frac{2\sqrt{30\pi}}{15}\vec{Y}^E_{2 m}(\theta,\phi),
    \end{split}
\end{equation}
where $\theta_k$ and $\phi_k$ are the coordinates of the rotation axis in the telescope's frame at time $t_0$, $\omega(t)$ is the magnitude of the rotation angle, and $D_{m0}^{\ell}$ is given by equation \ref{eq:Wigner_mat_mprime=0}. The above formula is exact, and a Taylor expansion in the small rotation angle shows that the leading order rotation terms (and all odd order terms) consist of $\ell=1$ B-mode harmonics, while the second order terms (and all even order terms) are $\ell=2$ E-mode spherical harmonics.

Next, we compute the rotated velocity aberration by directly applying equation \ref{eq:rodrigues} to the previously derived aberration E- and R- modes, again using the formula derived in appendix \ref{Appendix:VSH_cross_product_coupling} to compute the cross-products. In appendix \ref{Appendix:full_3rd_order_expansion}, we compute all terms that are transverse to the unit sphere and third order or lower in the small parameters $\beta$ and $\omega$. The first order terms can be written down simply as 
\begin{equation}\label{eq:DVA_first_order_text}
    \sqrt{\frac{8\pi}{3}}\Biggl[\beta_x\vec{Y}^E_{11} + \beta_y\vec{Y}^E_{1-1} +\beta_z\vec{Y}^E_{10}
    +\omega_x\vec{Y}^B_{11} + \omega_y\vec{Y}^B_{1-1} +\omega_z\vec{Y}^B_{10}\Biggr].
\end{equation}
There is a clear symmetry between the 1st order rotation and aberration terms. On small fields of view, like \textit{Roman}'s $0.5^{\circ}$, or even moderate fields of view, like \textit{Kepler}'s $10^{\circ}$, $\vec{Y}^E_{11}\approx\vec{Y}^B_{1-1}$ and $\vec{Y}^E_{1-1}\approx-\vec{Y}^B_{11}$, while $\vec{Y}^E_{10}$ is orthogonal to $\vec{Y}^B_{10}$. The net result of tracking guide stars will therefore approximately be $\omega_x \approx \beta_y$ and $\omega_y \approx -\beta_x$, while $\omega_z\approx0$, because aberration in the $\hat{z}$ direction cannot be canceled by rotation. A summary of this effect for a \textit{Roman}-size field of view is shown in Figure \ref{fig:dva-spatial_order1}. 

The full second and third order terms are quite long and can be found in equations \ref{eq:DVA_2nd_order} and \ref{eq:DVA_3rd_order} of appendix \ref{Appendix:full_3rd_order_expansion}. An important result from them is that first order rotation of first order aberration E-modes leads to second order B-modes at $\ell=2$. These, combined with the second order aberration and rotation E-modes at $\ell=2$, cover the full set of $\ell=2$ spherical harmonics, where the bulk of the gravitational wave signal resides. Since this second order DVA is much larger than expected gravitational waves, it is critical to model or fit the DVA with sufficient precision, or to find a way to circumvent it. For idealized simultaneous full sky observations, spherical harmonics are orthogonal and can therefore be measured independently. In that case, one simple way to remove DVA to below the noise level is to measure the first order $\ell=1$ modes, which are free of gravitational wave signal, and use them to fit for the boost and rotation angles, via equation \ref{eq:DVA_first_order_text}. From these fits, one can model the higher order DVA terms at $\ell\geq2$ to well below the noise level, using equations \ref{eq:DVA_2nd_order} and \ref{eq:DVA_3rd_order}. Unfortunately, this idealized scenario describes neither \textit{Gaia}, which measured the full sky slowly over 63 day periods while its orbital velocity changed, nor \textit{Kepler} or \textit{Roman}, which measure(d) small fixed fields on the sky. 

\subsection{Circumventing DVA for a fixed single-field Telescope}
\begin{figure*}[ht!]
    \centering
    \includegraphics[width=\textwidth]{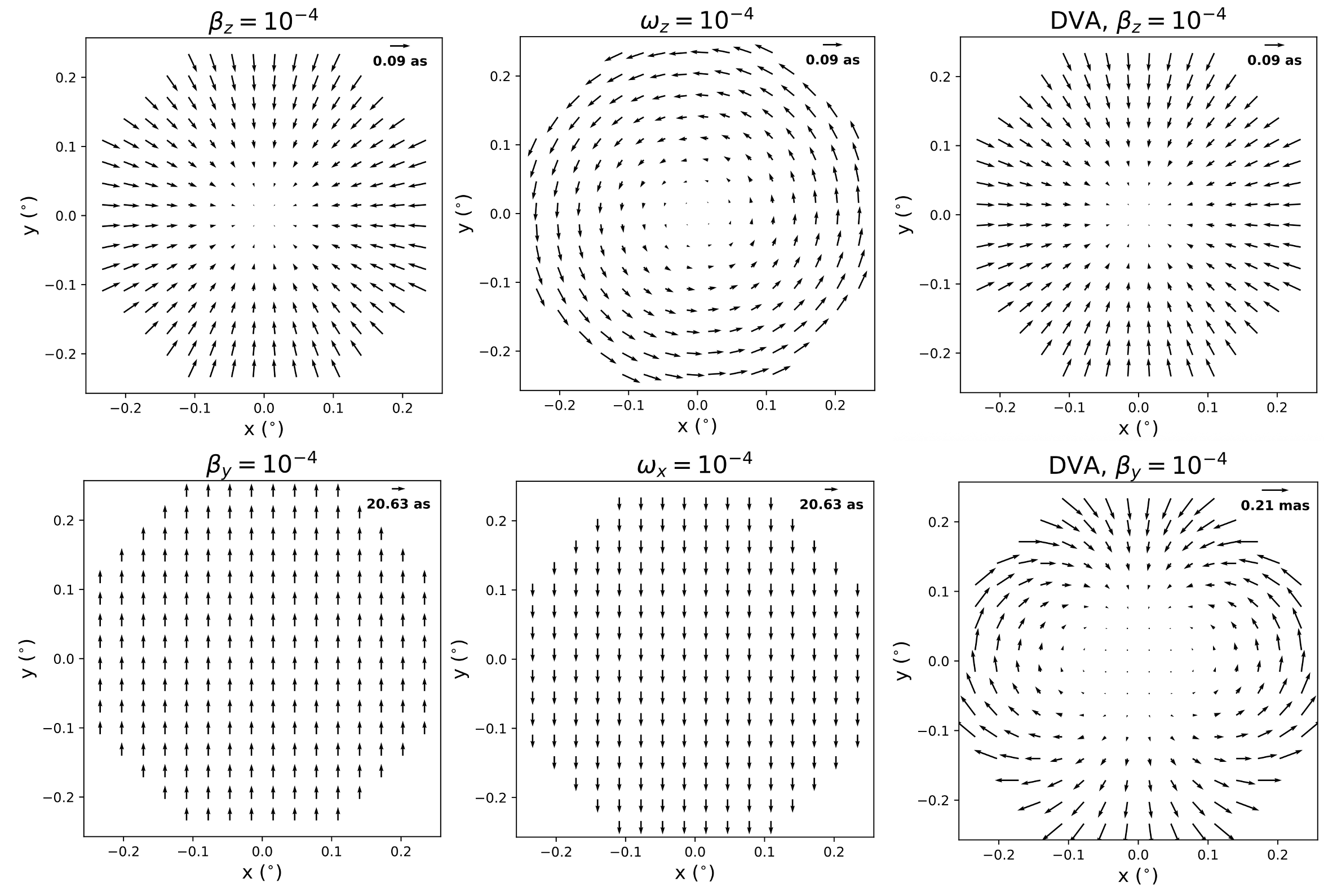}
    \caption{First order spatial effect of relativistic velocity aberration (left), rotation (middle), and expected differential velocity aberration (right, computed as the sum of aberration plus a rotation mode that minimizes motion of guide stars at the outside of the field, if possible). All modes are shown on a $0.53^{\circ}$ field of view (similar to \textit{Roman}) and for velocities in: (top) the field center direction (z), and (bottom) a perpendicular direction (y). All first order aberration and rotation modes are $\ell=1$ modes (E-modes for aberration and B-modes for rotation) at $m=1$ for x, $m=-1$ for y, and $m=0$ for z. In both the top and bottom row, the magnitude of the velocity is $\sim30\,\mathrm{km/s}$, similar to Earth's velocity about the solar system barycenter. Aberration due to velocity in the field center (z) direction (top) cannot be countered by any rotation, so the DVA effect is the same as the aberration effect, and no rotation is applied (we plot a first order z-rotation in the middle column of the top row for completeness, but the telescope will not rotate significantly about the z-axis, since such a rotation would only move the guide stars further from their original positions). Aberration due to velocity in the y direction (bottom) can be largely cancelled by a counter-rotation about the x-axis, but only partially, leaving a residual. We do not show the effect of velocity in the x-direction, but the spatial patterns are identical to 90-degree rotated modes for the y-velocity direction (but the proper counter-rotation is about the $-y$ axis, due to the right hand rule). From the scale of the DVA modes, one can see that DVA due to velocity in the field center (z) direction will tend to dominate, creating a mostly divergence-like pattern when viewed with the naked eye. At about $500$ times lower amplitude (for \textit{Roman}), the x and y DVA modes are significantly smaller, but, with millions of stars per field, they are still easily measurable above the expected noise level. More generally, the magnitude in radians of first order z and x/y DVA mode deflections is $\beta_z \frac{\theta}{\sqrt{2}}$ and $\beta_{x/y}\frac{\theta^2}{2\sqrt{3}}$, where $\theta$ is the radius of the field of view in radians. In principle, the full 3D spacecraft velocity and rotation angles, relative to some initial observation, are measurable from these modes. However, for a small field of view, the signal to noise ratio is not high enough to model the DVA below the GWB level in modes with $|m|\leq1$. Furthermore, any component of the gravitational wave signal at $\ell=2$ and $|m|\leq1$ will be, to high precision, spatially indistinguishable from first order aberration or rotation. Fortunately, the $\ell=2$ and $|m|=2$ GWB modes are distinguishable from first order DVA on the partial sky due to their distinct azimuthal structure, and they are almost completely un-biased by higher order DVA due to guide star tracking. }
    \label{fig:dva-spatial_order1}
\end{figure*}

For real instruments with limited fields of view, avoiding DVA appears to be more complicated. Figure \ref{fig:dva-spatial_order1} shows that spacecraft velocity and telescope rotation angles can still be measured on the partial sky with DVA modes, but guide star tracking greatly reduces their magnitude and signal-to-noise ratio, challenging the notion that second order DVA effects can be removed to sufficient precision. Furthermore, for small or moderate fields of view, the differences between vector spherical harmonics of the same $m$ value and type (either E- or B-), but different low $\ell$ values, are so small (except for normalization factors) that they cannot be measured independently without a tremendous sacrifice of precision. In addition, as with partial sky CMB polarization measurements \citep{PhysRevD.67.023501, 2007PhRvD..76d3001S}, most modes that are obviously E- and B- modes on the full sky become ambiguous ($\vec{Y}^E_{\ell |m|}\approx\vec{Y}^B_{\ell -|m|}$ and $\vec{Y}^E_{\ell -|m|}\approx-\vec{Y}^B_{\ell |m|}$) except for the $m=0$ modes, which retain their obvious E/B orthogonality. In summary, on any small approximately circular patch of sky, for all reasonably low $\ell$,

\begin{equation}\label{eq:coupling_approximate}
\vec{Y}^E_{\ell m} \approx
\begin{cases} \vec{Y}^B_{\ell -m} \approx a\vec{Y}^E_{\ell' m} \approx  a\vec{Y}^B_{\ell' -m}& \text{if $m>0$}\\
-\vec{Y}^B_{\ell -m} \approx a\vec{Y}^E_{\ell' m} \approx  -a\vec{Y}^B_{\ell' -m}& \text{if $m<0$}\\
a\vec{Y}^E_{\ell' m} \not\approx a\vec{Y}^B_{\ell' m}& \text{if $m=0$}
    \end{cases},
\end{equation}
where $a$ is a positive $\ell$-dependent normalization factor.
This means that gravitational wave contributions to vector spherical harmonic modes with $|m|\leq1$ cannot be spatially distinguished from first order DVA, and can therefore only be used without DVA bias if the telescope pointing direction and velocity are already known to exquisite precision. In contrast, the $\ell=2$, $m=\pm2$ modes are orthogonal to 1st order DVA, due to their more rapid azimuthal variation. This fact alone would not be enough for an un-biased GWB measurement using these modes, since there are generally large second order DVA modes at $|m|=2$, but there is a remarkable cancellation that occurs due to guide star tracking. Guide star tracking causes the second order aberration E-mode to be mirrored by an equal second order rotation E-mode, doubling its amplitude. These 2 terms are then almost precisely canceled by a second order B-mode produced by the first order rotation of the first order aberration E-mode. To demonstrate, we write out the terms from equation \ref{eq:DVA_2nd_order} for E-modes at $\ell=2$, $m=2$ and for the nearly indistinguishable B-modes at $\ell=2$, $m=-2$. They are
\begin{equation}\label{eq:DVA_cancellation_example_E22}
    \frac{\sqrt{10\pi}}{10}(\beta_y^2 - \beta_x^2)\vec{Y}^E_{22} + \frac{\sqrt{10\pi}}{10}(\omega_x^2 - \omega_y^2)\vec{Y}^E_{22} - \frac{\sqrt{10\pi}}{5}(\omega_x\beta_y + \omega_y \beta_x)\vec{Y}^B_{2-2},
\end{equation}
where the first term is second order aberration, the second term is second order rotation, and the third term is first order rotation of first order aberration. Due to the small field of view, $\vec{Y}^E_{22}\approx\vec{Y}^B_{2-2}$. Due to guide star tracking, $\omega_x \approx \beta_y$ and $\omega_y \approx -\beta_x$. The net result is that the second order DVA terms nearly exactly cancel!\footnote{Interestingly, this fortuitous cancellation depends on using the full relativistic formula for aberration, since the classical formula would double the first term in equation \ref{eq:DVA_cancellation_example_E22} and leave the others unchanged. It appears that Einstein is subtle but not malicious.} Remarkably, a similar full cancellation of terms occurs at third order. The pattern appears to also be true for $\ell=3$ modes with $|m|\geq 2$. The end result is that modes with sufficiently rapid azimuthal variation, $|m|\geq2$, are not just spatially distinct from first order rotation and aberration, but they are also nearly completely un-biased by DVA to at least 3rd order for any fixed-field telescope where rotation approximately cancels aberration. These are the modes we shall aim to measure. 

In Section~\ref{section:Simulations}, fourth order accurate aberration simulations with realistic astrometric errors on guide stars (and thus on telescope rotation) confirm that these $|m|=2$ modes are un-biased by DVA to the expected level of the NANOGrav GWB signal, even without any DVA fitting and subtraction. A small bias, well below the noise level but at the gravitational wave level, appears if we include realistic astrometric noise on the initial star positions, and thus on the unit vector directions of the spherical harmonic templates computed at the initial star positions. Our simulations show that this bias can be removed by fitting for DVA at each time step and then averaging DVA-removed residual star positions over time to attain a less noisy estimate of the initial star positions and therefore of the spherical harmonic templates (see section \ref{subsec:reducing_noise_on_templates}).

\section{GWB Sensitivity with Partial Sky Fixed-Field Astrometry}\label{section:accurate_sensitivity_curves}
\subsection{Sensitivity of partial sky DVA-free Modes}
\begin{figure*}[ht!]
    \centering
    \includegraphics[width=\textwidth]{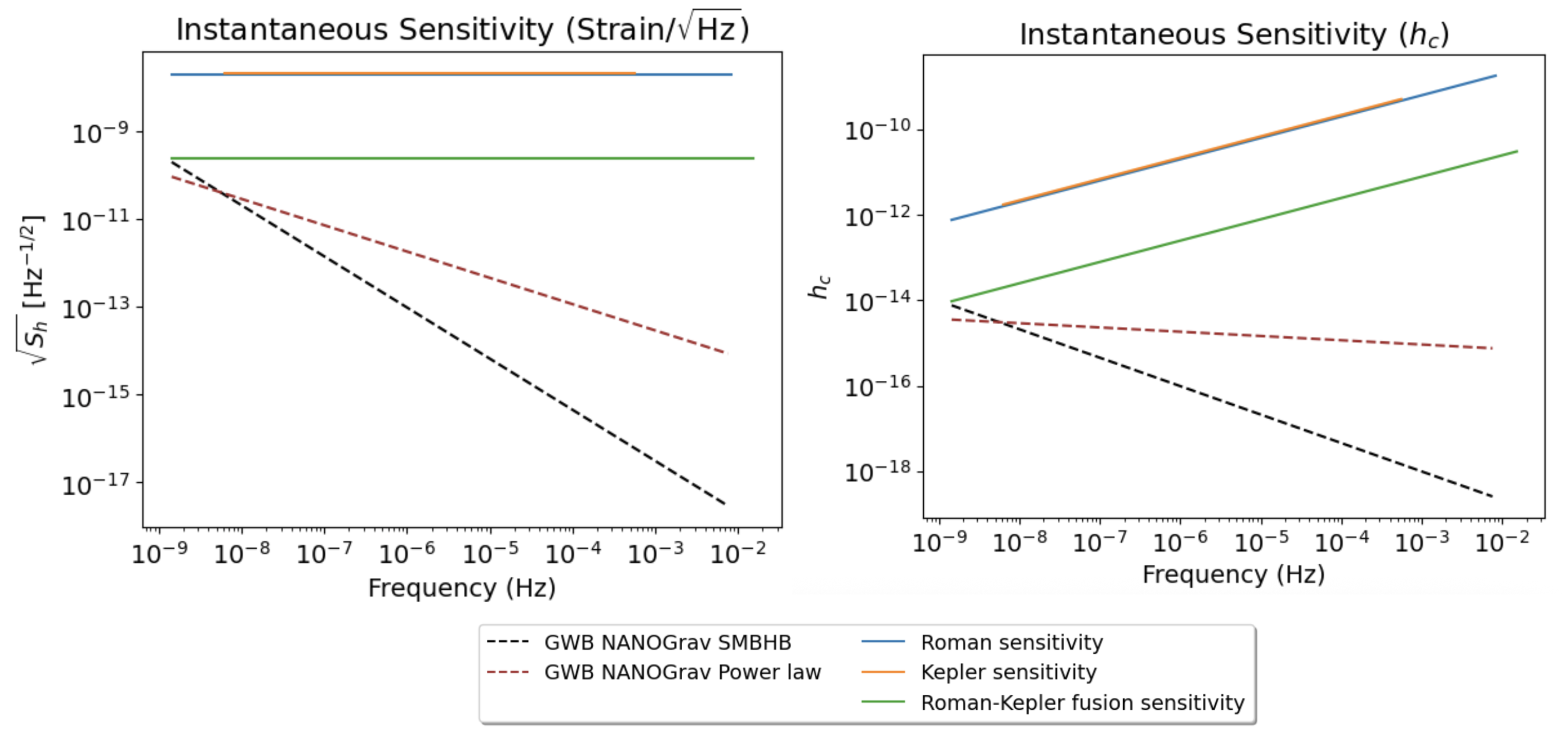}
    \caption{The instantaneous strain sensitivity of \textit{Roman}, \textit{Kepler}, and a hypothetical observation of a single field with a \textit{Kepler}-like $10^{\circ}$ field of view and a \textit{Roman}-like cadence and sensitivity, achieving $\sqrt{2}\times1.1\,\mathrm{mas}$ errors on an assumed $10^{8}$ stars every $66$ seconds. Also plotted is the NANOGrav GWB fit, assuming a SMBHB frequency dependence. The sensitivity follows equation \ref{eq:instantaneous_sensitivity_DVA_free}, which uses only the DVA-free modes.}
    \label{fig:instantaneous_sensitivity}
\end{figure*}

We have shown that a single fixed-field telescope can measure gravitational waves without DVA bias in the two independent $\ell=2$, $|m|=2$ spatial modes. We now seek to accurately predict the precision one can achieve with partial sky observations of these modes.
The mode coupling and covariance matrices on the partial sky can be computed from a simple linear noise/signal model,
\begin{equation}
    \vec{d}(\hat{r}_i,t) = \sum_{\ell,m} \vec{Y}^Q_{\ell m}(\hat{r}_i)a^Q_{\ell m}(t) + \vec{n}(\hat{r}_i,t).
\end{equation}
Minimizing chi-squared, the optimal estimate for each spherical harmonic amplitude is given by
\begin{equation}
\hat{a}^Q_{\ell m}(t) = \sum_{Q',\ell',m'} \left[K_{Q \ell m,Q'\ell' m'} \right]^{-1}\sum_{\hat{r}_i} \frac{2}{\sigma_{\theta}^2}\left[\vec{Y}^{Q'}_{\ell' m'}(\hat{r}_i)\cdot \vec{d}(\hat{r}_i,t)\right],
\end{equation}
where the astrometric covariance per snapshot per star in each of 2 orthogonal focal plane directions, $\frac{\sigma_{\theta}^2}{2}$, is assumed to be un-correlated between different stars, times, and directions. Then the coupling matrix, $K_{Q \ell m,Q'\ell' m'}$, is given by
\begin{equation}\label{eq:coupling_matrix}
\begin{split}
    K_{Q \ell m,Q'\ell' m'} &= \sum_{\hat{r}_i}\frac{2}{
    \sigma_{\theta}^2}\vec{Y}^Q_{\ell m}(\hat{r}_i) \cdot \vec{Y}^{Q'}_{\ell' m'}(\hat{r}_i)\\ &\approx \frac{2N_*}{\sigma_{\theta}^2 \Omega_{F.o.v.}} \int_{F.o.v.}\vec{Y}^Q_{\ell m}(\hat{r}) \cdot \vec{Y}^{Q'}_{\ell' m'}(\hat{r}) d\Omega.
    \end{split}
\end{equation}
n the last line, $\Omega_{F.o.v.}$ denotes the angular area of the telescope's field of view, and we have approximated the density of stars as even. In principle, the covariance matrix on individual vector spherical harmonics can be obtained by inverting $K_{Q \ell m,Q'\ell' m'}$. In practice, the matrix is almost singular, due to the partial sky coupling summarized in equation \ref{eq:coupling_approximate}. We therefore abandon attempts to separate different polar angular scales, $\ell$, and E/B modes with non-zero $m$ values of the same magnitude and opposite sign. However, modes retain precise orthogonality between different $|m|$ magnitudes on a perfectly circularly symmetric field with an even star distribution, and they retain  approximate orthogonality on near-even star fields with square or rectangular shapes with aspect ratios on the order of 1. In those latter more realistic cases, the coupling matrix between different $|m|$ modes can be inverted to fully orthogonalize the separate $|m|$ modes, without a significant change in sensitivity.
To compute sensitivity, equation \ref{eq:coupling_matrix} suggests we modify our full-sky formula by replacing the full-sky squared spherical harmonic average, $\frac{1}{4\pi}$, with the same average over the telescope's partial sky field of view. Approximating the field as circularly symmetric, and assuming $\theta\ll 1\,\mathrm{rad}$, the average value of the DVA-free $\ell=2$, $|m|=2$ spherical harmonic modes across the field is
\begin{equation}
    \left< \vec{Y}^Q_{2 \pm2} \cdot \vec{Y}^Q_{2 \pm2} \right>_{f.o.v.} = \frac{1}{\Omega_{\mathrm{f.o.v.}}}\int \vec{Y}^Q_{2 \pm2} \cdot \vec{Y}^Q_{2 \pm2} d\Omega = \frac{5 \theta^2}{16\pi} + \mathcal{O}\left(\theta^4\right),
\end{equation}
where $\theta$ is the radius of the circular field of view. Replacing $\frac{1}{4\pi}$ with $\left< \vec{Y}^Q_{2 \pm2} \cdot \vec{Y}^Q_{2 \pm2} \right>_{f.o.v.}$, the expected noise on a single snapshot is
\begin{equation}\label{equation:noise_partial_DVA_free_modes_time_space}
    \left< a^{Q}_{2 \pm 2}(t)a^{Q}_{2 \pm 2}(t')\right>_{\mathrm{noise}} = \frac{8 \pi}{5 } \frac{\sigma_{\theta}^2}{ \theta^2 N_*}\delta_{tt'}.
\end{equation}
A similar exercise can be done in Fourier transform space, where one can compute both the expected noise and the GWB signal contribution. 
\begin{equation}
     \left< a^{Q}_{2 \pm 2}(f)a^{Q}_{2 \pm 2}(f')\right> = \left(2 \sum_{\ell\geq2} A(\ell) C^{\rm GWB}_{\ell}(f) + \frac{16 \pi \sigma_{\theta}^2 \Delta t}{5 \theta^2 N_*}\right) \delta_{f f'}.
\end{equation}
Although the DVA-free mode template is explicitly an $\ell=2, m=\pm2$ spherical harmonic, we also sum over the $\ell=3,4,5,... $ modes with $m=\pm2$, since they are nearly indistinguishable from the $\ell=2, m=\pm2$ mode on the partial sky, and will also contribute some GWB power. Technically the sum over angular modes gets truncated at some $\ell$, when the $\theta$-dependence starts to significantly deviate from the linear dependence of the $\ell=2$ mode over the small field of view. However, the steep GWB angular power-law ($ C_{\ell}(f) \appropto\frac{\ell^{-4.921}}{2\ell+1}$) takes the sum to zero before this is relevant for most telescopes. The GWB contribution at each $\ell$ will be $2A(\ell)C_{\ell}(f)$, where the factor of two comes from the fact that power from E- modes at $m=\pm 2$ and B-modes at $m=\mp 2$ both contribute with nearly identical angular patterns on the partial sky. The $A(\ell)$ factor is given by
\begin{equation}
    A(\ell) = \frac{\int \vec{Y}^Q_{\ell \pm2} \cdot \vec{Y}^Q_{\ell \pm2} d\Omega}{\int \vec{Y}^Q_{2 \pm2} \cdot \vec{Y}^Q_{2 \pm2} d\Omega}.
\end{equation}
$A(2)=1$, since the $\ell=2$ gravitational wave power contribution per mode is properly normalized by construction. Contributions from $\ell>2$ modes are slightly enhanced, due to their steeper slope in the $\theta$-direction. To second order in $\theta$, $A(3) = 3.5$, $A(4) = 8.1$, and $A(5) = 15.4$. The steep $C_{\ell}(f)$ angular power-law still brings their contribution quickly to almost zero for $\ell>5$. Computing the sum up to $\ell=5$, and using equation \ref{eq:full_cl_eq} to relate $C_{\ell}(f)$ to the GWB 1-sided strain spectral density $S_h(f)$, 
\begin{equation}
     \left< a^{Q}_{2 \pm 2}(f)a^{Q}_{2 \pm 2}(f')\right> \approx \left(0.55 S_h(f) + \frac{16 \pi \sigma_{\theta}^2 \Delta t}{5 \theta^2 N_*}\right) \delta_{f f'}.
\end{equation}
This equation allows us to compute an effective sensitivity curve. Since one can measure 2 orthogonal modes of this type, the effective 1-sided strain noise spectral density is
\begin{equation}\label{eq:instantaneous_sensitivity_DVA_free}
S_n(f) \approx \frac{1}{0.55\sqrt{2}}\frac{16 \pi \sigma_{\theta}^2 \Delta t}{5 \theta^2 N_*}.
\end{equation}
Figure \ref{fig:instantaneous_sensitivity} plots this sensitivity for \textit{Roman}, \textit{Kepler}, and a hypothetical fusion experiment combining the most advantageous aspects of each.

\subsection{Time-Integrated Sensitivity with Uneven Sampling}
The nominal program for the \textit{Roman} Galactic Bulge Time Domain Survey consists of six 70.5-day observing periods spaced out over five years, with months-long gaps between them, including a long nearly three-year gap in the middle. A search for single-source gravitational wave signals must account for these gaps by, for example, computing a frequency-frequency coupling matrix, by implementing a Lomb-Scargle periodogram, or, in the case of searches for sources with non-negligible time-evolution, reduced order quadrature methods \citep{Zhang:2026vsm}. For measurements of the gravitational wave background, where the primary aim is to search for evidence of stochastic signals with un-correlated power across broad frequency bins, a binned band-power approach is near optimal. For sufficiently large bins, the correlations between frequency bins will be small, and the main effect of the gaps in observations will be a reduction in the effective number of measured frequency modes by the duty cycle $D$, equal to about $0.23$ for \textit{Roman}'s GBTDS. Updating the full-sky time-integrated sensitivity equation to reflect the reduced number of Fourier modes due to the duty cycle and the expected sensitivity achieved on the partial sky using DVA-free $|m|=2$ modes,
\begin{equation}\label{eq:partial_sky_GWB_SN}
    \frac{S^2}{N^2} = 2T\frac{N_*^2}{\Delta t^2}D\int_{1/T}^{1/(2\Delta t)}df\frac{S_h(f)^2}{\left[\frac{16 \pi}{5\times0.55} \frac{\sigma_{\theta}^2}{\theta^2} +  S_h(f)\frac{N_*}{\Delta t} \right]^2}.
\end{equation}
In the regime where astrometric noise is dominant, one can ignore the gravitational wave self-noise (also called sample variance or cosmic variance) to find that
\begin{equation}\label{eq:partial_sky_GWB_SN_no_self_noise}
    \frac{S^2}{N^2} = \left(\frac{0.55\times5\theta^2N_*}{16\pi \sigma_{\theta}^2\Delta t}\right)^2 2DT\int_{1/T}^{1/(2\Delta t)}dfS_h(f)^2.
\end{equation}

\section{Simulations}\label{section:Simulations}
\subsection{Base Simulations}
We simulate \textit{Roman}'s observation of the six GBTDS fields as it moves in an L2 Halo Orbit. For each field, we compute an initial rotation matrix in Galactic coordinates that brings the field center to the $\hat{z}$ coordinate. We populate each $\hat{z}$-centered field with 32 guide stars in a ring around the edge of the field and with $N_{\star sim}\approx1500$ evenly distributed field stars placed at the center of $N_{side}=4096$ HEALPix \citep{2005ApJ...622..759G} pixels.  For simulations where field star noise is included, that noise is reduced from \textit{Roman}'s expected noise level by a factor of $\sqrt{\frac{N_{\star sim}}{10^7}}$, to account for the expected $10^7$ bright stars per field. For these base simulations, vector spherical harmonic projection templates are computed at the true field star positions for each field, in coordinates where $\hat{z}$ is the field center. The HEALPix centers for each star and the perfect circular symmetry of the fields conveniently keep spherical harmonic modes of different $|m|$ magnitudes exactly orthogonal to each other on the partial sky. For a real observation with slightly uneven star distributions and non-circular fields, each $|m|$-mode can be easily orthogonalized to the others without a significant penalty in precision. At each time step, star positions in Galactic coordinates are perturbed by a simulated gravitational wave background, optionally by relativistic aberration, and optionally by astrometric noise. We simulate the expected telescope re-pointing by finding the rotation matrix that minimizes the motion of the guide stars, all of which are subject to \textit{Roman}'s expected single-snapshot astrometric noise, $\sigma_{\theta} = \sqrt{2}\times1.1\,\mathrm{mas}$. This rotation matrix is then applied to all the field stars. Star positions are then measured in this rotated telescope frame at each time-step, with optionally added astrometric noise. The differences in star positions compared to their initial positions are then projected onto the vector spherical harmonic templates. 

\begin{figure*}[ht!]
    \centering
    \includegraphics[width=\textwidth]{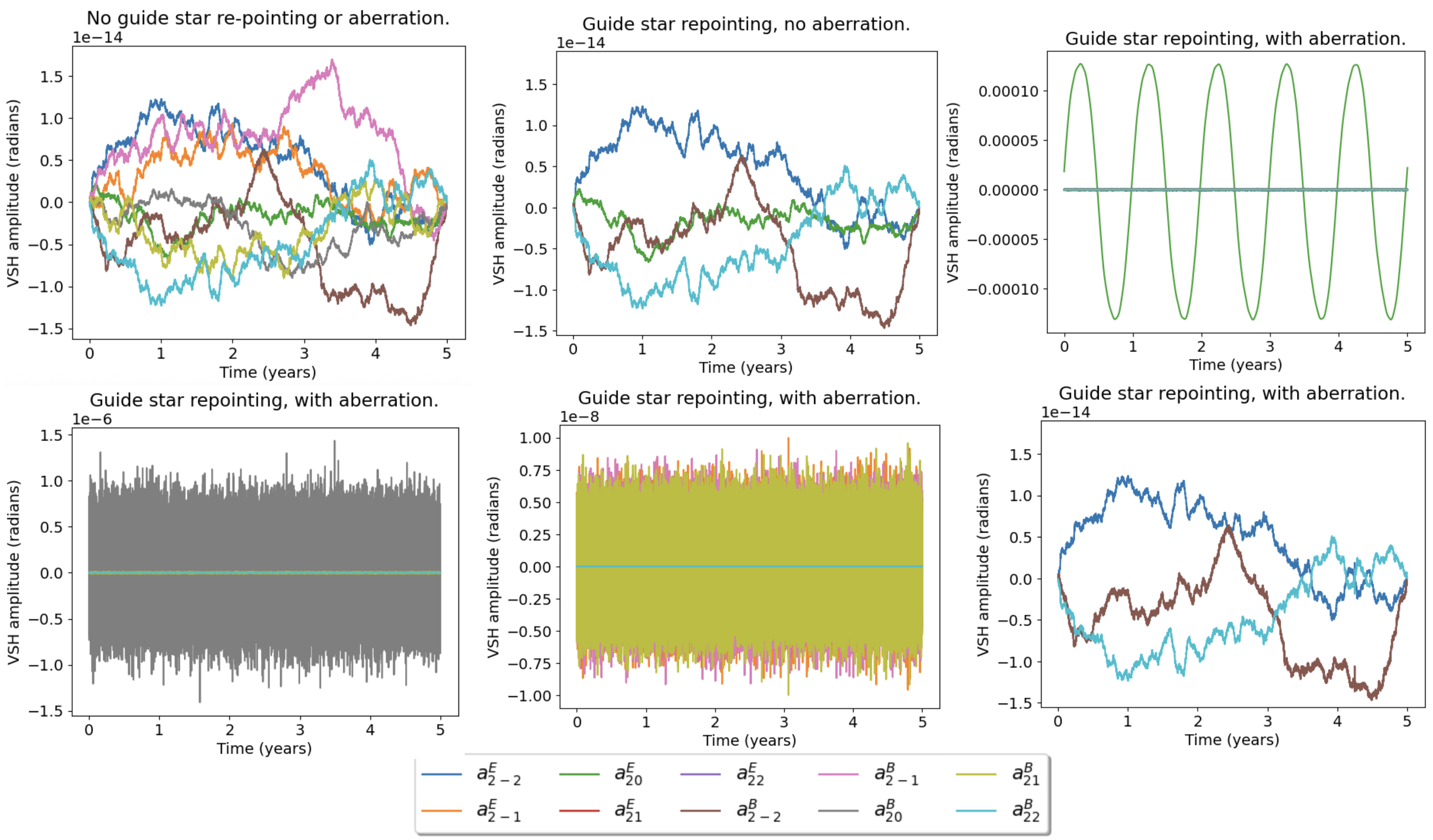}
    \caption{The amplitudes of simulated star deflections, projected onto perfectly accurate partial sky vector spherical harmonic modes, for a single circular $0.53^{\circ}$ diameter \textit{Roman} GBTDS-like field. A gravitational wave background is drawn from $\ell=2$ vector spherical harmonics (for simplicity, we ignore the sub-dominant higher $\ell$ contributions). The simulation plotted on the top left includes only gravitational wave signal and no telescope re-pointing. An inspection of the plot reveals that the measured $a^E_{\ell-|m|}$ amplitudes are nearly equal to $-a^B_{\ell|m|}$ for $|m|>0$, due to the partial sky E/B-mode ambiguity. Similarly, the $|m|>0$ $a^E_{\ell|m|}$ amplitudes are not visible, because B-mode amplitudes at $-|m|$ are nearly equal on the partial sky and are plotted on top of them. The top middle plot shows a simulation including realistic telescope re-pointing based on noisy guide stars (but no noise on field stars). Only the modes that are not dominated by noisy guide-star re-pointing are plotted. Even without relativistic aberration, the GWB signal in $|m|\leq1$ modes (except for mode $a^E_{20}$) is lost, because their deflections on small fields are nearly identical to the effects of rotation. The top right plot and all the bottom row plots show simulations that include the full DVA effect, with both telescope re-pointing and 4th order relativistic aberration. The top right plot shows that, with full DVA, the largest measured amplitude is $a^E_{20}$, which is dominated by first order relativistic aberration due to the component of orbital velocity in the field direction. Although its time-dependence is dominated by $f=1\,\mathrm{yr^{-1}}$, its full frequency structure is rich and sensitive to inaccuracies in the orbital model. Recovering the GWB in this mode would require $\sim\mu m/s$ precision on the orbital velocity. The bottom three plots progressively remove the highest amplitude modes, demonstrating that $a^B_{20}$ and $a^{E/B}_{2\pm1}$ modes are dominated by small noisy rotations caused by astrometric errors on the guide star positions. However, the final plot demonstrates that $|m|=2$ modes are minimally effected by small noisy rotations due to guide star errors and are almost completely untouched by DVA.}\label{fig:Simulation_vsh_amplitudes_effect_of_repointing_and_DVA}
\end{figure*}

Since we wish to test the accuracy of conclusions based on our derived third order vector spherical harmonic expansion of DVA, we do not use its full form, as written in appendix \ref{Appendix:full_3rd_order_expansion}, to simulate aberration. Relatively simple formulas exist for exact relativistic aberration in Cartesian coordinates and in velocity-centered spherical coordinates (equation \ref{eq:aberration_arccos}). Nevertheless, care is required in the implementation of aberration due to the potential for numerical rounding errors near the level of the GWB. We find that our implementation of either form of the exact equation leads to numerical errors just above the expected GWB signal level with standard double precision and realistic values for the orbital velocity. We therefore instead implement aberration via our fourth order Taylor expansion of its radial and tangential components in velocity-centered coordinates (equations \ref{eq:taylor_expanded_aberration} and \ref{eq:taylor_expanded_aberration_r}), which avoids subtracting nearly equal large numbers, and which we have already demonstrated to be at least as good as the exact formula with double machine precision errors for realistic $\sim10^{-4}$ boosts, even with just a third order expansion (Figure \ref{fig:Aberration_Exact_3rdOrder}). We compute the tangential aberration unit vector for each star via 
\begin{equation}
    \hat{r}_{\perp} = \hat{r}\times\frac{\hat{r}\times \hat{v}}{|\hat{r}\times\hat{v}|}.
\end{equation}
Figure \ref{fig:Simulation_vsh_amplitudes_effect_of_repointing_and_DVA} summarizes our two base simulations of the effects of: (1) guide star pointing only, and (2) full DVA (relativistic aberration and guide star pointing) for a single field of \textit{Roman} observations. They demonstrate that, except for the $a^E_{20}$ mode, guide star pointing destroys the signal even without relativistic aberration in $|m|\leq 1$ modes (technically, a tiny portion of the signal remains, but its SNR is greatly reduced). With full DVA, the simulations show that all $|m|\leq 1$ modes are dominated either by DVA effects or by noisy guide star re-pointing errors. Attempts to spatially fit and remove the DVA cannot recover these modes, because GWB perturbations are nearly entirely spatially degenerate with aberration on the partial sky and would thus be incorporated into the DVA fits. Fortunately, however, the simulations also show the expected result that $|m|=2$ modes remain essentially untouched by DVA and by small errors in field tracking. The simulations also show that, although the six GBTDS fields view separate nearby patches of the sky, the amplitudes of the measured gravitational wave signal are nearly identical across them, due to the large angular scale of the GWB. The amplitudes of the $|m|=2$ modes measured in the six fields can therefore be combined directly, as if a single field were observed.

\subsection{Reducing noise on VSH Templates}\label{subsec:reducing_noise_on_templates}

\begin{figure*}[ht!]
    \centering
    \includegraphics[width=\textwidth]{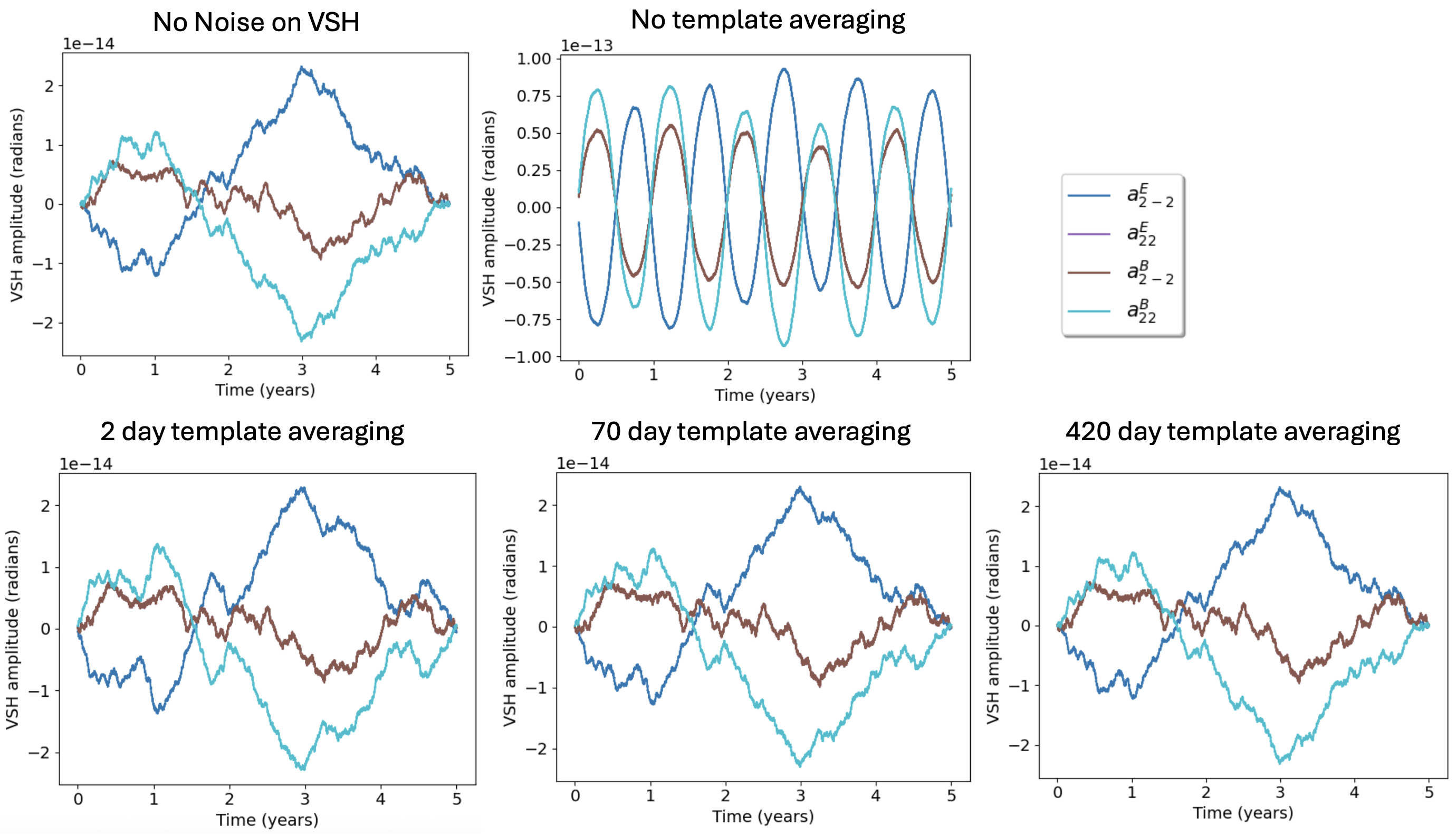}
    \caption{Top left: a control simulation, with a realization of a NANOGrav SMBHB-like gravitational wave background, no simulated aberration, no noise on field stars, no noise on spherical harmonic template computation, realistic noise on guide stars, and simulated telescope guide star re-pointing. Un-biased gravitational wave signal is measured in $\ell=2,|m|=2$ modes. The near-perfect E/B-mode degeneracy on the partial sky is apparent, since $a^E_{2-2} \approx -a^B_{22}$ and $a^E_{22}$ cannot be seen beneath the nearly exactly equal $a^B_{2-2}$. All other plots include the same realization of the GWB, full relativistic aberration, and the effect of astrometric noise on the star positions used to compute the directions of the vector spherical harmonics at the initial star positions. The top right plot shows the computed $|m|=2$ amplitudes if the spherical harmonic templates are constructed from a single snapshot of initial star positions with the expected noise level of \textit{Roman}. There is a small but obvious bias (which is already below the noise level) caused by a slight leakage of $|m|=1$ templates, which are dominated by first order DVA at $f=1\,\mathrm{yr^{-1}}$, into the noisily computed $|m|=2$ spatial modes. The bottom three plots use spherical harmonic templates computed at time-averaged positions (with a third order spatial DVA fit subtracted at each time step), which are sampled at \textit{Roman}'s 12.1 minute per-field GBTDS observing cadence. The averages are computed over slightly less than 2 days of observations (bottom left), a single 70 day season (bottom middle), and 420 days (bottom right), which is the total expected GBTDS observation time over 5 years. They show that the small bias caused by first order DVA leakage at $f=1\,\mathrm{yr^{-1}}$ can easily be brought below the level of the expected GWB by this template averaging procedure.}\label{fig:un-biased_simulation}
\end{figure*}

Our previous simulations showed that $|m|=2$ modes are un-biased if spherical harmonic templates are computed based on the true initial star positions. However, noise on the initial star positions,
\begin{equation}
    \hat{r}_{i,t_0} =  \hat{r}_{i,t_0}^{true} + \vec{n}_{i,t_0},
\end{equation}
has 2 effects. First, it leads to a constant random offset for each subsequent measured star deflection, because all motions are measured relative to this initial noisy estimate. This effect is insignificant because it is constant and therefore automatically orthogonal to all non-zero Fourier frequencies. However, the second effect is a bias that the noise imparts on the spherical harmonic templates when they are computed at the initial noisy star positions rather than the true star positions. Schematically, the spherical harmonic template, $(\vec{Y}^E_{\ell m})^{template}$, is equal to the true spherical harmonic plus a noise perturbation
\begin{equation}
    (\vec{Y}^E_{\ell m})^{template} \approx (\vec{Y}^E_{\ell m})^{true} + \vec{n}_{i,t_0}\cdot \vec{\nabla}(\vec{Y}^E_{\ell m})^{true}.
\end{equation}
The template at each star position is perturbed by the noise realization dotted with the tensor gradient of the true vector spherical harmonic.
The result is that these noisily estimated spherical harmonic templates contain small portions of different true spherical harmonics, at a level proportional to the noise on the initial snapshot. Of particular concern is the leakage to $\vec{Y}^E_{\ell 0}$, which has a large amplitude from relativistic aberration that cannot be cancelled by guide star tracking. In order to test for this bias without the confounding variable of subsequent noise, we perform simulations where realistic noise is included on guide stars at all times and on the initial positions of the field stars used to form the spherical harmonic templates, but not on the subsequent snapshots of the field stars. Aside from the leakage effect described above, the initial noise perturbs the position of the spherical harmonics away from their perfect HEALPix centers, causing different $|m|$ magnitudes to become slightly coupled.  We explicitly remove any slight coupling of the noisy $|m|=2$ modes to all other noisy $|m|\neq2$ modes by simply de-projecting those modes from the $|m|=2$ templates and then re-normalizing. Figure \ref{fig:un-biased_simulation} shows that a small bias, at about $5\times$ the gravitational wave magnitude, is present if no further correction is made to the noisy spherical harmonic templates. The yearly frequency dependence to this bias suggests that it is probably from leakage to $|m|\leq1$ modes, which contain first order DVA that primarily varies with a yearly frequency.

\begin{figure*}[ht!]
    \centering
    \includegraphics[width=\textwidth]{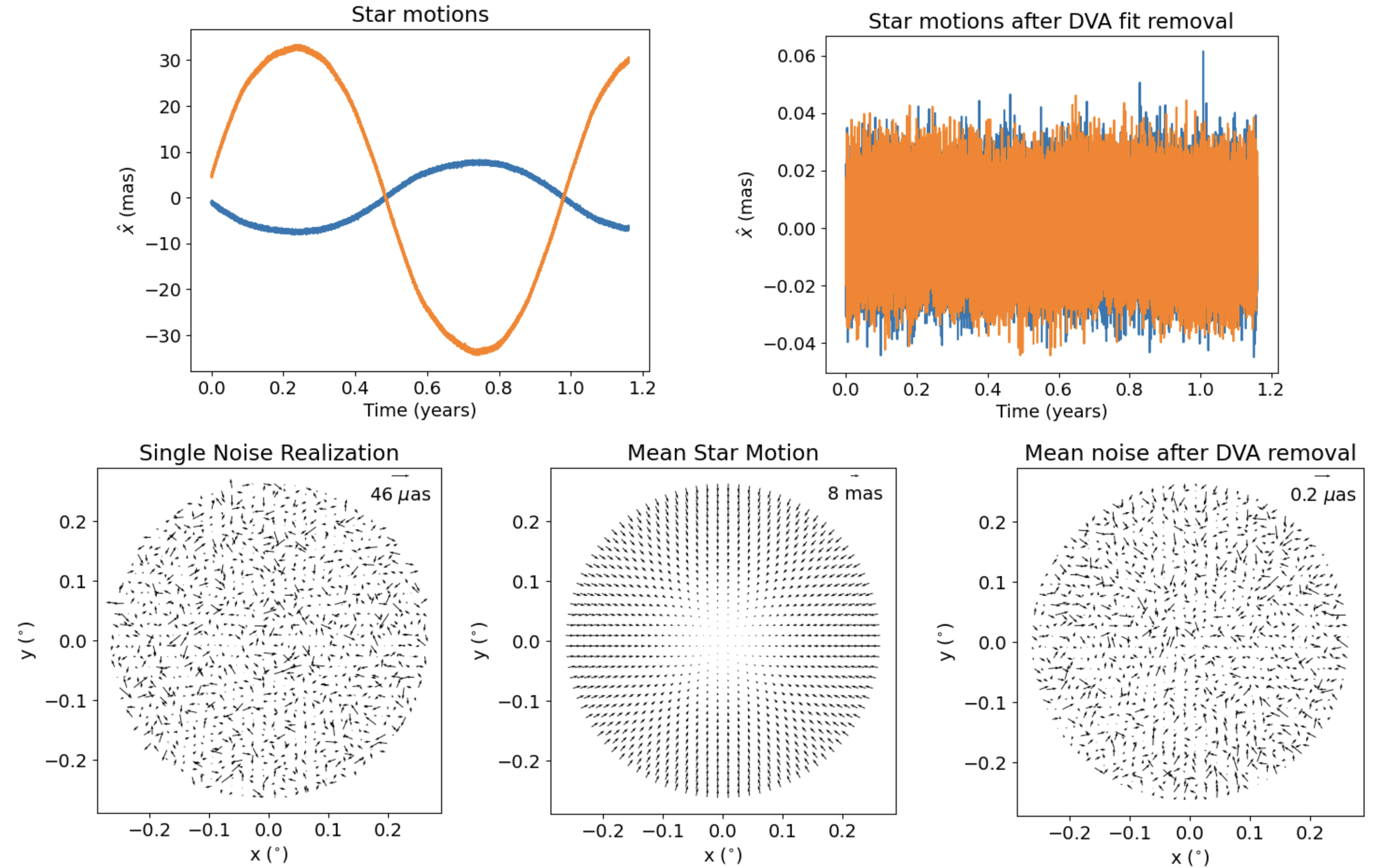}
    \caption{Simulations of 420 days of observations of a single field at a 12.1 minute cadence, equal to the total time \textit{Roman} expects to observe each field over a 5-year mission. Top: simulated star deviations from their true initial positions for two sample stars in a single field. The simulations include gravitational waves, 4th order DVA, and realistic astrometric noise (appropriately reduced to account for the small number of simulated field stars). The top left plot shows the raw positions, dominated by 1st order DVA. The top right plot shows the positions after a non-linear 3rd order spatial DVA fit is removed at each time step. The bottom row shows deflections from the initial true star positions for all the simulated stars. The bottom left plot shows the difference between the measured star positions and the true star positions, due to astrometric noise, for a single snapshot. The bottom middle plot shows the average distance from the true initial star positions over 420 days, including astrometric noise and motion due to DVA. The bottom right plot shows the same average distance from the true initial star positions after a non-linear DVA fit is removed at each time step. Compared to the bottom left plot, astrometric errors have been greatly reduced, allowing for a much more accurate computation of each star's true initial position and, therefore, more accurate vector spherical harmonic functions.}\label{fig:DVA_fitting}
\end{figure*}

Even this small bias can be brought below the GWB level by a pre-processing procedure that constructs a less noisy initial star position estimate. At each time-step, we non-linearly fit simulated star positions with realistic astrometric noise to a 3rd order DVA model, and then we average the residual positions to reduce the astrometric noise (see Figure \ref{fig:DVA_fitting}). These more accurate initial positions can be used to form a better template 
\begin{equation}
    \langle\vec{Y}^E_{\ell m}\rangle^{template} \approx (\vec{Y}^E_{\ell m})^{true} + \left< \vec{n}_{i} \right>_t \cdot \vec{\nabla}(\vec{Y}^E_{\ell m})^{true}.
\end{equation}
The bottom left plot of Figure \ref{fig:un-biased_simulation} shows that just 2 days of averaging is sufficient to suppress leaked DVA below the GWB, though the effects of a small bias at $f=1\,\mathrm{yr^{-1}}$ are visible. Longer averages result in lower bias, and the bottom middle and right plots shows that the bias is barely noticeable for a single season (70 day) pre-processing average and unnoticeable for an average over all six observing seasons (420 days). In all cases, the bias is below the noise level.

\section{Other Systematics}\label{section:other_systematics}

In this section we briefly discuss other potential systematics and outline plans to deal with them. 
\subsection{Parallax}
It should not be necessary to model parallax in detail for a \textit{Roman} GBTDS GWB analysis. Most of the stars that \textit{Roman} observes in the GBTDS will be in the Galactic bulge, at a distance of $\sim8\pm1\,\mathrm{kpc}$. Their spatial pattern of parallax motion can be fully modeled as $\ell=1$ E-mode spherical harmonics, with a varying stellar-distance-dependent magnitude for each star (see \citealt{Paine:2019vep}, for example, for a detailed vector spherical harmonic model). Since the size of each \textit{Roman} field is only $0.53^{\circ}$, parallax motion will be largely constant across the field at each snapshot, with a maximum deflection of $\sim100 \pm10\,\mathrm{\mu as}$ over a period of 6 months (from Earth's orbit) and smaller periodic deflections over 3 months from the L2 Halo orbit. The bulk of this parallax motion will automatically be cancelled by small counter-rotations from \textit{Roman}'s guide star tracking. In principle, this extra counter-rotation spoils the perfect high order cancellation of relativistic aberration that keeps the $|m|=2$ modes un-biased. However, this should not be a significant source of bias, since our simulations already show un-biased results with errors in field tracking at a slightly higher magnitude than the parallax effect, due to the $\sqrt{2}\times1.1\,\mathrm{mas}$ simulated astrometric noise on each of the 32 guide stars (Figure \ref{fig:Simulation_vsh_amplitudes_effect_of_repointing_and_DVA}). Additionally, the $\sim\pm10\,\mathrm{\mu as}$ differences in parallax between stars at different distances will introduce small inaccuracies in the star positions, with an orbital time dependence. This will not cause appreciable bias in the spherical harmonic templates, since it is below the $\sim20\,\mathrm{\mu as}$ field level astrometric errors per star that are achieved from 70 days of averaging, and which show nearly un-biased results in the lower middle plot of Figure \ref{fig:un-biased_simulation}. Separately, the small counter-rotation induced by the $\ell=1$ parallax E-modes will produce second order $|m|=2$ modes that will couple to the DVA-free modes. However, since their magnitude will be second order in the small parallax amplitude, they will be well below the GWB level. Lastly, the $\sim\pm10\,\mathrm{\mu as}$ differential parallaxes will couple in a noise-like manner to the measured amplitudes of the $|m|=\pm2$ DVA-free modes, with a magnitude of $\sim10^{-12}\, \mathrm{rad}$, estimated by plugging $\sigma_{\theta}=\sqrt{2}\times10\,\mathrm{\mu as}$ into equation \ref{equation:noise_partial_DVA_free_modes_time_space}, at a frequency of $\frac{1}{6\,\mathrm{months}}$. This small amplitude is close to \textit{Roman}'s sensitivity level and therefore unlikely to substantially impact GWB constraints from a GBTDS analysis. For potential future more sensitive data sets, there are several options for reducing this parallax effect. One option is to excise either the $\frac{1}{6\,\mathrm{months}}$ frequency (and $\frac{1}{3\,\mathrm{months}}$ for Halo orbits) or a best-guess of the full orbital distance time-dependence. Although this procedure would remove the bulk of the parallax effect, it is sensitive to errors in the orbital model, and care must be taken to account for the effects on other frequencies, especially for surveys with un-even time sampling. An interesting alternative option is to first use the full data set or external data sets to simultaneously solve for DVA, proper motion, and a parallax model of the distances to individual stars, in a pre-processing step. Once an estimate of the stellar distances is made, three spatial templates of all the possible relative differential parallax motions can be constructed by multiplying the differential star distances by the three $\ell=1$ E-mode templates. Explicitly de-projecting these spatial differential parallax modes from the $|m|=2$ DVA-free modes will greatly reduce parallax sensitivity without reducing sensitivity to any particular frequencies. There will instead be a negligible loss of overall GWB sensitivity at all frequencies, since the spatial coupling of the differential parallax modes to the DVA-free modes will be very small. 

\subsection{Proper Motions}
We estimate that Galactic bulge stars will have dispersive proper angular velocities of $\dot{\theta}\approx3\, \mathrm{mas/yr}\approx10^{-8}\,\mathrm{rad/yr}$  \citep{2026arXiv261126961S}, due to their rotation about the Galactic center. This motion will be nearly constant in time, with very small angular accelerations pointed toward the Galactic center with a magnitude of $\ddot{\theta}\approx\dot{\theta}^2\frac{L}{R}$, where $L$ is the Earth-to-star distance, $R$ is the star-to-Galactic-center distance, and we have assumed circular orbits. If most observed stars are about $1\,\mathrm{kpc}$ from the Galactic center, we expect $\ddot{\theta}\approx10^{-15} \,\mathrm{rad/yr^2}$. We conclude that any proper acceleration bias to the GWB measurement should be well below the signal level, since this small acceleration amplitude will be further reduced by cancellation of the coherent accelerations, which are all pointed toward the Galactic center, with the azimuthal structure of DVA-free $|m|=2$ modes. In contrast, any unfit proper angular velocity will lead to linearly growing errors in assumed un-aberrated star positions, which would become larger than astrometric noise after about 6 months. To minimize the inaccuracy that this effect imparts onto the spherical harmonic templates, one can use a similar procedure to the averaging technique described in section \ref{subsec:reducing_noise_on_templates}, but now also fitting a constant velocity term to the DVA-subtracted star positions. Once a model is fit, the star deflections and spherical harmonic templates can be re-computed relative to the moving positions fit to each star. The proper velocity fitting procedure would effectively add high uncertainty to a linear time-dependent mode.
A simple way to approximate the effect on sensitivity is to compute the effect of de-projecting a normalized linear function in Fourier space. The Fourier transform of a normalized linear signal yields 
\begin{equation}
    \bm{g}(f) = \frac{-i}{\sqrt{6}\pi fT},
\end{equation}
where the imaginary $i$ term indicates that only sines are affected by de-projecting a constant velocity motion, since cosine terms are even and therefore orthogonal. We use the variable $\bm{g}(f)$ as an analogy to the matrix of fitted timing functions $\bm{G}$ that are removed from the pulsar arrival times in PTA analyses \citep{2019PhRvD.100j4028H}, but here there is only 1 function, and we work in Fourier space. Assuming white noise,
\begin{equation}
    \bm{N}^{-1}(f, f') = \frac{1}{S_n}\left( \bm{I} - \bm{g}\bm{g}^T\right).
\end{equation}
As with PTAs, this introduces weak frequency correlations (but only on the sine terms). The effect on the sensitivity is a very mild increase in noise at the lowest frequencies. It can be well approximated by the inverse of the average of the affected sine and the unaffected cosine terms of $\bm{N}^{-1}(f,f)$. This comes out to a $\sim\frac{1}{\sqrt{2}}$ reduction in strain amplitude sensitivity at the very lowest observed frequency, and negligible effects at all other frequencies.

\subsection{Optics and Focal Plane Systematics}

The most significant systematic effects that we have neglected are likely inaccuracies in the model of the optics and focal plane. These could bias GW measurements by (i) inducing significant errors in the spherical harmonic templates that cause DVA motion to leak into inaccurate DVA-free modes, and by (ii) inducing false star motions that couple to the true DVA-free $|m|=2$ modes. Some authors \citep{Geyer:2026eck} have also suggested that, due to the large angular scale of the gravitational wave signal compared to individual plates of a telescope's focal plane, calibration of the positions and scale differences of each individual plate will automatically destroy the majority of the observable gravitational wave signal. Given these concerns, we provide a brief discussion here, but we defer a detailed analysis of focal plane systematics to future work.

\textit{Roman}'s primary astrometric calibration procedure consists of yearly observations of a touchstone field in the Large Magellanic Cloud (LMC) \citep{Roman_Touchstone_Fields}. A series of small and large slews are planned to solve for geometric distortions within and across the 18 individual plates of \textit{Roman}'s focal plane, and a series of six observations with $60^{\circ}$ relative rotational angles are planned for calibration of the skew terms of the geometric distortion \citep{Roman_Calibration}. For a GW analysis, all of these calibration scans can be freely used together to solve for a geometrically unconstrained static focal plane solution without risking the removal of any time-varying gravitational wave signal. In fact, observations of the motions of stars in the GBTDS fields can be combined with the calibration scans to potentially improve on the focal plane solution. Given the $\sim \mathrm{mm/s}$ accuracy of \textit{Roman}'s ephemeris model and the large size and mathematical simplicity of the DVA signal, stellar motions are highly constrained. One might envision an iterative procedure, in which a constant focal plane model is fit to minimize deviations from the expected DVA signal in $|m|\leq1$ vector spherical harmonic modes, based on the ephemeris model of orbital velocity. For a fit spanning multiple seasons, constant proper velocity proper motions could also be modeled for each star. The focal plane fit would improve the accuracy of the star positions and the spherical harmonic templates, which would then feed back into the predicted DVA deflections in an iterative solver. A static spatial fit to the focal plane solution would not remove any in-band time-varying signals, including gravitational waves.

Time-dependent changes in the optics and focal plane represent much more concerning systematic effects. However, some modes of motion that could effect the accuracy of the spherical harmonic templates can be freely solved for without removing gravitational wave signal in the $|m|=2$ modes. For instance, time-dependent overall expansion factors across the full telescope can be included by adding a time-dependent azimuthally symmetric expansion template to the focal plane fit. Such a template would be an $m=0$ E-mode, which is orthogonal to the DVA-free $|m|=2$ modes. Thus, this fit would also improve the accuracy of measured star positions without removing gravitational wave signal in the DVA-free modes. A similar fit for more azimuthally complex differential expansion effects could be added for $|m|\neq 2$ modes. 

Clearly, the most dangerous systematics would be any time-dependent focal plane errors that have a component with $|m|=2$ azimuthal structure, since these would be spatially indistinguishable from the GWB signal. Time-dependent distortions of this type should not be calibrated based on GBTDS observations, which would indeed remove the GW signal. However, there are several other options. First, corrections based on the yearly dither and roll angle calibration scans of the Large Magellanic Cloud touchstone field can calibrate low-frequency variations in the focal plane. In general, the use of all the calibration scans could impart an image of GW fluctuations at the location of the LMC into the focal plane solution. Such a bias could be avoided by using only the differential measurements at different dithers and roll angles between single calibration scans, for which only small-amplitude high-frequency gravitational wave signals are present. It may also be possible to use different dithers or roll angles of scans separated by long time-scales to differentiate GW motion on the sky from focal plane effects. Separately, measurements of temperature and reaction wheel inputs may be useful for modeling and reducing the impact of shorter time-scale focal plane variations. 

\subsection{Rotations and Dithers Between and During Observing Seasons}
The GBTDS scan strategy involves $180^{\circ}$ rotations of the telescope orientation relative to the observing fields between scan seasons. Separately, within observing seasons, each 12.1 minute iteration of observations of the six fields will slowly implement a slight dither pattern relative to the previous iteration, in order to mitigate bad pixels and improve PSF sampling. Although these represent variations from exact guide-star tracking, rotations to minimize stellar motion can be applied to the data after the observations, in order to keep the $|m|=2$ modes free of DVA. Separately, the dithers provide an opportunity to monitor the stability of the focal plane on shorter time scales than the 1-year calibration scans.

\section{Discussion}\label{section:discussion}

Astrometric observations of star and quasar motions provide a complementary avenue for measuring gravitational waves, adding to the well-established techniques of laser interferometry and pulsar timing arrays (PTAs). In particular, fixed-field astrometry conveniently has near-uniform sensitivity across a broad range of resolved frequencies, set by the mission observing cadence and mission lifetime, thus bridging the gap between PTA and LISA sensitivity bands. In addition, astrometry on distant quasars with small intrinsic proper angular motions can be used to constrain the amplitude of gravitational waves at low frequencies below the inverse mission lifetime. 

This work focuses on the common situation of telescopes that repeatedly observe the same field over multiple years. Although such fixed-field partial-sky astrometric observations are subject to small rotations and relativistic velocity aberration that cannot be distinguished from the largest part of the gravitational wave signal on a small field of view, we have shown that a significant portion of the gravitational wave signal remains untouched, due to a fortunate cancellation of high order relativistic velocity aberration and counter-rotation from guide star tracking. This leads to the surprising result that, for expected amplitudes of the low frequency gravitational wave background, the gravitational wave signal is far larger than any effects of rotation and special relativistic aberration in $|m|=2$ vector spherical harmonic modes on small fields of view (including up to at least a $10^{\circ}$ radius, which we have verified by $\textit{Kepler}$-like simulations). Although the fortuitous cancellation that produces this effect depends on guide star tracking, the effect can also be mimicked for field observations taken at intentionally rotated angles or slightly dithered locations, by applying a counter rotation matrix that minimizes stellar motions. This opens a potential window to low frequency gravitational wave measurement that, unlike PTAs or \textit{Gaia}'s global solution, does not depend on precise orbital modeling.

However, there is a significant caveat and a significant signal-to-noise penalty. First, the ability to measure the GW signal will depend on maintaining an exquisite calibration of any time-varying changes in the optics and focal plane that couple to apparent motion in $|m|=2$ modes. Although \textit{Roman} was designed to minimize such systematic variations, the requirements for gravitational wave measurement are even more stringent than the micro-lensing requirements for the Galctic Bulge Time Domain Survey. Time will tell whether a systematic floor prevents the expected sensitivity from being reached. Secondly, because large angular scale deflections cannot be measured, the sensitivity to gravitational wave strain amplitudes falls approximately linearly with the field of view. We have shown that the equivalent strain amplitude sensitivity per root Hz scales as $\sqrt{S_n(f)}\propto \frac{\sigma_{\theta}\sqrt{\Delta t}}{\theta\sqrt{N_{\star}}}$, where $\sigma_{\theta}$ is the astrometric precision in a single snapshot, $\Delta t$ is the snapshot length, $N_{\star}$ is the number of stars in the field, and $\theta$ is the radius of the field. The result is that despite \textit{Roman} having a faster observing cadence and sensitivity to many more stars than \textit{Kepler}, its smaller field of view results in a very similar expected sensitivity. Both telescopes should achieve a sensitivity somewhat worse than the level required to expect a GWB detection, if the amplitude implied by PTA observations is correct. However, we find that a potential mission that observes the Galactic bulge with a \textit{Roman}-like cadence and sensitivity and a \textit{Kepler}-like field of view could detect the GWB. The sensitivity equations derived in section \ref{section:accurate_sensitivity_curves} may be useful for forecasting potential GWB sensitivity of future telescopes, like \textit{PLATO} \citep{rauer2025plato}, or the \textit{Habitable Worlds Observatory} \citep{2024AAS...24421004D}. Of course, these predictions all depend critically on the ability to limit focal plane systematics.

One interesting potential future avenue is that of cross-correlating fixed-field observations with \textit{Gaia} and pulsar timing arrays, using gravitational wave overlap response functions \citep{2024PhRvD.110f3547I, 8k1p-pzcg, Zhou:2026btr, Boddy:2026ykn}. This could help identify and cut through potential focal plane systematics in \textit{Roman}.  Although \textit{Roman} will not achieve the same sensitivity as PTAs at low frequencies, cross-correlation sensitivity would be boosted by the sensitivity of PTAs, particularly as longer PTA observations reduce the effect of the PTA transmission function.  A cross-correlation that merely looks for a common signal between \textit{Roman}/\textit{Kepler} and PTAs would not be subject to GWB self-noise, boosting the potential for a statistically significant detection, particularly if \textit{Roman} out-performs its predicted astrometric precision and observes for twenty years. Such a detection would serve as an encouraging confirmation that neither PTAs nor \textit{Roman} are limited by their differing systematic uncertainties. 

\section{Conclusion}\label{section:conclusion}

This paper shows that, given the potentially significant caveat that systematic focal-plane errors are assumed to be well-controlled, fixed-field astrometric observations can measure gravitational wave deflections at all resolvable frequencies without requiring any external modeling or measurements of the spacecraft's orbital velocity, despite the enormous size of special relativistic velocity aberration relative to gravitational waves and its partial degeneracy with gravitational waves on small fields of view.

To demonstrate this result, we have derived a mathematical formalism for the combined effects of aberration and rotation (collectively known as DVA) in real vector spherical harmonics, at the high precision necessary to separate very small gravitational wave signals from DVA. The model goes beyond the widely known first order effects of $\ell=1$ E-modes for aberration and $\ell=1$ B-modes for rotation. The expansion is fully computed to third order, and we provide a formalism for quickly computing terms via Wigner-j symbols to arbitrary order in $v/c$ and exactly in rotation angle. In general, the combination of small rotations and relativistic aberration produces both E- and B- modes at $\ell=2$ at second order, with magnitudes that far exceed the expected gravitational wave deflection amplitudes. Fortunately, the act of guide star tracking, which rotates the telescope to minimize motions on a small field of view, leads to high order cancellations  of DVA terms for certain partial-sky vector spherical harmonics. This results in DVA-free vector spherical harmonic modes at $|m|=2$ that are sensitive to gravitational waves. Our simulations show that the only appreciable bias that relativistic abberation imparts on these modes is due to inaccurate spherical harmonic templates, caused by astrometric noise on initial measured star positions. This bias is below the astrometric noise level, and we demonstrate that it can be further reduced to well below the expected gravitational wave background level via a relatively simple DVA-subtracted averaging of the initial star positions. 

We derive simple equations for computing strain sensitivity curves using these $|m|=2$ DVA-free vector spherical harmonic modes that can be applied to any fixed-field astrometric survey (with the important caveat that systematic focal plane errors are neglected). Although they show that \textit{Roman} and \textit{Kepler} are unlikely to reach the required sensitivity to independently measure the stochastic gravitational wave background signal from a population of supermassive black hole binaries, they also show that it is feasible for a large field of view space telescope with current state-of-the art photometry to achieve the statistical precision required to measure the gravitational wave background while accomplishing other science goals, although the requirements for calibrated focal plane stability are likely to be quite stringent. 

\begin{acknowledgments}
We thank Jeff Kruk, Eric Stoneking, Scott Gaudi, Jessica Lu, and Olivier Dor\'e for insightful discussions. We gratefully acknowledge support from NASA Roman Grant 80NM0018F0610. 
Part of the research was carried out at the Jet Propulsion Laboratory (JPL), California Institute of Technology, under a contract with the National Aeronautics and Space Administration (80NM0018D0004).
\end{acknowledgments}

\begin{contribution}

CA wrote the manuscript, derived the real VSH DVA formalism, and performed the simulations. TC and KP came up with the initial research project, provided important ideas, and edited the manuscript.

\end{contribution}

\appendix

\section{Real Vector Spherical Harmonics}\label{appendix:real_vector_spherical_harmonics}
We normalize our real ($Y_{\ell m}$) and complex ($Y^m_{\ell}$) scalar spherical harmonics over the full spherical integral, so that
\begin{equation}
    \int_{4\pi} Y^m_{\ell}(\hat{r})Y^{m'*}_{\ell'}(\hat{r}) d\Omega = \int_{4\pi} Y_{\ell m}(\hat{r})Y_{\ell' m'}(\hat{r}) d\Omega =\delta_{\ell \ell'}\delta_{m m'}.
\end{equation}
Real scalar (or vector) spherical harmonics, $Y_{\ell m}$, are related to complex scalar (or vector) spherical harmonics, $Y_{\ell}^m$, via a simple matrix transformation.
\begin{equation}\label{eq:real_sh_conversion}
\begin{bmatrix}
Y_{\ell +|m|}\\
Y_{\ell -|m|}
\end{bmatrix} = \bm{R} \begin{bmatrix}
Y_{\ell}^{ +|m|}\\
Y_{\ell}^{ -|m|}
\end{bmatrix},\qquad \bm{R} = \frac{1}{\sqrt{2}}
\begin{bmatrix}
(-1)^m & 1 \\
-i(-1)^m & i 
\end{bmatrix}
\, \text{if } |m|>0, \qquad 
\bm{R} = 
\begin{bmatrix}
1 & 0 \\
0 & 1 
\end{bmatrix}
\, \text{if } |m|=0.
\end{equation}
The inverse transformation can be applied to change from real to complex spherical harmonics. 

Using these definitions, the real spherical harmonics up to $\ell=3$ are
\begin{equation}\label{eq:real_scalar_SH_up_to_ell3}
\begin{split}
&Y_{00} = \frac{1}{\sqrt{4\pi}}\\
&Y_{1-1} = \sqrt{\frac{3}{4\pi}}\sin(\theta)\sin(\phi) = \sqrt{\frac{3}{4\pi}}\frac{y}{r};\quad Y_{10} = \sqrt{\frac{3}{4\pi}}\cos(\theta) = \sqrt{\frac{3}{4\pi}}\frac{z}{r};\quad Y_{11} = \sqrt{\frac{3}{4\pi}}\sin(\theta)\cos(\phi) = \sqrt{\frac{3}{4\pi}}\frac{x}{r}\\
&Y_{2-2} = \frac{1}{4}\sqrt{\frac{15}{\pi}}\sin^2(\theta)\sin(2\phi) = \frac{1}{2}\sqrt{\frac{15}{\pi}}\frac{xy}{r^2}; \quad
Y_{2-1} = \frac{1}{4}\sqrt{\frac{15}{\pi}}\sin(2\theta)\sin(\phi) = \frac{1}{2}\sqrt{\frac{15}{\pi}}\frac{yz}{r^2}\\ &Y_{20} = \frac{1}{4}\sqrt{\frac{5}{\pi}}\left(3\cos^2(\theta) - 1 \right) = \frac{1}{4}\sqrt{\frac{5}{\pi}}\frac{3z^2-r^2}{r^2} \\ &Y_{21} = \frac{1}{4}\sqrt{\frac{15}{\pi}}\sin(2\theta)\cos(\phi) = \frac{1}{2}\sqrt{\frac{15}{\pi}}\frac{xz}{r^2}; \quad
Y_{22} = \frac{1}{4}\sqrt{\frac{15}{\pi}}\sin^2(\theta)\cos(2\phi) = \frac{1}{4}\sqrt{\frac{15}{\pi}}\frac{x^2 - y^2}{r^2}\\
&Y_{3-3} = - \frac{\sqrt{70}}{8 \sqrt{\pi}} \sin^{3}{\left(\theta \right)}\sin{\left(3 \phi \right)} = \frac{1}{4}\sqrt{\frac{35}{2\pi}}\frac{3x^2-y^2}{r^3}; \qquad Y_{3-2} = \frac{\sqrt{105}}{4 \sqrt{\pi}} \sin^{2}{\left(\theta \right)} \cos{\left(\theta \right)}\sin{\left(2 \phi \right)} = \frac{1}{2}\sqrt{\frac{105}{\pi}}\frac{xyz}{r}\\
&Y_{3-1} = \frac{\sqrt{42}}{8 \sqrt{\pi}} \left(1 - 5 \cos^{2}{\left(\theta \right)}\right)  \sin{\left(\theta \right)}\sin{\left(\phi \right)} = \frac{1}{4}\sqrt{\frac{21}{2\pi}}\frac{y(5z^2-r^2)}{r^3}; \quad Y_{30} = \frac{\sqrt{7}}{4 \sqrt{\pi}} \left(5 \cos^{2}{\left(\theta \right)} - 3\right) \cos{\left(\theta \right)} = \frac{1}{4}\sqrt{\frac{7}{\pi}}\frac{5z^3-3zr^2}{r^3}\\
&Y_{31} = \frac{\sqrt{42}}{8 \sqrt{\pi}} \left(5 \cos^{2}{\left(\theta \right)} - 1\right) \sin{\left(\theta \right)} \cos{\left(\phi \right)} = \frac{1}{4}\sqrt{\frac{21}{2\pi}}\frac{x(5z^2-r^2)}{r^3}; \quad Y_{32} = \frac{\sqrt{105}}{4 \sqrt{\pi}} \sin^{2}{\left(\theta \right)}  \cos{\left(\theta \right)}\cos{\left(2 \phi \right)} = \frac{1}{4}\sqrt{\frac{105}{\pi}}\frac{z(x^2-y^2)}{r^3}\\
& Y_{33} = \frac{\sqrt{70}}{8 \sqrt{\pi}} \sin^{3}{\left(\theta \right)} \cos{\left(3 \phi \right)} = \frac{1}{4}\sqrt{\frac{35}{2\pi}}\frac{x(x^2-3y^2)}{r^3}.
\end{split}
\end{equation}

We define real vector spherical harmonics, $\vec{Y}^Q_{\ell m}$, of the radial type ($Q=R$), divergence/E-mode type ($Q=E$), and curl/B-mode type ($Q=B$) via
\begin{equation}\label{eq:E_B_VSH_definitions}
\vec{Y}^Q_{\ell m} =
  \begin{cases}
    \hat{r}Y_{\ell m} & \text{if $Q=R$} \\
    \left[ \hat{\theta}\frac{\partial Y_{\ell m}}{\partial \theta} +\hat{\phi}\frac{\partial Y_{\ell m}/\partial \phi }{\sin(\theta)}  \right]\frac{1}{\sqrt{\ell(\ell+1)}}& \text{if $Q=E$} \\
    \left[ \hat{\theta}\frac{\partial Y_{\ell m}/\partial \phi }{\sin(\theta)} - \hat{\phi}\frac{\partial Y_{\ell m}}{\partial \theta} \right]\frac{1}{\sqrt{\ell(\ell+1)}} & \text{if $Q=B$}.
  \end{cases}
\end{equation}
The complex vector spherical harmonics, $\vec{Y}^m_{\ell Q}$, can be defined in the same manner, but in terms of the complex scalar spherical harmonics. The factor of $\frac{1}{\sqrt{\ell(\ell+1)}}$ for the E- and B-mode vector harmonics is not included in some definitions, but we use it here to ensure that our vector spherical harmonics are orthonormal over the full spherical integral
\begin{equation}
    \int_{4\pi} \vec{Y}^Q_{\ell m}(\hat{r}) \cdot \vec{Y}^{Q'}_{\ell' m'}(\hat{r}) d\Omega = \int_{4\pi} \vec{Y}^m_{\ell Q}(\hat{r}) \cdot \vec{Y}^{m' *}_{\ell' Q'}(\hat{r}) d\Omega =\delta_{QQ'}\delta_{\ell \ell'}\delta_{m m'}.
\end{equation}
Using these definitions, the $\ell=1$ E-mode spherical harmonics are
\begin{equation}
\quad\vec{Y}^E_{11} = \sqrt{\frac{3}{8\pi}}\left[\cos(\theta)\cos(\phi)\hat{\theta} - \sin(\phi)\hat{\phi}\right];\quad\vec{Y}^E_{10} = -\sqrt{\frac{3}{8\pi}}\sin(\theta)\hat{\theta}; \quad \vec{Y}^E_{1-1} = \sqrt{\frac{3}{8\pi}}\left[\cos(\theta)\sin(\phi)\hat{\theta} + \cos(\phi)\hat{\phi}\right]
\end{equation}
and the $\ell=1$ B-mode real spherical harmonics are
\begin{equation}
\quad\vec{Y}^B_{11} = -\sqrt{\frac{3}{8\pi}}\left[\sin(\phi)\hat{\theta} + \cos(\theta)\cos(\phi)\hat{\phi}\right];\quad\vec{Y}^B_{10} = \sqrt{\frac{3}{8\pi}}\sin(\theta)\hat{\phi}; \quad \vec{Y}^B_{1-1} = \sqrt{\frac{3}{8\pi}}\left[\cos(\phi)\hat{\theta} - \cos(\theta)\sin(\phi)\hat{\phi}\right].
\end{equation}
We omit expressions for most of the higher order vector spherical harmonics, since they can be derived from equations \ref{eq:real_scalar_SH_up_to_ell3} and \ref{eq:E_B_VSH_definitions}. We do, however, include the critical DVA-free $\ell=2,m=|2|$ vector spherical harmonics below
\begin{equation}
\begin{split}
    &\vec{Y}^E_{2-2} = \frac{\sqrt{10}}{4\sqrt{\pi}} \left[ 2\sin(\theta) \cos(\theta) \sin(\phi) \cos(\phi) \hat{\theta} + \sin(\theta)(2\cos^2(\phi) -1) \hat{\phi} \right]\\
    &\vec{Y}^B_{22} = -\frac{\sqrt{10}}{4\sqrt{\pi}} \left[ 2\sin(\theta) \sin(\phi) \cos(\phi) \hat{\theta} + \sin(\theta)\cos(\theta)(2\cos^2(\phi) -1) \hat{\phi} \right]\\ 
    &\vec{Y}^E_{22} = \frac{\sqrt{10}}{4\sqrt{\pi}} \left[ \sin(\theta) \cos(\theta)(2\cos^2(\phi) - 1) \hat{\theta} - 2 \sin(\theta) \cos(\phi) \sin(\phi) \hat{\phi} \right]\\
    &\vec{Y}^B_{2-2} = \frac{\sqrt{10}}{4\sqrt{\pi}} \left[ \sin(\theta) (2\cos^2(\phi) - 1) \hat{\theta} - 2 \sin(\theta) \cos(\theta) \cos(\phi) \sin(\phi) \hat{\phi} \right].
\end{split}
\end{equation}

\section{Cross Product of Real Vector Spherical Harmonics}\label{Appendix:VSH_cross_product_coupling}
In section \ref{subsec:rotation}, we derived that transformations due to spacecraft rotations have terms equal to the cross product and double cross product of the rotation axes with the un-rotated star vectors, which consist of initial positions ($\sqrt{4\pi}\vec{Y}^R_{00}$) plus relativistic aberration (consisting of E-modes and R-modes). Since both the rotation axes and the un-rotated star directions can be written as vector spherical harmonics, the final star positions depend on the cross product of vector spherical harmonics, whose coupling coefficients have been studied extensively in electrodynamics and quantum mechanics.

Using an alternate definition of (complex) vector spherical harmonics frequently used in electrodynamics and quantum mechanics, which we denote $\vec{Y}^m_{\ell, \alpha}$, and which are related to our normalized complex scalar spherical harmonics via
\begin{equation}
\begin{split}
    &\frac{\sqrt{\ell(2\ell+1)}}{2\sqrt{\pi}}\vec{Y}^m_{\ell,\alpha =\ell-1} \equiv \hat{r} \ell Y^{m}_{\ell} + \hat{\theta}\frac{\partial Y^{m}_{\ell}}{\partial \theta} + \hat{\phi}\frac{\partial Y^{m}_{\ell}/\partial \phi }{\sin(\theta)},\\
    &\frac{\sqrt{\ell(\ell+1)}}{2\sqrt{\pi}}\vec{Y}^m_{\ell,\alpha=\ell} \equiv  i\hat{\theta}\frac{\partial Y^{m}_{\ell}/\partial \phi }{\sin(\theta)} - i\hat{\phi}\frac{\partial Y^{m}_{\ell}}{\partial \theta},\\
    &\frac{\sqrt{(\ell+1)(2\ell+1)}}{2\sqrt{\pi}}\vec{Y}^m_{\ell,\alpha=\ell+1} \equiv -\hat{r} (\ell+1) Y^{m}_{\ell} + \hat{\theta}\frac{\partial Y^{m}_{\ell}}{\partial \theta} + \hat{\phi}\frac{\partial Y^{m}_{\ell}/\partial \phi }{\sin(\theta)},
\end{split}
\end{equation}
the coupling of vector spherical harmonic cross products has been evaluated in closed form in terms of 3j and 9j Wigner symbols \citep{james1973adams, 10.1111/j.1365-246X.2008.03944.x}
\begin{equation}
\begin{split}
    &\bm{K}^{m_1,m_2;m_3}_{\ell_1,\alpha_1,\ell_2,\alpha_2;\ell_3,\alpha_3} \equiv\int_{4\pi} (\vec{Y}^{m_1}_{{\ell_1}, {\alpha_1}}\times \vec{Y}^{m_2}_{{\ell_2}, {\alpha_2}})\cdot \vec{Y}^{m_3*}_{{\ell_3}, {\alpha_3}}d \Omega = \\
    &(-1)^{\ell_1 + \ell_2 + \alpha_3 + m_3}\sqrt{6}i \Lambda(\ell_1, \alpha_1,\ell_2, \alpha_2,\ell_3, \alpha_3) \begin{Bmatrix} \ell_1&\ell_2&\ell_3 \\ \alpha_1&\alpha_2&\alpha_3 \\ 1&1&1\end{Bmatrix}\begin{pmatrix} \alpha_1&\alpha_2&\alpha_3 \\ 0&0&0\end{pmatrix} \begin{pmatrix} \ell_1&\ell_2&\ell_3 \\ m_1&m_2&m_3\end{pmatrix},
    \end{split}
\end{equation}
where curly brackets denote Wigner 9j symbols, parentheses denote Wigner 3j symbols, and
\begin{equation}
    \Lambda(\ell_1, \alpha_1,\ell_2, \alpha_2,\ell_3, \alpha_3) \equiv   \sqrt{(2\ell_1+1)(2\alpha_1+1)(2\ell_2+1)(2\alpha_2+1)(2\ell_3+1)(2\alpha_3+1)}.
\end{equation}

One can convert from normalized complex R/E/B vector spherical harmonics to these new complex spherical harmonics via 
\begin{equation}
\begin{bmatrix}
\vec{Y}^m_{\ell,\alpha=\ell-1}\\
\vec{Y}^m_{\ell,\alpha=\ell}\\
\vec{Y}^m_{\ell,\alpha=\ell+1}
\end{bmatrix}
= \bm{T}^{m;m}_{\ell, \alpha;\ell, Q}
\begin{bmatrix}
\vec{Y}^m_{\ell,R}\\
\vec{Y}^m_{\ell,E}\\
\vec{Y}^m_{\ell,B}
\end{bmatrix},
\end{equation}
where the matrix $\bm{T}^{m;m}_{\ell, \alpha;\ell, Q}$ is given by
\begin{equation}
\bm{T}^{m;m}_{\ell, \alpha;\ell, Q} =\begin{bmatrix}
\frac{2\sqrt{\pi \ell}}{\sqrt{2\ell+1}} &\frac{2\sqrt{\pi (\ell+1)}}{\sqrt{2\ell+1}} & 0\\
0 & 0 & 2i\sqrt{\pi}\\
-\frac{2\sqrt{\pi (\ell+1)}}{\sqrt{2\ell+1}} &\frac{2\sqrt{\pi\ell}}{\sqrt{2\ell+1}} & 0
\end{bmatrix}.
\end{equation}
The inverse transformation matrix is
\begin{equation}
\bm{T}_{\ell,Q; \ell, \alpha}^{m;m} = (\bm{T}^{m;m}_{\ell, \alpha;\ell, Q})^{-1} =\begin{bmatrix}
\frac{\sqrt{\ell}}{2\sqrt{\pi( 2\ell+1)}} & 0 & -\frac{\sqrt{\ell+1}}{2\sqrt{\pi( 2\ell+1)}}\\
\frac{\sqrt{\ell+1}}{2\sqrt{\pi( 2\ell+1)}} & 0 & \frac{\sqrt{\ell}}{2\sqrt{\pi( 2\ell+1)}}\\
0 &\frac{-i}{2\sqrt{\pi}} & 0
\end{bmatrix}.
\end{equation}
Using these transformations, we can compute the coupling of $\vec{Y}^{m_1}_{\ell_1,\alpha_1}\times\vec{Y}^{m_2}_{\ell_2,Q_2}$ to $\vec{Y}^{m_3}_{\ell_3,Q_3}$ via the matrix product:
\begin{equation}
\bm{K}^{m_1,m_2;m_3}_{\ell_1, \alpha_1, \ell_2, Q_2; \ell_3,Q_3} = \bm{T}_{\ell_2,Q_2: \ell_2, \alpha_2}^{m_2;m_2}\bm{K}^{m_1,m_2;m_3}_{\ell_1,\alpha_1,\ell_2,\alpha_2;\ell_3,\alpha_3}\bm{T}^{m_3;m_3}_{\ell_3, \alpha_3;\ell_3, Q_3}
\end{equation}
Since we are ultimately interested in cross products of fixed rotation axes with vector spherical harmonics, we would like the first vector spherical harmonic in the coupling term to be a fixed unit vector. 
We therefore write the Cartesian unit vectors in these new vector spherical harmonics:
\begin{equation}
\begin{split}
&\hat{z} = \cos(\theta)\hat{r} - \sin{\theta}\hat{\theta} = \vec{Y}^{m=0}_{\ell=1,\alpha =0}, \\
&\hat{x} = \sin(\theta) \cos(\phi)\hat{r} + \cos{\theta}\cos{\phi}\hat{\theta} - \sin(\phi)\hat{\phi} = \frac{1}{\sqrt{2}}\left[- \vec{Y}^{m=1}_{\ell=1,\alpha =0} + \vec{Y}^{m=-1}_{\ell=1,\alpha =0}\right], \\
&\hat{y} = \sin(\theta) \sin(\phi)\hat{r} + \cos{\theta}\sin{\phi}\hat{\theta} + \cos(\phi)\hat{\phi} = \frac{i}{\sqrt{2}}\left[ \vec{Y}^{m=1}_{\ell=1,\alpha =0} + \vec{Y}^{m=-1}_{\ell=1,\alpha =0}\right].
\end{split}
\end{equation}
Finally, using this representation of the unit vectors and our matrix $\bm{R}$ for converting to real spherical harmonics (equation \ref{eq:real_sh_conversion}), one can write the coupling of cross-products of unit axis vectors and real radial/R, divergence/E, and curl/B vector spherical harmonics via
\begin{equation}
\begin{split}
\bm{K}_{\hat{x}\times\vec{Y}^{Q_2}_{\ell_2 m_2}\to\vec{Y}^{Q_3}_{\ell_3 m_3}} &= \frac{1}{\sqrt{2}}\sum_{m_a} \sum_{m_b}R_{m_2}^{m_a} \left(R^{-1}\right)_{m_3}^{m_b}  \left[- \bm{K}^{1,m_a;m_b}_{1,0,\ell_2,Q_2;\ell_3,Q_3} + \bm{K}^{-1,m_a;m_b}_{1,0,\ell_2,Q_2;\ell_3,Q_3}\ \right],\\
\bm{K}_{\hat{y}\times\vec{Y}^{Q_2}_{\ell_2 m_2}\to\vec{Y}^{Q_3}_{\ell_3 m_3}} &= \frac{i}{\sqrt{2}}\sum_{m_a} \sum_{m_b}R_{m_2}^{m_a} \left(R^{-1}\right)_{m_3}^{m_b}  \left[ \bm{K}^{1,m_a;m_b}_{1,0,\ell_2,Q_2;\ell_3,Q_3} + \bm{K}^{-1,m_a;m_b}_{1,0,\ell_2,Q_2;\ell_3,Q_3} \right],\\
\bm{K}_{\hat{z}\times\vec{Y}^{Q_2}_{\ell_2 m_2}\to\vec{Y}^{Q_3}_{\ell_3 m_3}} &= \sum_{m_a} \sum_{m_b}R_{m_2}^{m_a} \left(R^{-1}\right)_{m_3}^{m_b}\bm{K}^{0,m_a;m_b}_{1,0,\ell_2,Q_2;\ell_3,Q_3}.
\end{split}
\end{equation}

\section{Real Vector Spherical Harmonic Expansion of Aberration and Rotation to 3rd Order}\label{Appendix:full_3rd_order_expansion}
From our Taylor expansion of aberration and Rodrigues' formula, star deflections on the unit sphere due to rotation and aberration are given by
\begin{equation}
\vec{\Delta r} = \hat{k} \times(\hat{r} + \vec{\Delta r}_{\mathrm{VA}}) \sin(\omega) + \hat{k}\times(\hat{k} \times (\hat{r} + \vec{\Delta r}_{\mathrm{VA}})) \left(1 - \cos(\omega) \right).
\end{equation}
For a spacecraft with Earth-like speeds ($\beta = v/c \leq 10^{-4}$), we can expand the un-rotated aberration vector $\vec{\Delta r}_{\mathrm{VA}}$ in R- and E-mode spherical harmonics to third order (equation \ref{eq:aberration_z_sh_expansion}) for an arbitrary velocity direction (using equation \ref{eq:DVA_v_z_to_theta_phi}). For small arbitrary rotations with $\omega\ll1\,\mathrm{rad}$ (appropriate for telescopes tracking guide stars on a fixed field, but not for fully rotating telescopes like \textit{Gaia}), we can also expand $\sin(\omega)$ and $1 - \cos(\omega)$ in powers of $\omega$. Defining $\omega_{x,y,z} = \omega k_{x,y,z}$, and using the unit-vector/spherical harmonic cross-product coupling formula derived in appendix \ref{Appendix:VSH_cross_product_coupling}, we can now compute the vector spherical harmonic representation of rotation and aberration to arbitrary precision. Although they can be derived with this formalism, we will not record the radial modes as they are small and perpendicular to the telescope's focal plane. The 1st order aberration and rotation terms tangential to the unit sphere are:
\begin{equation}
    \sqrt{\frac{8\pi}{3}}\Biggl[\beta_x\vec{Y}^E_{11} + \beta_y\vec{Y}^E_{1-1} +\beta_z\vec{Y}^E_{10}
    +\omega_x\vec{Y}^B_{11} + \omega_y\vec{Y}^B_{1-1} +\omega_z\vec{Y}^B_{10}\Biggr],
\end{equation}
where the first 3 terms are due to first order aberration and the second 3 terms are first order rotations of the un-aberrated star positions. 

The 2nd order terms are
\begin{equation}\label{eq:DVA_2nd_order}
\begin{split}
-\frac{\sqrt{30\pi}}{15}& \left[\frac{\sqrt{3}}{2}(\beta_x^2 - \beta_y^2)\vec{Y}^E_{22} + \sqrt{3}\beta_x \beta_z \vec{Y}^E_{21} + \frac{1}{2}(3\beta_z^2 - \beta^2)\vec{Y}^E_{20}+ \sqrt{3}\beta_y \beta_z\vec{Y}^E_{2-1} + \sqrt{3}\beta_x \beta_y\vec{Y}^E_{2-2}\right]\\
+\frac{\sqrt{30\pi}}{15}& \left[\frac{\sqrt{3}}{2}(\omega_x^2 - \omega_y^2)\vec{Y}^E_{22} + \sqrt{3}\omega_x \omega_z \vec{Y}^E_{21} + \frac{1}{2}(3\omega_z^2 - \omega^2)\vec{Y}^E_{20}+ \sqrt{3}\omega_y \omega_z\vec{Y}^E_{2-1} + \sqrt{3}\omega_x \omega_y\vec{Y}^E_{2-2}\right]\\
+\sqrt{\frac{8\pi}{3}}& \left[\omega_x\beta_x\left(\frac{\sqrt{5}}{10}\vec{Y}^B_{20}-\frac{\sqrt{15}}{10}\vec{Y}^B_{22}\right) +  \omega_x\beta_y \left(\frac{1}{2}\vec{Y}^E_{10}-\frac{\sqrt{15}}{10}\vec{Y}^B_{2-2} \right) + \omega_x \beta_z \left(-\frac{1}{2}\vec{Y}^E_{1-1}-\frac{\sqrt{15}}{10}\vec{Y}^B_{21} \right)\right] \\ 
+\sqrt{\frac{8\pi}{3}}& \left[\omega_y\beta_x\left(\frac{1}{2}\vec{Y}^E_{11}-\frac{\sqrt{15}}{10}\vec{Y}^B_{2-2}\right) +  \omega_y\beta_y \left(\frac{\sqrt{5}}{10}\vec{Y}^B_{20}+\frac{\sqrt{15}}{10}\vec{Y}^B_{22} \right) + \omega_y \beta_z \left(\frac{1}{2}\vec{Y}^E_{11}-\frac{\sqrt{15}}{10}\vec{Y}^B_{2-1} \right)\right] \\
+\sqrt{\frac{8\pi}{3}}& \left[\omega_z\beta_x\left(\frac{1}{2}\vec{Y}^E_{1-1}-\frac{\sqrt{15}}{10}\vec{Y}^B_{21}\right) +  \omega_z\beta_y \left(-\frac{1}{2}\vec{Y}^E_{11}-\frac{\sqrt{15}}{10}\vec{Y}^B_{2-1} \right) + \omega_z \beta_z \left(-\frac{\sqrt{5}}{5}\vec{Y}^B_{20} \right)\right]
\end{split}
\end{equation}
In  the above, terms in the first line are due to second order aberration, terms in the second line are due to second order rotation of un-aberrated star positions, and terms in the last three lines are due to first order rotation of first order aberration.

The 3rd order aberration and rotation terms are
\begin{align}\label{eq:DVA_3rd_order}
&\Biggl\{\frac{\sqrt{6\pi}}{15}\beta^2 \Biggl[ \beta_x\vec{Y}^E_{11} + \beta_y\vec{Y}^E_{1-1} +\beta_z\vec{Y}^E_{10}\Biggr]
+ \frac{4\sqrt{21\pi}}{105} \Biggl[ \frac{\sqrt{10}}{4} \beta_x\left(\beta_x^2 - 3\beta_y^2\right)\vec{Y}^E_{33} + \frac{\sqrt{15}}{2}\beta_z\left(\beta_x^2 - \beta_y^2 \right)\vec{Y}^E_{32} + \sqrt{\frac{3}{8}}\beta_x\left(5\beta_z^2 - \beta^2 \right)\vec{Y}^E_{31} \notag \\ &\qquad+ \frac{1}{2}\left( 5\beta_z^3 - 3\beta_z \beta^2 \right)\vec{Y}^E_{30} + \sqrt{\frac{3}{8}}\beta_y\left(5\beta_z^2 - \beta^2 \right)\vec{Y}^E_{3-1} + \sqrt{15}\beta_x \beta_y \beta_z\vec{Y}^E_{3-2} + \frac{\sqrt{10}}{4}\beta_y\left(3\beta_x^2 - \beta_y ^2\right)\vec{Y}^E_{3-3} \Biggr] \Biggr\} \notag\\
-&\Biggl\{\ \frac{\omega^2}{3}\sqrt{\frac{2\pi}{3}}\left[ \omega_x\vec{Y}^B_{11} + \omega_y\vec{Y}^B_{1-1} + \omega_z\vec{Y}^B_{10} \right]\Biggr\} \notag\\
+&\Biggl\{ \frac{\sqrt{6} \sqrt{\pi} \left(- 13 \beta^{2} \omega_{x} + \beta_{x}^{2} \omega_{x} + 2 \beta_{x} \beta_{y} \omega_{y} + 2 \beta_{x} \beta_{z} \omega_{z} - \beta_{y}^{2} \omega_{x} - \beta_{z}^{2} \omega_{x}\right)}{60} \vec{Y}^B_{11} \notag\\ &\qquad + \frac{\sqrt{6} \sqrt{\pi} \left(- 13 \beta^{2} \omega_{y} - \beta_{x}^{2} \omega_{y} + 2 \beta_{x} \beta_{y} \omega_{x} + \beta_{y}^{2} \omega_{y} + 2 \beta_{y} \beta_{z} \omega_{z} - \beta_{z}^{2} \omega_{y}\right)}{60}\vec{Y}^B_{1-1} \notag\\
&\qquad + \frac{\sqrt{6} \sqrt{\pi} \left(- 7 \beta^{2} \omega_{z} + \beta_{x} \beta_{z} \omega_{x} + \beta_{y} \beta_{z} \omega_{y} + \beta_{z}^{2} \omega_{z}\right)}{30}\vec{Y}^B_{10} + \frac{\sqrt{30} \sqrt{\pi} \beta_{z} \left(- \beta_{x} \omega_{y} + \beta_{y} \omega_{x}\right)}{30}\vec{Y}^E_{20} \notag\\
&\qquad+ \frac{4 \sqrt{21} \sqrt{\pi} \left(- 2 \beta_{x} \beta_{z} \omega_{x} - 2 \beta_{y} \beta_{z} \omega_{y} - \omega_{z} \left(\beta^{2} - 3 \beta_{z}^{2}\right)\right)}{105}\vec{Y}^B_{30} \notag\\
&\qquad + \frac{\sqrt{10} \sqrt{\pi} \left(2 \beta_{x} \beta_{y} \omega_{x} - 2 \beta_{y} \beta_{z} \omega_{z} - \omega_{y} \left(\beta^{2} - 3 \beta_{z}^{2}\right) - \omega_{y} \left(\beta_{x}^{2} - \beta_{y}^{2}\right)\right)}{60}\vec{Y}^E_{21} \notag\\
&\qquad+ \frac{\sqrt{10} \sqrt{\pi} \left(- 2 \beta_{x} \beta_{y} \omega_{y} + 2 \beta_{x} \beta_{z} \omega_{z} + \omega_{x} \left(\beta^{2} - 3 \beta_{z}^{2}\right) - \omega_{x} \left(\beta_{x}^{2} - \beta_{y}^{2}\right)\right)}{60}\vec{Y}^E_{2-1} \notag\\
&\qquad + \frac{\sqrt{10} \sqrt{\pi} \left(- 2 \beta_{x} \beta_{y} \omega_{z} + \beta_{x} \beta_{z} \omega_{y} + \beta_{y} \beta_{z} \omega_{x}\right)}{30}\vec{Y}^E_{22} + \frac{\sqrt{10} \sqrt{\pi} \left(- \beta_{x} \beta_{z} \omega_{x} + \beta_{y} \beta_{z} \omega_{y} + \omega_{z} \left(\beta_{x}^{2} - \beta_{y}^{2}\right)\right)}{30}\vec{Y}^E_{2-2} \notag\\
&\qquad + \frac{2 \sqrt{14} \sqrt{\pi} \left(- 2 \beta_{x} \beta_{y} \omega_{y} + 8 \beta_{x} \beta_{z} \omega_{z} - 2 \omega_{x} \left(\beta^{2} - 3 \beta_{z}^{2}\right) - \omega_{x} \left(\beta_{x}^{2} - \beta_{y}^{2}\right)\right)}{105}\vec{Y}^B_{31} \notag\\
&\qquad + \frac{2 \sqrt{14} \sqrt{\pi} \left(- 2 \beta_{x} \beta_{y} \omega_{x} + 8 \beta_{y} \beta_{z} \omega_{z} - 2 \omega_{y} \left(\beta^{2} - 3 \beta_{z}^{2}\right) + \omega_{y} \left(\beta_{x}^{2} - \beta_{y}^{2}\right)\right)}{105}\vec{Y}^E_{3-1} \notag\\
&\qquad + \frac{4 \sqrt{35} \sqrt{\pi} \left(2 \beta_{x} \beta_{z} \omega_{x} - 2 \beta_{y} \beta_{z} \omega_{y} + \omega_{z} \left(\beta_{x}^{2} - \beta_{y}^{2}\right)\right)}{105}\vec{Y}^B_{32} + \frac{8 \sqrt{35} \sqrt{\pi} \left(\beta_{x} \beta_{y} \omega_{z} + \beta_{x} \beta_{z} \omega_{y} + \beta_{y} \beta_{z} \omega_{x}\right)}{105}\vec{Y}^E_{3-2} \notag\\
&\qquad + \frac{2 \sqrt{210} \sqrt{\pi} \left(- 2 \beta_{x} \beta_{y} \omega_{y} + \omega_{x} \left(\beta_{x}^{2} - \beta_{y}^{2}\right)\right)}{105}\vec{Y}^B_{33} + \frac{2 \sqrt{210} \sqrt{\pi} \left(2 \beta_{x} \beta_{y} \omega_{x} + \omega_{y} \left(\beta_{x}^{2} - \beta_{y}^{2}\right)\right)}{105}\vec{Y}^E_{3-3} \notag\\
+&\Biggr\{ \frac{\sqrt{6} \sqrt{\pi} \left(- 2 \beta_{x} \omega_{x}^{2} - 9 \beta_{x} \omega_{y}^{2} - 9 \beta_{x} \omega_{z}^{2} + 7 \beta_{y} \omega_{x} \omega_{y} + 7 \beta_{z} \omega_{x} \omega_{z}\right)}{30} \vec{Y}^E_{11} \notag\\
&\qquad+ \frac{\sqrt{6} \sqrt{\pi} \left(7 \beta_{x} \omega_{x} \omega_{y} - 9 \beta_{y} \omega_{x}^{2} - 2 \beta_{y} \omega_{y}^{2} - 9 \beta_{y} \omega_{z}^{2} + 7 \beta_{z} \omega_{y} \omega_{z}\right)}{30}\vec{Y}^E_{1-1}
\notag\\
&\qquad+ \frac{\sqrt{6} \sqrt{\pi} \left(7 \beta_{x} \omega_{x} \omega_{z} + 7 \beta_{y} \omega_{y} \omega_{z} - 9 \beta_{z} \omega_{x}^{2} - 9 \beta_{z} \omega_{y}^{2} - 2 \beta_{z} \omega_{z}^{2}\right)}{30}\vec{Y}^E_{10} + \frac{\sqrt{30} \sqrt{\pi} \omega_{z} \left(- \beta_{x} \omega_{y} + \beta_{y} \omega_{x}\right)}{30}\vec{Y}^B_{20}\notag\\ &\qquad+ \frac{\sqrt{10} \sqrt{\pi} \left(- \beta_{x} \omega_{y} \omega_{z} - \beta_{y} \omega_{x} \omega_{z} + 2 \beta_{z} \omega_{x} \omega_{y}\right)}{30}\vec{Y}^B_{22} + \frac{\sqrt{10} \sqrt{\pi} \left(\beta_{x} \omega_{x} \omega_{z} - \beta_{y} \omega_{y} \omega_{z} - \beta_{z} \omega_{x}^{2} + \beta_{z} \omega_{y}^{2}\right)}{30}\vec{Y}^B_{2-2}\notag\\
&\qquad+ \frac{\sqrt{10} \sqrt{\pi} \left(- \beta_{x} \omega_{x} \omega_{y} + \beta_{y} \omega_{x}^{2} - \beta_{y} \omega_{z}^{2} + \beta_{z} \omega_{y} \omega_{z}\right)}{30}\vec{Y}^B_{21} + \frac{\sqrt{10} \sqrt{\pi} \left(- \beta_{x} \omega_{y}^{2} + \beta_{x} \omega_{z}^{2} + \beta_{y} \omega_{x} \omega_{y} - \beta_{z} \omega_{x} \omega_{z}\right)}{30}\vec{Y}^B_{2-1}\notag\\
&\qquad+ \frac{\sqrt{210} \sqrt{\pi} \left(- \omega_{x} \left(\beta_{x} \omega_{x} - \beta_{y} \omega_{y}\right) + \omega_{y} \left(\beta_{x} \omega_{y} + \beta_{y} \omega_{x}\right)\right)}{105}\vec{Y}^E_{33} + \frac{\sqrt{210} \sqrt{\pi} \left(- 2 \beta_{x} \omega_{x} \omega_{y} - \beta_{y} \omega_{x}^{2} + \beta_{y} \omega_{y}^{2}\right)}{105}\vec{Y}^E_{3-3}\notag\\ &\qquad+ \frac{2 \sqrt{35} \sqrt{\pi} \left(- 2 \beta_{x} \omega_{x} \omega_{z} + 2 \beta_{y} \omega_{y} \omega_{z} - \beta_{z} \omega_{x}^{2} + \beta_{z} \omega_{y}^{2}\right)}{105}\vec{Y}^E_{32} + \frac{4 \sqrt{35} \sqrt{\pi} \left(- \beta_{x} \omega_{y} \omega_{z} - \beta_{y} \omega_{x} \omega_{z} - \beta_{z} \omega_{x} \omega_{y}\right)}{105}\vec{Y}^E_{3-2}\notag\\
&\qquad+ \frac{ \sqrt{14} \sqrt{\pi} \left(3 \beta_{x} \omega_{x}^{2} + \beta_{x} \omega_{y}^{2} - 4 \beta_{x} \omega_{z}^{2} + 2 \beta_{y} \omega_{x} \omega_{y} - 8 \beta_{z} \omega_{x} \omega_{z}\right)}{105}\vec{Y}^E_{31} \notag\\
&\qquad+ \frac{ \sqrt{14} \sqrt{\pi} \left(2 \beta_{x} \omega_{x} \omega_{y} + \beta_{y} \omega_{x}^{2} + 3 \beta_{y} \omega_{y}^{2} - 4 \beta_{y} \omega_{z}^{2} - 8 \beta_{z} \omega_{y} \omega_{z}\right)}{105}\vec{Y}^E_{3-1}\notag\\
&\qquad+ \frac{2 \sqrt{21} \sqrt{\pi} \left(\omega_{x} \left(\beta_{x} \omega_{z} + \beta_{z} \omega_{x}\right) + \omega_{y} \left(\beta_{y} \omega_{z} + \beta_{z} \omega_{y}\right) + \omega_{z} \left(\beta_{x} \omega_{x} + \beta_{y} \omega_{y} - 2 \beta_{z} \omega_{z}\right)\right)}{105}\vec{Y}^E_{30}\Biggl\}.
\end{align}
The curly brackets group the terms into types. Terms in the first set of curly brackets are third order tangential aberration E-modes. Terms in the second set of curly brackets are third order rotations of the un-aberrated star positions. Terms in the third set of curly brackets are tangential components of first order rotations of the second order radial and tangential aberration terms.  Terms in the fourth set of curly brackets are the tangential components of second order rotations of first order aberration E-modes (there are no first order aberration R-modes).

\section{Noise Contribution to Spherical Harmonic Templates}\label{Appendix:S_N_Orthogonal_Modes}
Model the (real) Fourier transform of the star deflections as a sum of Gravitational Wave Background E- and B- spherical harmonics, plus some random noise 
\begin{equation}
    \vec{d}(i,f) = \sum_{Q,\ell,m}s^Q_{\ell m}(f)\vec{Y}^Q_{\ell m}(\hat{r_i}) + \vec{n}_i(f).
\end{equation}
For the simple case of isotropic stars with isotropic stationary noise, with no correlations between different stars, the noise obeys
\begin{equation}
    \left< \vec{n}_i(f) \cdot \vec{n}_j(f') \right> = 2 \sigma_\theta^2\Delta t\delta_{ij}\delta_{ff'},
\end{equation}
with a random direction on the 2-dimensional focal plane. On a full sky of evenly distributed stars,
\begin{equation}
   a^{Q}_{\ell m}(f) = \sum_{i=1}^{i=N_*}\vec{T}^Q_{\ell m}(\hat{r}_i)\cdot \vec{d}(i,f) = s^Q_{\ell m}(f) +  n^Q_{\ell m}(f)
\end{equation}
Since on a full sky of evenly distributed stars, the proper spherical harmonic amplitude discrete estimators obey
\begin{equation}
  \sum_{i=1}^{i=N_*}\vec{T}^Q_{\ell m}(\hat{r}_i)\cdot \vec{T}^{Q'}_{\ell' m'}(\hat{r}_i) = \frac{4 \pi}{N_*}\delta_{QQ'}\delta_{\ell \ell'}\delta_{m m'},  
\end{equation}
the noise projection onto the template obeys
\begin{equation}
    \left< n^Q_{\ell m}(f)n^{Q'}_{\ell' m'}(f') \right>= \frac{4 \pi \sigma_{\theta}^2 \Delta t}{ N_*}\delta_{QQ'}\delta_{\ell \ell'}\delta_{m m'}\delta_{f f'}.
\end{equation}
Including signal and noise,
\begin{equation} \label{eq:appendix_A_signal_plus_noise}
     \left< a^{Q}_{\ell m}(f)a^{Q'}_{\ell' m'}(f')\right> = \left( C^{\rm GWB}_{\ell}(f) + \frac{4 \pi \sigma_{\theta}^2 \Delta t}{ N_*}\right) \delta_{QQ'}\delta_{\ell \ell'}\delta_{m m'}\delta_{f f'}.
\end{equation}
Let $C^Q_{\ell m}$ represent $[a^{Q}_{\ell m}]^2$, where we have dropped the frequency sub-index (since there are no off-diagonal frequency correlations). To construct our covariance, we use the fact that for our assumed zero-centered Gaussian distributed noise and signal harmonic amplitudes,
\begin{equation} \label{eq:appendix_A_variance}
    \left< [C^Q_{\ell m}]^2 \right> = 3 \left< a^{Q}_{\ell m}(f)a^{Q}_{\ell m}(f)\right>^2.
\end{equation}
Then, from equations \ref{eq:appendix_A_signal_plus_noise} and \ref{eq:appendix_A_variance},
\begin{equation}
    Cov[C^Q_{\ell m}] = 2\left( C^{\rm GWB}_{\ell}(f) + \frac{4 \pi \sigma_{\theta}^2 \Delta t}{N_*}\right)^2 \delta_{QQ'}\delta_{\ell \ell'}\delta_{m m'}\delta_{f f'}.
\end{equation}

The second term in equation \ref{eq:appendix_A_signal_plus_noise} is a nuisance noise bias which can complicate the interpretation of results, particularly if there is some frequency dependence to the astrometric noise. Fortunately, since the gravitational wave signal is dominated by large-scale modes and the astrometric noise is un-correlated between different stars, we can remove the noise bias with negligible signal loss by subtracting the auto-correlation term for each star. To do so, we define $\tilde{C}^Q_{\ell m}(f)$ as 
\begin{equation}
\begin{split}
\tilde{C}^Q_{\ell m}(f) &=  \sum_{i=1}^{i=N_*} \sum_{j\neq i}^{j=N_*}\left(\vec{T}^Q_{\ell m}(\hat{r}_i)\cdot \vec{d}(i,f)\right)\left(\vec{T}^Q_{\ell m}(\hat{r}_j)\cdot \vec{d}(j,f)\right)\\
   \tilde{C}^Q_{\ell m}(f) &=  \left(\sum_{i=1}^{i=N_*}\vec{T}^Q_{\ell m}(\hat{r}_i)\cdot \vec{d}(i,f)\right)^2 - \sum_{i=1}^{i=N_*}\left(\vec{T}^Q_{\ell m}(\hat{r}_i)\cdot \vec{d}(i,f)\right)^2 \\
   \tilde{C}^Q_{\ell m}(f) &= C^Q_{\ell m}(f) -\sum_{i=1}^{i=N_*}\left(\vec{T}^Q_{\ell m}(\hat{r}_i)\cdot \vec{d}(i,f)\right)^2.
   \end{split}
\end{equation}
Since we explicitly remove all star auto-correlations, $\tilde{C}^Q_{\ell m}(f)$ has no (spatially un-correlated) noise bias. The expectation value of $\tilde{C}^Q_{\ell m}$ is 
\begin{equation}
    \left< \tilde{C}^Q_{\ell m}(f) \right> = C^{\rm GWB}_{\ell}(f)  -  \sum_{Q' \ell' m'} \sum_{i=1}^{i=N_*} [\vec{T}^Q_{\ell m}(\hat{r}_i)\cdot \vec{Y}^{Q'}_{\ell' m'}(\hat{r}_i)]^2 C^{\rm GWB}_{\ell'}(f)
\end{equation}
The second term can be computed exactly, but generally $[\vec{T}^Q_{\ell m}(\hat{r}_i)\cdot \vec{Y}^{Q'}_{\ell' m'}(\hat{r}_i)]^2\sim \order{\frac{1}{N_*^2}}$, and since the GWB signal is dominated by just a few large scale $\ell$ modes, 
\begin{equation}
    \left< \tilde{C}^Q_{\ell m}(f) \right> \approx C^{\rm GWB}_{\ell}(f)\left[1 - \order{\frac{1}{N_*}}\right].
\end{equation}
As long as $N_*$ is large, there is almost no signal loss associated with the removal of star auto-correlations. This procedure removes any noise bias that is un-correlated between stars, even if there is a red noise component in frequency. If correlated noise is found between neighboring pixels, or even across plates in the focal plane of the telescope, a more conservative form of this procedure could be used to remove all correlations up to a certain angular scale or all correlations between the same plate, while still minimally reducing the statistical power of the measurement. However, noise that is correlated across the entire focal plane, such as large scale thermal expansion effects, remains a source of potential bias.

For a more realistic partial sky analysis with DVA-free $|m|=2$ modes, replace factors of $4\pi$ in the noise terms of the above computations with $\frac{5\theta^2}{16\pi}$, where $\theta$ is the radius of the field of view. The noise bias can be removed with the same technique of excising star auto-correlations described above, but, to avoid introducing a possible small bias from DVA leakage, one should remove a DVA fit from the data before removing the noise bias.

\bibliography{main}{}

@ARTICLE{Nanograv2023,
       author = {{Agazie}, Gabriella and {Anumarlapudi}, Akash and {Archibald}, Anne M. and {Arzoumanian}, Zaven and {Baker}, Paul T. and {B{\'e}csy}, Bence and {Blecha}, Laura and {Brazier}, Adam and {Brook}, Paul R. and {Burke-Spolaor}, Sarah and {Burnette}, Rand and {Case}, Robin and {Charisi}, Maria and {Chatterjee}, Shami and {Chatziioannou}, Katerina and {Cheeseboro}, Belinda D. and {Chen}, Siyuan and {Cohen}, Tyler and {Cordes}, James M. and {Cornish}, Neil J. and {Crawford}, Fronefield and {Cromartie}, H. Thankful and {Crowter}, Kathryn and {Cutler}, Curt J. and {Decesar}, Megan E. and {Degan}, Dallas and {Demorest}, Paul B. and {Deng}, Heling and {Dolch}, Timothy and {Drachler}, Brendan and {Ellis}, Justin A. and {Ferrara}, Elizabeth C. and {Fiore}, William and {Fonseca}, Emmanuel and {Freedman}, Gabriel E. and {Garver-Daniels}, Nate and {Gentile}, Peter A. and {Gersbach}, Kyle A. and {Glaser}, Joseph and {Good}, Deborah C. and {G{\"u}ltekin}, Kayhan and {Hazboun}, Jeffrey S. and {Hourihane}, Sophie and {Islo}, Kristina and {Jennings}, Ross J. and {Johnson}, Aaron D. and {Jones}, Megan L. and {Kaiser}, Andrew R. and {Kaplan}, David L. and {Kelley}, Luke Zoltan and {Kerr}, Matthew and {Key}, Joey S. and {Klein}, Tonia C. and {Laal}, Nima and {Lam}, Michael T. and {Lamb}, William G. and {Lazio}, T. Joseph W. and {Lewandowska}, Natalia and {Littenberg}, Tyson B. and {Liu}, Tingting and {Lommen}, Andrea and {Lorimer}, Duncan R. and {Luo}, Jing and {Lynch}, Ryan S. and {Ma}, Chung-Pei and {Madison}, Dustin R. and {Mattson}, Margaret A. and {McEwen}, Alexander and {McKee}, James W. and {McLaughlin}, Maura A. and {McMann}, Natasha and {Meyers}, Bradley W. and {Meyers}, Patrick M. and {Mingarelli}, Chiara M.~F. and {Mitridate}, Andrea and {Natarajan}, Priyamvada and {Ng}, Cherry and {Nice}, David J. and {Ocker}, Stella Koch and {Olum}, Ken D. and {Pennucci}, Timothy T. and {Perera}, Benetge B.~P. and {Petrov}, Polina and {Pol}, Nihan S. and {Radovan}, Henri A. and {Ransom}, Scott M. and {Ray}, Paul S. and {Romano}, Joseph D. and {Sardesai}, Shashwat C. and {Schmiedekamp}, Ann and {Schmiedekamp}, Carl and {Schmitz}, Kai and {Schult}, Levi and {Shapiro-Albert}, Brent J. and {Siemens}, Xavier and {Simon}, Joseph and {Siwek}, Magdalena S. and {Stairs}, Ingrid H. and {Stinebring}, Daniel R. and {Stovall}, Kevin and {Sun}, Jerry P. and {Susobhanan}, Abhimanyu and {Swiggum}, Joseph K. and {Taylor}, Jacob and {Taylor}, Stephen R. and {Turner}, Jacob E. and {Unal}, Caner and {Vallisneri}, Michele and {van Haasteren}, Rutger and {Vigeland}, Sarah J. and {Wahl}, Haley M. and {Wang}, Qiaohong and {Witt}, Caitlin A. and {Young}, Olivia and {Nanograv Collaboration}},
        title = "{The NANOGrav 15 yr Data Set: Evidence for a Gravitational-wave Background}",
      journal = {\apjl},
         year = 2023,
        month = jul,
       volume = {951},
       number = {1},
          eid = {L8},
        pages = {L8},
          doi = {10.3847/2041-8213/acdac6},
archivePrefix = {arXiv},
       eprint = {2306.16213},
 primaryClass = {astro-ph.HE},
       adsurl = {https://ui.adsabs.harvard.edu/abs/2023ApJ...951L...8A}
}

@ARTICLE{Book2011,
       author = {{Book}, Laura G. and {Flanagan}, {\'E}anna {\'E}.},
        title = "{Astrometric effects of a stochastic gravitational wave background}",
      journal = {\prd},
         year = 2011,
        month = jan,
       volume = {83},
       number = {2},
          eid = {024024},
        pages = {024024},
          doi = {10.1103/PhysRevD.83.024024},
archivePrefix = {arXiv},
       eprint = {1009.4192},
 primaryClass = {astro-ph.CO},
       adsurl = {https://ui.adsabs.harvard.edu/abs/2011PhRvD..83b4024B}
}

@ARTICLE{Wang2021,
       author = {{Wang}, Yijun and {Pardo}, Kris and {Chang}, Tzu-Ching and {Dor{\'e}}, Olivier},
        title = "{Gravitational wave detection with photometric surveys}",
      journal = {\prd},
         year = 2021,
        month = apr,
       volume = {103},
       number = {8},
          eid = {084007},
        pages = {084007},
          doi = {10.1103/PhysRevD.103.084007},
archivePrefix = {arXiv},
       eprint = {2010.02218},
 primaryClass = {gr-qc},
       adsurl = {https://ui.adsabs.harvard.edu/abs/2021PhRvD.103h4007W}
}

@ARTICLE{Qin2019,
       author = {{Qin}, Wenzer and {Boddy}, Kimberly K. and {Kamionkowski}, Marc and {Dai}, Liang},
        title = "{Pulsar-timing arrays, astrometry, and gravitational waves}",
      journal = {\prd},
         year = 2019,
        month = mar,
       volume = {99},
       number = {6},
          eid = {063002},
        pages = {063002},
          doi = {10.1103/PhysRevD.99.063002},
archivePrefix = {arXiv},
       eprint = {1810.02369},
 primaryClass = {astro-ph.CO},
       adsurl = {https://ui.adsabs.harvard.edu/abs/2019PhRvD..99f3002Q}
}

@ARTICLE{Wang2022,
       author = {{Wang}, Yijun and {Pardo}, Kris and {Chang}, Tzu-Ching and {Dor{\'e}}, Olivier},
        title = "{Constraining the Stochastic Gravitational Wave Background with Photometric Surveys}",
         year = 2022,
        journal = {arXiv e-prints},
        month = may,
          eid = {arXiv:2205.07962},
          pages = {arXiv:2205.07962},
archivePrefix = {arXiv},
       eprint = {2205.07962}
}

@ARTICLE{Phinney2001,
       author = {{Phinney}, E.~S.},
        title = "{A Practical Theorem on Gravitational Wave Backgrounds}",
      journal = {arXiv e-prints},
         year = 2001,
        month = aug,
          eid = {astro-ph/0108028},
        pages = {astro-ph/0108028},
archivePrefix = {arXiv},
       eprint = {astro-ph/0108028},
 primaryClass = {astro-ph},
       adsurl = {https://ui.adsabs.harvard.edu/abs/2001astro.ph..8028P}
}

@ARTICLE{2025arXiv250718593V,
       author = {{Vaglio}, Massimo and {Falxa}, Mikel and {Mentasti}, Giorgio and {Renzini}, Arianna I. and {Kuntz}, Adrien and {Barausse}, Enrico and {Contaldi}, Carlo and {Sesana}, Alberto},
        title = "{Searching for Gravitational Waves with Gaia and its Cross-Correlation with PTA: Absolute vs Relative Astrometry}",
      journal = {arXiv e-prints},
         year = 2025,
        month = jul,
          eid = {arXiv:2507.18593},
        pages = {arXiv:2507.18593},
          doi = {10.48550/arXiv.2507.18593},
archivePrefix = {arXiv},
       eprint = {2507.18593},
 primaryClass = {gr-qc},
       adsurl = {https://ui.adsabs.harvard.edu/abs/2025arXiv250718593V}
}

@ARTICLE{2023arXiv230614968P,
       author = {{Pardo}, Kris and {Chang}, Tzu-Ching and {Dor{\'e}}, Olivier and {Wang}, Yijun},
        title = "{Gravitational Wave Detection with Relative Astrometry using Roman's Galactic Bulge Time Domain Survey}",
      journal = {arXiv e-prints},
         year = 2023,
        month = jun,
          eid = {arXiv:2306.14968},
        pages = {arXiv:2306.14968},
          doi = {10.48550/arXiv.2306.14968},
archivePrefix = {arXiv},
       eprint = {2306.14968},
 primaryClass = {astro-ph.GA},
       adsurl = {https://ui.adsabs.harvard.edu/abs/2023arXiv230614968P}
}

@ARTICLE{2025PhRvD.112d2002Z,
       author = {{Zhang}, Benjamin and {Pardo}, Kris and {Wang}, Yijun and {Bouma}, Luke and {Chang}, Tzu-Ching and {Dor{\'e}}, Olivier},
        title = "{Fast Bayesian method for coherent gravitational wave searches with relative astrometry}",
      journal = {\prd},
         year = 2025,
        month = aug,
       volume = {112},
       number = {4},
          eid = {042002},
        pages = {042002},
          doi = {10.1103/qzys-t232},
archivePrefix = {arXiv},
       eprint = {2506.19206},
 primaryClass = {astro-ph.IM},
       adsurl = {https://ui.adsabs.harvard.edu/abs/2025PhRvD.112d2002Z}
}

@article{shuster2003stellar,
  title={Stellar aberration and parallax: a tutorial},
  author={Shuster, Malcolm D},
  journal={The Journal of the astronautical sciences},
  volume={51},
  number={4},
  pages={477--494},
  year={2003},
  publisher={Springer}
}

@article{PhysRevD.67.023501,
  title = {E/B decomposition of finite pixelized CMB maps},
  author = {Bunn, Emory F. and Zaldarriaga, Matias and Tegmark, Max and de Oliveira-Costa, Angelica},
  journal = {Phys. Rev. D},
  volume = {67},
  issue = {2},
  pages = {023501},
  numpages = {14},
  year = {2003},
  month = {Jan},
  publisher = {American Physical Society},
  doi = {10.1103/PhysRevD.67.023501},
  url = {https://link.aps.org/doi/10.1103/PhysRevD.67.023501}
}

@ARTICLE{2007PhRvD..76d3001S,
       author = {{Smith}, Kendrick M. and {Zaldarriaga}, Matias},
        title = "{General solution to the E-B mixing problem}",
      journal = {\prd},
         year = 2007,
        month = aug,
       volume = {76},
       number = {4},
          eid = {043001},
        pages = {043001},
          doi = {10.1103/PhysRevD.76.043001},
archivePrefix = {arXiv},
       eprint = {astro-ph/0610059},
 primaryClass = {astro-ph},
       adsurl = {https://ui.adsabs.harvard.edu/abs/2007PhRvD..76d3001S}
}

@article{10.1111/j.1365-246X.2008.03944.x,
    author = {Ivers, D. J. and Phillips, C. G.},
    title = {Scalar and vector spherical harmonic spectral equations of rotating magnetohydrodynamics},
    journal = {Geophysical Journal International},
    volume = {175},
    number = {3},
    pages = {955-974},
    year = {2008},
    month = {12},
    issn = {0956-540X},
    doi = {10.1111/j.1365-246X.2008.03944.x},
    url = {https://doi.org/10.1111/j.1365-246X.2008.03944.x},
    eprint = {https://academic.oup.com/gji/article-pdf/175/3/955/5997905/175-3-955.pdf},
}

@article{james1973adams,
  title={The Adams and Elsasser dynamo integrals},
  author={James, Reginald William},
  journal={Proceedings of the Royal Society of London. A. Mathematical and Physical Sciences},
  volume={331},
  number={1587},
  pages={469--478},
  year={1973},
  publisher={The Royal Society London}
}

@techreport{pollaine2003measuring,
  title={Measuring spherical harmonic coefficients on a sphere},
  author={Pollaine, S and Haan, SW},
  year={2003},
  institution={Lawrence Livermore National Laboratory (LLNL), Livermore, CA}
}

@ARTICLE{2026PASP..138d4507M,
       author = {{McKinnon}, Kevin A. and {van der Marel}, Roeland P.},
        title = "{Simulating Roman+Gaia Combined Astrometry, Parallaxes, and Proper Motions}",
      journal = {\pasp},
         year = 2026,
        month = apr,
       volume = {138},
       number = {4},
          eid = {044507},
        pages = {044507},
          doi = {10.1088/1538-3873/ae5a73},
archivePrefix = {arXiv},
       eprint = {2602.00310},
 primaryClass = {astro-ph.IM},
       adsurl = {https://ui.adsabs.harvard.edu/abs/2026PASP..138d4507M}
}

@ARTICLE{2026arXiv260824998L,
       author = {{Lam}, Casey Y. and {Lu}, Jessica R. and {El-Badry}, Kareem and {Seth}, Anil and {Simon}, Joshua D. and {Abrams}, Natasha S. and {Bellini}, Andrea and {Hosek}, Jr., Matthew W. and {McGill}, Peter},
        title = "{Black hole astrometric binaries in the Roman Galactic Bulge Time Domain Survey}",
      journal = {arXiv e-prints},
         year = 2026,
        month = aug,
          eid = {arXiv:2608.24998},
        pages = {arXiv:2608.24998},
          doi = {10.48550/arXiv.2608.24998},
archivePrefix = {arXiv},
       eprint = {2608.24998},
 primaryClass = {astro-ph.SR},
       adsurl = {https://ui.adsabs.harvard.edu/abs/2026arXiv260824998L}
}

@ARTICLE{2021A&A...649A...9G,
       author = {{Gaia Collaboration} and {Klioner}, S.~A. and {Mignard}, F. and {Lindegren}, L. and {Bastian}, U. and {McMillan}, P.~J. and {Hern{\'a}ndez}, J. and {Hobbs}, D. and {Ramos-Lerate}, M. and {Biermann}, M. and {Bombrun}, A. and {de Torres}, A. and {Gerlach}, E. and {Geyer}, R. and {Hilger}, T. and {Lammers}, U. and {Steidelm{\"u}ller}, H. and {Stephenson}, C.~A. and {Brown}, A.~G.~A. and {Vallenari}, A. and {Prusti}, T. and {de Bruijne}, J.~H.~J. and {Babusiaux}, C. and {Creevey}, O.~L. and {Evans}, D.~W. and {Eyer}, L. and {Hutton}, A. and {Jansen}, F. and {Jordi}, C. and {Luri}, X. and {Panem}, C. and {Pourbaix}, D. and {Randich}, S. and {Sartoretti}, P. and {Soubiran}, C. and {Walton}, N.~A. and {Arenou}, F. and {Bailer-Jones}, C.~A.~L. and {Cropper}, M. and {Drimmel}, R. and {Katz}, D. and {Lattanzi}, M.~G. and {van Leeuwen}, F. and {Bakker}, J. and {Casta{\~n}eda}, J. and {De Angeli}, F. and {Ducourant}, C. and {Fabricius}, C. and {Fouesneau}, M. and {Fr{\'e}mat}, Y. and {Guerra}, R. and {Guerrier}, A. and {Guiraud}, J. and {Jean-Antoine Piccolo}, A. and {Masana}, E. and {Messineo}, R. and {Mowlavi}, N. and {Nicolas}, C. and {Nienartowicz}, K. and {Pailler}, F. and {Panuzzo}, P. and {Riclet}, F. and {Roux}, W. and {Seabroke}, G.~M. and {Sordo}, R. and {Tanga}, P. and {Th{\'e}venin}, F. and {Gracia-Abril}, G. and {Portell}, J. and {Teyssier}, D. and {Altmann}, M. and {Andrae}, R. and {Bellas-Velidis}, I. and {Benson}, K. and {Berthier}, J. and {Blomme}, R. and {Brugaletta}, E. and {Burgess}, P.~W. and {Busso}, G. and {Carry}, B. and {Cellino}, A. and {Cheek}, N. and {Clementini}, G. and {Damerdji}, Y. and {Davidson}, M. and {Delchambre}, L. and {Dell'Oro}, A. and {Fern{\'a}ndez-Hern{\'a}ndez}, J. and {Galluccio}, L. and {Garc{\'\i}a-Lario}, P. and {Garcia-Reinaldos}, M. and {Gonz{\'a}lez-N{\'u}{\~n}ez}, J. and {Gosset}, E. and {Haigron}, R. and {Halbwachs}, J.-L. and {Hambly}, N.~C. and {Harrison}, D.~L. and {Hatzidimitriou}, D. and {Heiter}, U. and {Hestroffer}, D. and {Hodgkin}, S.~T. and {Holl}, B. and {Jan{\ss}en}, K. and {Jevardat de Fombelle}, G. and {Jordan}, S. and {Krone-Martins}, A. and {Lanzafame}, A.~C. and {L{\"o}ffler}, W. and {Lorca}, A. and {Manteiga}, M. and {Marchal}, O. and {Marrese}, P.~M. and {Moitinho}, A. and {Mora}, A. and {Muinonen}, K. and {Osborne}, P. and {Pancino}, E. and {Pauwels}, T. and {Recio-Blanco}, A. and {Richards}, P.~J. and {Riello}, M. and {Rimoldini}, L. and {Robin}, A.~C. and {Roegiers}, T. and {Rybizki}, J. and {Sarro}, L.~M. and {Siopis}, C. and {Smith}, M. and {Sozzetti}, A. and {Ulla}, A. and {Utrilla}, E. and {van Leeuwen}, M. and {van Reeven}, W. and {Abbas}, U. and {Abreu Aramburu}, A. and {Accart}, S. and {Aerts}, C. and {Aguado}, J.~J. and {Ajaj}, M. and {Altavilla}, G. and {{\'A}lvarez}, M.~A. and {{\'A}lvarez Cid-Fuentes}, J. and {Alves}, J. and {Anderson}, R.~I. and {Anglada Varela}, E. and {Antoja}, T. and {Audard}, M. and {Baines}, D. and {Baker}, S.~G. and {Balaguer-N{\'u}{\~n}ez}, L. and {Balbinot}, E. and {Balog}, Z. and {Barache}, C. and {Barbato}, D. and {Barros}, M. and {Barstow}, M.~A. and {Bartolom{\'e}}, S. and {Bassilana}, J.-L. and {Bauchet}, N. and {Baudesson-Stella}, A. and {Becciani}, U. and {Bellazzini}, M. and {Bernet}, M. and {Bertone}, S. and {Bianchi}, L. and {Blanco-Cuaresma}, S. and {Boch}, T. and {Bossini}, D. and {Bouquillon}, S. and {Bramante}, L. and {Breedt}, E. and {Bressan}, A. and {Brouillet}, N. and {Bucciarelli}, B. and {Burlacu}, A. and {Busonero}, D. and {Butkevich}, A.~G. and {Buzzi}, R. and {Caffau}, E. and {Cancelliere}, R. and {C{\'a}novas}, H. and {Cantat-Gaudin}, T. and {Carballo}, R. and {Carlucci}, T. and {Carnerero}, M.~I. and {Carrasco}, J.~M. and {Casamiquela}, L. and {Castellani}, M. and {Castro-Ginard}, A. and {Castro Sampol}, P. and {Chaoul}, L. and {Charlot}, P. and {Chemin}, L. and {Chiavassa}, A. and {Comoretto}, G. and {Cooper}, W.~J. and {Cornez}, T. and {Cowell}, S. and {Crifo}, F. and {Crosta}, M.},
        title = "{Gaia Early Data Release 3. Acceleration of the Solar System from Gaia astrometry}",
      journal = {\aap},
         year = 2021,
        month = may,
       volume = {649},
          eid = {A9},
        pages = {A9},
          doi = {10.1051/0004-6361/202039734},
archivePrefix = {arXiv},
       eprint = {2012.02036},
 primaryClass = {astro-ph.GA},
       adsurl = {https://ui.adsabs.harvard.edu/abs/2021A&A...649A...9G}
}

@ARTICLE{2012A&A...547A..59M,
       author = {{Mignard}, F. and {Klioner}, S.},
        title = "{Analysis of astrometric catalogues with vector spherical harmonics}",
      journal = {\aap},
         year = 2012,
        month = nov,
       volume = {547},
          eid = {A59},
        pages = {A59},
          doi = {10.1051/0004-6361/201219927},
archivePrefix = {arXiv},
       eprint = {1207.0025},
 primaryClass = {astro-ph.IM},
       adsurl = {https://ui.adsabs.harvard.edu/abs/2012A&A...547A..59M}
}

@ARTICLE{2024PhRvD.110f3547I,
       author = {{Inomata}, Keisuke and {Kamionkowski}, Marc and {Toral}, Celia M. and {Taylor}, Stephen R.},
        title = "{Overlap reduction functions for pulsar timing arrays and astrometry}",
      journal = {\prd},
         year = 2024,
        month = sep,
       volume = {110},
       number = {6},
          eid = {063547},
        pages = {063547},
          doi = {10.1103/PhysRevD.110.063547},
archivePrefix = {arXiv},
       eprint = {2406.00096},
 primaryClass = {astro-ph.CO},
       adsurl = {https://ui.adsabs.harvard.edu/abs/2024PhRvD.110f3547I}
}

@article{Titov_2011,
   title={VLBI measurement of the secular aberration drift},
   volume={529},
   ISSN={1432-0746},
   url={http://dx.doi.org/10.1051/0004-6361/201015718},
   DOI={10.1051/0004-6361/201015718},
   journal={Astronomy I\& Astrophysics},
   publisher={EDP Sciences},
   author={Titov, O. and Lambert, S. B. and Gontier, A.-M.},
   year={2011},
   month=Apr, pages={A91} }

@ARTICLE{2018ApJ...861..113D,
       author = {{Darling}, Jeremy and {Truebenbach}, Alexandra E. and {Paine}, Jennie},
        title = "{Astrometric Limits on the Stochastic Gravitational Wave Background}",
      journal = {\apj},
         year = 2018,
        month = jul,
       volume = {861},
       number = {2},
          eid = {113},
        pages = {113},
          doi = {10.3847/1538-4357/aac772},
archivePrefix = {arXiv},
       eprint = {1804.06986},
 primaryClass = {astro-ph.IM},
       adsurl = {https://ui.adsabs.harvard.edu/abs/2018ApJ...861..113D}
}

@ARTICLE{2023MNRAS.524.3609J,
       author = {{Jaraba}, Santiago and {Garc{\'\i}a-Bellido}, Juan and {Kuroyanagi}, Sachiko and {Ferraiuolo}, Sarah and {Braglia}, Matteo},
        title = "{Stochastic gravitational wave background constraints from Gaia DR3 astrometry}",
      journal = {\mnras},
         year = 2023,
        month = sep,
       volume = {524},
       number = {3},
        pages = {3609-3622},
          doi = {10.1093/mnras/stad2141},
archivePrefix = {arXiv},
       eprint = {2304.06350},
 primaryClass = {astro-ph.CO},
       adsurl = {https://ui.adsabs.harvard.edu/abs/2023MNRAS.524.3609J}
}

@ARTICLE{2017PhRvD..96j4030C,
       author = {{Crosta}, Mariateresa and {Geralico}, Andrea and {Lattanzi}, Mario G. and {Vecchiato}, Alberto},
        title = "{General relativistic observable for gravitational astrometry in the context of the Gaia mission and beyond}",
      journal = {\prd},
         year = 2017,
        month = nov,
       volume = {96},
       number = {10},
          eid = {104030},
        pages = {104030},
          doi = {10.1103/PhysRevD.96.104030},
       adsurl = {https://ui.adsabs.harvard.edu/abs/2017PhRvD..96j4030C}
}

@ARTICLE{1916SPAW.......688E,
       author = {{Einstein}, Albert},
        title = "{N{\"a}herungsweise Integration der Feldgleichungen der Gravitation}",
      journal = {Sitzungsberichte der K{\"o}niglich Preussischen Akademie der Wissenschaften},
         year = 1916,
        month = jan,
        pages = {688-696},
       adsurl = {https://ui.adsabs.harvard.edu/abs/1916SPAW.......688E}
}

@ARTICLE{1918SPAW.......154E,
       author = {{Einstein}, Albert},
        title = "{{\"U}ber Gravitationswellen}",
      journal = {Sitzungsberichte der K{\"o}niglich Preussischen Akademie der Wissenschaften},
         year = 1918,
        month = jan,
        pages = {154-167},
       adsurl = {https://ui.adsabs.harvard.edu/abs/1918SPAW.......154E}
}

@article{Eddington:1922ds,
    author = "Eddington, Arthur Stanley",
    title = "{The propagation of gravitational waves}",
    doi = "10.1098/rspa.1922.0085",
    journal = "Proc. Roy. Soc. Lond. A",
    volume = "102",
    pages = "268--282",
    year = "1922"
}

@ARTICLE{1975ApJ...195L..51H,
       author = {{Hulse}, R.~A. and {Taylor}, J.~H.},
        title = "{Discovery of a pulsar in a binary system.}",
      journal = {\apjl},
         year = 1975,
        month = jan,
       volume = {195},
        pages = {L51-L53},
          doi = {10.1086/181708},
       adsurl = {https://ui.adsabs.harvard.edu/abs/1975ApJ...195L..51H}
}

@article{LIGOScientific:2016aoc,
    author = "Abbott, B. P. and others",
    collaboration = "LIGO Scientific, Virgo",
    title = "{Observation of Gravitational Waves from a Binary Black Hole Merger}",
    eprint = "1602.03837",
    archivePrefix = "arXiv",
    primaryClass = "gr-qc",
    reportNumber = "LIGO-P150914",
    doi = "10.1103/PhysRevLett.116.061102",
    journal = "Phys. Rev. Lett.",
    volume = "116",
    number = "6",
    pages = "061102",
    year = "2016"
}

@article{LIGOScientific:2014pky,
    author = "Aasi, J. and others",
    collaboration = "LIGO Scientific",
    title = "{Advanced LIGO}",
    eprint = "1411.4547",
    archivePrefix = "arXiv",
    primaryClass = "gr-qc",
    doi = "10.1088/0264-9381/32/7/074001",
    journal = "Class. Quant. Grav.",
    volume = "32",
    pages = "074001",
    year = "2015"
}

@ARTICLE{1983ApJ...265L..39H,
       author = {{Hellings}, R.~W. and {Downs}, G.~S.},
        title = "{Upper limits on the isotropic gravitational radiation background from pulsar timing analysis.}",
      journal = {\apjl},
         year = 1983,
        month = feb,
       volume = {265},
        pages = {L39-L42},
          doi = {10.1086/183954},
       adsurl = {https://ui.adsabs.harvard.edu/abs/1983ApJ...265L..39H}
}

@article{Cowperthwaite:2017dyu,
    author = "Cowperthwaite, P. S. and others",
    title = "{The Electromagnetic Counterpart of the Binary Neutron Star Merger LIGO/Virgo GW170817. II. UV, Optical, and Near-infrared Light Curves and Comparison to Kilonova Models}",
    eprint = "1710.05840",
    archivePrefix = "arXiv",
    primaryClass = "astro-ph.HE",
    reportNumber = "FERMILAB-PUB-17-470-A-AE-CD-PPD",
    doi = "10.3847/2041-8213/aa8fc7",
    journal = "Astrophys. J. Lett.",
    volume = "848",
    number = "2",
    pages = "L17",
    year = "2017"
}

@article{VIRGO:2014yos,
    author = "Acernese, F. and others",
    collaboration = "VIRGO",
    title = "{Advanced Virgo: a second-generation interferometric gravitational wave detector}",
    eprint = "1408.3978",
    archivePrefix = "arXiv",
    primaryClass = "gr-qc",
    doi = "10.1088/0264-9381/32/2/024001",
    journal = "Class. Quant. Grav.",
    volume = "32",
    number = "2",
    pages = "024001",
    year = "2015"
}

@article{KAGRA:2018plz,
    author = "Akutsu, T. and others",
    collaboration = "KAGRA",
    title = "{KAGRA: 2.5 Generation Interferometric Gravitational Wave Detector}",
    eprint = "1811.08079",
    archivePrefix = "arXiv",
    primaryClass = "gr-qc",
    reportNumber = "JGW-P1809243",
    doi = "10.1038/s41550-018-0658-y",
    journal = "Nature Astron.",
    volume = "3",
    number = "1",
    pages = "35--40",
    year = "2019"
}

@article{Krause:2025gkq,
    author = "Krause, Martin G. H. and others",
    title = "{Evidence for Supermassive Black Hole Binaries}",
    eprint = "2510.07534",
    archivePrefix = "arXiv",
    primaryClass = "astro-ph.HE",
    month = "10",
    year = "2025"
}

@article{Wang:2020hfh,
    author = "Wang, Yan and Mohanty, Soumya D. and Cao, Zhoujian",
    title = "{Extending the frequency reach of pulsar timing array based gravitational wave search without high cadence observations}",
    eprint = "2012.04261",
    archivePrefix = "arXiv",
    primaryClass = "astro-ph.HE",
    doi = "10.3847/2041-8213/abd9bd",
    journal = "Astrophys. J. Lett.",
    volume = "907",
    number = "2",
    pages = "L43",
    year = "2021"
}

@article{LISA:2024hlh,
    author = "Colpi, Monica and others",
    collaboration = "LISA",
    title = "{LISA Definition Study Report}",
    eprint = "2402.07571",
    archivePrefix = "arXiv",
    primaryClass = "astro-ph.CO",
    month = "2",
    year = "2024"
}

@article{Darling:2024myz,
    author = "Darling, Jeremy",
    title = "{A New Approach to the Low-frequency Stochastic Gravitational-wave Background: Constraints from Quasars and the Astrometric Hellings{\textendash}Downs Curve}",
    eprint = "2412.08605",
    archivePrefix = "arXiv",
    primaryClass = "astro-ph.CO",
    doi = "10.3847/2041-8213/adbf0d",
    journal = "Astrophys. J. Lett.",
    volume = "982",
    number = "2",
    pages = "L46",
    year = "2025"
}

@ARTICLE{2020ApJ...893..112V,
       author = {{Vallisneri}, M. and {Taylor}, S.~R. and {Simon}, J. and {Folkner}, W.~M. and {Park}, R.~S. and {Cutler}, C. and {Ellis}, J.~A. and {Lazio}, T.~J.~W. and {Vigeland}, S.~J. and {Aggarwal}, K. and {Arzoumanian}, Z. and {Baker}, P.~T. and {Brazier}, A. and {Brook}, P.~R. and {Burke-Spolaor}, S. and {Chatterjee}, S. and {Cordes}, J.~M. and {Cornish}, N.~J. and {Crawford}, F. and {Cromartie}, H.~T. and {Crowter}, K. and {DeCesar}, M. and {Demorest}, P.~B. and {Dolch}, T. and {Ferdman}, R.~D. and {Ferrara}, E.~C. and {Fonseca}, E. and {Garver-Daniels}, N. and {Gentile}, P. and {Good}, D. and {Hazboun}, J.~S. and {Holgado}, A.~M. and {Huerta}, E.~A. and {Islo}, K. and {Jennings}, R. and {Jones}, G. and {Jones}, M.~L. and {Kaplan}, D.~L. and {Kelley}, L.~Z. and {Key}, J.~S. and {Lam}, M.~T. and {Levin}, L. and {Lorimer}, D.~R. and {Luo}, J. and {Lynch}, R.~S. and {Madison}, D.~R. and {McLaughlin}, M.~A. and {McWilliams}, S.~T. and {Mingarelli}, C.~M.~F. and {Ng}, C. and {Nice}, D.~J. and {Pennucci}, T.~T. and {Pol}, N.~S. and {Ransom}, S.~M. and {Ray}, P.~S. and {Siemens}, X. and {Spiewak}, R. and {Stairs}, I.~H. and {Stinebring}, D.~R. and {Stovall}, K. and {Swiggum}, J.~K. and {van Haasteren}, R. and {Witt}, C.~A. and {Zhu}, W.~W.},
        title = "{Modeling the Uncertainties of Solar System Ephemerides for Robust Gravitational-wave Searches with Pulsar-timing Arrays}",
      journal = {\apj},
         year = 2020,
        month = apr,
       volume = {893},
       number = {2},
          eid = {112},
        pages = {112},
          doi = {10.3847/1538-4357/ab7b67},
archivePrefix = {arXiv},
       eprint = {2001.00595},
 primaryClass = {astro-ph.HE},
       adsurl = {https://ui.adsabs.harvard.edu/abs/2020ApJ...893..112V}
}

@article{Gwinn_1997,
doi = {10.1086/304424},
url = {https://doi.org/10.1086/304424},
year = {1997},
month = {aug},
publisher = {},
volume = {485},
number = {1},
pages = {87},
author = {Gwinn, Carl R. and Eubanks, T. Marshall and Pyne, Ted and Birkinshaw, Mark and Matsakis, Demetrios N.},
title = {Quasar Proper Motions and Low-Frequency Gravitational Waves},
journal = {The Astrophysical Journal}
}

@ARTICLE{2019PhRvD.100j4028H,
       author = {{Hazboun}, Jeffrey S. and {Romano}, Joseph D. and {Smith}, Tristan L.},
        title = "{Realistic sensitivity curves for pulsar timing arrays}",
      journal = {\prd},
         year = 2019,
        month = nov,
       volume = {100},
       number = {10},
          eid = {104028},
        pages = {104028},
          doi = {10.1103/PhysRevD.100.104028},
archivePrefix = {arXiv},
       eprint = {1907.04341},
 primaryClass = {gr-qc},
       adsurl = {https://ui.adsabs.harvard.edu/abs/2019PhRvD.100j4028H}
}

@article{Ma_1998,
doi = {10.1086/300408},
url = {https://doi.org/10.1086/300408},
year = {1998},
month = {jul},
publisher = {},
volume = {116},
number = {1},
pages = {516},
author = {Ma, C. and Arias, E. F. and Eubanks, T. M. and Fey, A. L. and Gontier, A.-M. and Jacobs, C. S. and Sovers, O. J. and Archinal, B. A. and Charlot, P.},
title = {The International Celestial Reference Frame as Realized by Very
Long Baseline Interferometry},
journal = {The Astronomical Journal}
}

@ARTICLE{2012A&A...538A..78L,
       author = {{Lindegren}, L. and {Lammers}, U. and {Hobbs}, D. and {O'Mullane}, W. and {Bastian}, U. and {Hern{\'a}ndez}, J.},
        title = "{The astrometric core solution for the Gaia mission. Overview of models, algorithms, and software implementation}",
      journal = {\aap},
         year = 2012,
        month = feb,
       volume = {538},
          eid = {A78},
        pages = {A78},
          doi = {10.1051/0004-6361/201117905},
archivePrefix = {arXiv},
       eprint = {1112.4139},
 primaryClass = {astro-ph.IM},
       adsurl = {https://ui.adsabs.harvard.edu/abs/2012A&A...538A..78L}
}

@INPROCEEDINGS{2024SPIE13092E..0SS,
       author = {{Schlieder}, Joshua E. and {Barclay}, Thomas and {Barnes}, Amethyst and {Bray}, Evan and {Choi}, Ami and {Cromey}, Benjamin and {Delker}, Thomas and {Finch}, Timothy and {Frater}, Eric H. and {Hill}, Robert J. and {Kruk}, Jeffrey and {Lasco}, Jeffrey and {Louie}, Dana R. and {Malhotra}, Sangeeta and {McEnery}, Julie E. and {Mosby}, Gregory and {Paine}, Jennie and {Perkins}, Jeremy S. and {Rauscher}, Bernard J. and {Rhoads}, James E. and {Rizzo}, Maxime and {Sabatke}, Derek and {Schweickart}, Rusty and {Shukis}, Diana and {Switzer}, Eric R. and {Wollack}, Edward J. and {Zellem}, Robert T. and {Zimmerman}, Neil T.},
        title = "{Survey science with the Nancy Grace Roman Space Telescope Wide Field Instrument}",
    booktitle = {Space Telescopes and Instrumentation 2024: Optical, Infrared, and Millimeter Wave},
         year = 2024,
       editor = {{Coyle}, Laura E. and {Matsuura}, Shuji and {Perrin}, Marshall D.},
       series = {Society of Photo-Optical Instrumentation Engineers (SPIE) Conference Series},
       volume = {13092},
        month = aug,
          eid = {130920S},
        pages = {130920S},
          doi = {10.1117/12.3020622},
       adsurl = {https://ui.adsabs.harvard.edu/abs/2024SPIE13092E..0SS}
}

@article{GRAVITY:2018ofz,
    author = "Abuter, R. and others",
    collaboration = "GRAVITY",
    title = "{Detection of the gravitational redshift in the orbit of the star S2 near the Galactic centre massive black hole}",
    eprint = "1807.09409",
    archivePrefix = "arXiv",
    primaryClass = "astro-ph.GA",
    doi = "10.1051/0004-6361/201833718",
    journal = "Astron. Astrophys.",
    volume = "615",
    pages = "L15",
    year = "2018"
}

@article{GRAVITY:2020gka,
    author = "Abuter, R. and others",
    collaboration = "GRAVITY",
    title = "{Detection of the Schwarzschild precession in the orbit of the star S2 near the Galactic centre massive black hole}",
    eprint = "2004.07187",
    archivePrefix = "arXiv",
    primaryClass = "astro-ph.GA",
    doi = "10.1051/0004-6361/202037813",
    journal = "Astron. Astrophys.",
    volume = "636",
    pages = "L5",
    year = "2020"
}

@ARTICLE{2022ApJ...930L..12E,
       author = {{Event Horizon Telescope Collaboration} and {Akiyama}, Kazunori and {Alberdi}, Antxon and {Alef}, Walter and {Algaba}, Juan Carlos and {Anantua}, Richard and {Asada}, Keiichi and {Azulay}, Rebecca and {Bach}, Uwe and {Baczko}, Anne-Kathrin and {Ball}, David and {Balokovi{\'c}}, Mislav and {Barrett}, John and {Baub{\"o}ck}, Michi and {Benson}, Bradford A. and {Bintley}, Dan and {Blackburn}, Lindy and {Blundell}, Raymond and {Bouman}, Katherine L. and {Bower}, Geoffrey C. and {Boyce}, Hope and {Bremer}, Michael and {Brinkerink}, Christiaan D. and {Brissenden}, Roger and {Britzen}, Silke and {Broderick}, Avery E. and {Broguiere}, Dominique and {Bronzwaer}, Thomas and {Bustamante}, Sandra and {Byun}, Do-Young and {Carlstrom}, John E. and {Ceccobello}, Chiara and {Chael}, Andrew and {Chan}, Chi-kwan and {Chatterjee}, Koushik and {Chatterjee}, Shami and {Chen}, Ming-Tang and {Chen}, Yongjun and {Cheng}, Xiaopeng and {Cho}, Ilje and {Christian}, Pierre and {Conroy}, Nicholas S. and {Conway}, John E. and {Cordes}, James M. and {Crawford}, Thomas M. and {Crew}, Geoffrey B. and {Cruz-Osorio}, Alejandro and {Cui}, Yuzhu and {Davelaar}, Jordy and {De Laurentis}, Mariafelicia and {Deane}, Roger and {Dempsey}, Jessica and {Desvignes}, Gregory and {Dexter}, Jason and {Dhruv}, Vedant and {Doeleman}, Sheperd S. and {Dougal}, Sean and {Dzib}, Sergio A. and {Eatough}, Ralph P. and {Emami}, Razieh and {Falcke}, Heino and {Farah}, Joseph and {Fish}, Vincent L. and {Fomalont}, Ed and {Ford}, H. Alyson and {Fraga-Encinas}, Raquel and {Freeman}, William T. and {Friberg}, Per and {Fromm}, Christian M. and {Fuentes}, Antonio and {Galison}, Peter and {Gammie}, Charles F. and {Garc{\'\i}a}, Roberto and {Gentaz}, Olivier and {Georgiev}, Boris and {Goddi}, Ciriaco and {Gold}, Roman and {G{\'o}mez-Ruiz}, Arturo I. and {G{\'o}mez}, Jos{\'e} L. and {Gu}, Minfeng and {Gurwell}, Mark and {Hada}, Kazuhiro and {Haggard}, Daryl and {Haworth}, Kari and {Hecht}, Michael H. and {Hesper}, Ronald and {Heumann}, Dirk and {Ho}, Luis C. and {Ho}, Paul and {Honma}, Mareki and {Huang}, Chih-Wei L. and {Huang}, Lei and {Hughes}, David H. and {Ikeda}, Shiro and {Impellizzeri}, C.~M. Violette and {Inoue}, Makoto and {Issaoun}, Sara and {James}, David J. and {Jannuzi}, Buell T. and {Janssen}, Michael and {Jeter}, Britton and {Jiang}, Wu and {Jim{\'e}nez-Rosales}, Alejandra and {Johnson}, Michael D. and {Jorstad}, Svetlana and {Joshi}, Abhishek V. and {Jung}, Taehyun and {Karami}, Mansour and {Karuppusamy}, Ramesh and {Kawashima}, Tomohisa and {Keating}, Garrett K. and {Kettenis}, Mark and {Kim}, Dong-Jin and {Kim}, Jae-Young and {Kim}, Jongsoo and {Kim}, Junhan and {Kino}, Motoki and {Koay}, Jun Yi and {Kocherlakota}, Prashant and {Kofuji}, Yutaro and {Koch}, Patrick M. and {Koyama}, Shoko and {Kramer}, Carsten and {Kramer}, Michael and {Krichbaum}, Thomas P. and {Kuo}, Cheng-Yu and {Bella}, Noemi La and {Lauer}, Tod R. and {Lee}, Daeyoung and {Lee}, Sang-Sung and {Leung}, Po Kin and {Levis}, Aviad and {Li}, Zhiyuan and {Lico}, Rocco and {Lindahl}, Greg and {Lindqvist}, Michael and {Lisakov}, Mikhail and {Liu}, Jun and {Liu}, Kuo and {Liuzzo}, Elisabetta and {Lo}, Wen-Ping and {Lobanov}, Andrei P. and {Loinard}, Laurent and {Lonsdale}, Colin J. and {Lu}, Ru-Sen and {Mao}, Jirong and {Marchili}, Nicola and {Markoff}, Sera and {Marrone}, Daniel P. and {Marscher}, Alan P. and {Mart{\'\i}-Vidal}, Iv{\'a}n and {Matsushita}, Satoki and {Matthews}, Lynn D. and {Medeiros}, Lia and {Menten}, Karl M. and {Michalik}, Daniel and {Mizuno}, Izumi and {Mizuno}, Yosuke and {Moran}, James M. and {Moriyama}, Kotaro and {Moscibrodzka}, Monika and {M{\"u}ller}, Cornelia and {Mus}, Alejandro and {Musoke}, Gibwa and {Myserlis}, Ioannis and {Nadolski}, Andrew and {Nagai}, Hiroshi and {Nagar}, Neil M. and {Nakamura}, Masanori and {Narayan}, Ramesh and {Narayanan}, Gopal and {Natarajan}, Iniyan and {Nathanail}, Antonios and {Fuentes}, Santiago Navarro and {Neilsen}, Joey and {Neri}, Roberto and {Ni}, Chunchong and {Noutsos}, Aristeidis and {Nowak}, Michael A. and {Oh}, Junghwan and {Okino}, Hiroki and {Olivares}, H{\'e}ctor and {Ortiz-Le{\'o}n}, Gisela N. and {Oyama}, Tomoaki and {{\"O}zel}, Feryal and {Palumbo}, Daniel C.~M. and {Paraschos}, Georgios Filippos and {Park}, Jongho and {Parsons}, Harriet and {Patel}, Nimesh and {Pen}, Ue-Li and {Pesce}, Dominic W. and {Pi{\'e}tu}, Vincent and {Plambeck}, Richard and {PopStefanija}, Aleksandar and {Porth}, Oliver and {P{\"o}tzl}, Felix M. and {Prather}, Cora and {Preciado-L{\'o}pez}, Jorge A. and {Psaltis}, Dimitrios},
        title = "{First Sagittarius A* Event Horizon Telescope Results. I. The Shadow of the Supermassive Black Hole in the Center of the Milky Way}",
      journal = {\apjl},
         year = 2022,
        month = may,
       volume = {930},
       number = {2},
          eid = {L12},
        pages = {L12},
          doi = {10.3847/2041-8213/ac6674},
archivePrefix = {arXiv},
       eprint = {2311.08680},
 primaryClass = {astro-ph.HE},
       adsurl = {https://ui.adsabs.harvard.edu/abs/2022ApJ...930L..12E}
}

@ARTICLE{1995ARA&A..33..581K,
       author = {{Kormendy}, John and {Richstone}, Douglas},
        title = "{Inward Bound---The Search For Supermassive Black Holes In Galactic Nuclei}",
      journal = {\araa},
         year = 1995,
        month = jan,
       volume = {33},
        pages = {581},
          doi = {10.1146/annurev.aa.33.090195.003053},
       adsurl = {https://ui.adsabs.harvard.edu/abs/1995ARA&A..33..581K}
}

@article{Kormendy:2013dxa,
    author = "Kormendy, John and Ho, Luis C.",
    title = "{Coevolution (Or Not) of Supermassive Black Holes and Host Galaxies}",
    eprint = "1304.7762",
    archivePrefix = "arXiv",
    primaryClass = "astro-ph.CO",
    doi = "10.1146/annurev-astro-082708-101811",
    journal = "Ann. Rev. Astron. Astrophys.",
    volume = "51",
    pages = "511--653",
    year = "2013"
}

@article{EPTA:2023fyk,
    author = "Antoniadis, J. and others",
    collaboration = "EPTA, InPTA",
    title = "{The second data release from the European Pulsar Timing Array - III. Search for gravitational wave signals}",
    eprint = "2306.16214",
    archivePrefix = "arXiv",
    primaryClass = "astro-ph.HE",
    doi = "10.1051/0004-6361/202346844",
    journal = "Astron. Astrophys.",
    volume = "678",
    pages = "A50",
    year = "2023"
}

@article{Reardon:2023gzh,
    author = "Reardon, Daniel J. and others",
    title = "{Search for an Isotropic Gravitational-wave Background with the Parkes Pulsar Timing Array}",
    eprint = "2306.16215",
    archivePrefix = "arXiv",
    primaryClass = "astro-ph.HE",
    doi = "10.3847/2041-8213/acdd02",
    journal = "Astrophys. J. Lett.",
    volume = "951",
    number = "1",
    pages = "L6",
    year = "2023"
}

@article{Xu:2023wog,
    author = "Xu, Heng and others",
    title = "{Searching for the Nano-Hertz Stochastic Gravitational Wave Background with the Chinese Pulsar Timing Array Data Release I}",
    eprint = "2306.16216",
    archivePrefix = "arXiv",
    primaryClass = "astro-ph.HE",
    doi = "10.1088/1674-4527/acdfa5",
    journal = "Res. Astron. Astrophys.",
    volume = "23",
    number = "7",
    pages = "075024",
    year = "2023"
}

@article{Miles:2024seg,
    author = "Miles, Matthew T. and others",
    title = "{The MeerKAT Pulsar Timing Array: the first search for gravitational waves with the MeerKAT radio telescope}",
    eprint = "2412.01153",
    archivePrefix = "arXiv",
    primaryClass = "astro-ph.HE",
    doi = "10.1093/mnras/stae2571",
    journal = "Mon. Not. Roy. Astron. Soc.",
    volume = "536",
    number = "2",
    pages = "1489--1500",
    year = "2024"
}

@article{borucki2016kepler,
  title={KEPLER Mission: development and overview},
  author={Borucki, William J},
  journal={Reports on Progress in Physics},
  volume={79},
  number={3},
  pages={036901},
  year={2016},
  publisher={IOP Publishing}
}

@ARTICLE{2005ApJ...622..759G,
       author = {{G{\'o}rski}, K.~M. and {Hivon}, E. and {Banday}, A.~J. and {Wandelt}, B.~D. and {Hansen}, F.~K. and {Reinecke}, M. and {Bartelmann}, M.},
        title = "{HEALPix: A Framework for High-Resolution Discretization and Fast Analysis of Data Distributed on the Sphere}",
      journal = {\apj},
         year = 2005,
        month = apr,
       volume = {622},
       number = {2},
        pages = {759-771},
          doi = {10.1086/427976},
archivePrefix = {arXiv},
       eprint = {astro-ph/0409513},
 primaryClass = {astro-ph},
       adsurl = {https://scixplorer.org/abs/2005ApJ...622..759G}
}

@ARTICLE{2026arXiv261126961S,
       author = {{Salvo-Guajardo}, C. and {Calamida}, A. and {Johnson}, C.~I. and {Dall'Ora}, M. and {Zoccali}, M. and {Luna}, A. and {Gholami}, M. and {Olivares Carvajal}, J. and {Brown}, T.~M. and {Saha}, A. and et al.},
        title = "{High-precision proper motions toward the Galactic bulge Baade's window from a decade of DECam observations}",
      journal = {arXiv e-prints},
         year = 2026,
        month = nov,
          eid = {arXiv:2611.26961},
        pages = {arXiv:2611.26961},
          doi = {10.48550/arXiv.2611.26961},
archivePrefix = {arXiv},
       eprint = {2611.26961},
 primaryClass = {astro-ph.GA},
       adsurl = {https://scixplorer.org/abs/2026arXiv261126961S}
}

@article{Boddy:2026ykn,
    author = "Boddy, Kimberly K. and Hazboun, Jeffrey S. and Pardo, Kris",
    title = "{Optimal Statistic for a Stochastic Gravitational Wave Background using Pulsar-Timing--Astrometry Cross Correlations}",
    eprint = "2611.31196",
    archivePrefix = "arXiv",
    primaryClass = "gr-qc",
    month = "11",
    year = "2026"
}

@article{8k1p-pzcg,
  title = {Astrometry meets pulsar timing arrays: Synergies for gravitational wave detection},
  author = {Jim{\'e}nez Cruz, N. M. and Malhotra, Ameek and Tasinato, Gianmassimo and Zavala, Ivonne},
  journal = {Phys. Rev. D},
  volume = {112},
  issue = {8},
  pages = {083558},
  numpages = {22},
  year = {2025},
  month = {Oct},
  publisher = {American Physical Society},
  doi = {10.1103/8k1p-pzcg},
  url = {https://link.aps.org/doi/10.1103/8k1p-pzcg}
}

@article{Zhou:2026btr,
    author = "Zhou, Kun and Li, Jin",
    title = "{Full analytic expressions of overlap reduction functions for anisotropies of the stochastic gravitational-wave background with pulsar timing arrays}",
    eprint = "2608.07095",
    archivePrefix = "arXiv",
    primaryClass = "gr-qc",
    doi = "10.1103/34y2-pn7d",
    journal = "Phys. Rev. D",
    volume = "114",
    number = "4",
    pages = "044003",
    year = "2026"
}

@article{Zhang:2026vsm,
    author = "Zhang, Benjamin and Pardo, Kris and B{\'e}csy, Bence",
    title = "{A compact time-domain reduced order quadrature for gravitational wave inspirals with non-stationary noise}",
    eprint = "2609.14130",
    archivePrefix = "arXiv",
    primaryClass = "astro-ph.IM",
    month = "9",
    year = "2026"
}

@article{Pyne:1995iy,
    author = "Pyne, Ted and Gwinn, Carl R. and Birkinshaw, Mark and Eubanks, T. Marshall and Matsakis, Demetrios N.",
    title = "{Gravitational radiation and very long baseline interferometry}",
    eprint = "astro-ph/9507030",
    archivePrefix = "arXiv",
    doi = "10.1086/177443",
    journal = "Astrophys. J.",
    volume = "465",
    pages = "566--577",
    year = "1996"
}

@article{Roy:2026uxq,
    author = "Roy, Sreeta and Kalita, Surajit and Bulik, Tomasz and Gondek-Rosi{\'n}ska, Dorota",
    title = "{Binary White Dwarfs as Gravitational Wave Sources for LISA}",
    eprint = "2607.17787",
    archivePrefix = "arXiv",
    primaryClass = "astro-ph.SR",
    month = "7",
    year = "2026"
}

@article{Gair:2017ynp,
    author = "Gair, Jonathan R. and Babak, Stanislav and Sesana, Alberto and Amaro-Seoane, Pau and Barausse, Enrico and Berry, Christopher P. L. and Berti, Emanuele and Sopuerta, Carlos",
    editor = "Giardini, Domencio and Jetzer, Philippe",
    title = "{Prospects for observing extreme-mass-ratio inspirals with LISA}",
    eprint = "1704.00009",
    archivePrefix = "arXiv",
    primaryClass = "astro-ph.GA",
    doi = "10.1088/1742-6596/840/1/012021",
    journal = "J. Phys. Conf. Ser.",
    volume = "840",
    number = "1",
    pages = "012021",
    year = "2017"
}

@article{Hogan:2006va,
    author = "Hogan, Craig J.",
    editor = "Merkowitz, Stephen M. and Livas, Jeffrey C.",
    title = "{Gravitational Wave Sources from New Physics}",
    eprint = "astro-ph/0608567",
    archivePrefix = "arXiv",
    doi = "10.1063/1.2405019",
    journal = "AIP Conf. Proc.",
    volume = "873",
    number = "1",
    pages = "30--40",
    year = "2006"
}

@inproceedings{Hughes:2007xm,
    author = "Hughes, Scott A.",
    title = "{LISA sources and science}",
    booktitle = "{18th International Conference on General Relativity and Gravitation 7th Edoardo Amaldi Conference on Gravitational Waves}",
    eprint = "0711.0188",
    archivePrefix = "arXiv",
    primaryClass = "gr-qc",
    month = "11",
    year = "2007"
}

@ARTICLE{2016A&A...595A...1G,
       author = {{Gaia Collaboration} and {Prusti}, T. and {de Bruijne}, J.~H.~J. and {Brown}, A.~G.~A. and {Vallenari}, A. and {Babusiaux}, C. and {Bailer-Jones}, C.~A.~L. and {Bastian}, U. and {Biermann}, M. and {Evans}, D.~W. and et al.},
        title = "{The Gaia mission}",
      journal = {\aap},
         year = 2016,
        month = nov,
       volume = {595},
          eid = {A1},
        pages = {A1},
          doi = {10.1051/0004-6361/201629272},
archivePrefix = {arXiv},
       eprint = {1609.04153},
 primaryClass = {astro-ph.IM},
       adsurl = {https://scixplorer.org/abs/2016A&A...595A...1G}
}

@ARTICLE{2026arXiv261203167H,
       author = {{Hern{\'a}ndez}, J. and {Lindegren}, L. and {Klioner}, S. and {Bastian}, U. and {Bombrun}, A. and {Crowley}, C. and {Gerlach}, E. and {Ramos-Lerate}, M. and {Steidelm{\"u}ller}, H. and {Casta{\~n}eda}, J. and et al.},
        title = "{Gaia Data Release 4: The astrometric solution}",
      journal = {arXiv e-prints},
         year = 2026,
        month = dec,
          eid = {arXiv:2612.03167},
        pages = {arXiv:2612.03167},
archivePrefix = {arXiv},
       eprint = {2612.03167},
 primaryClass = {astro-ph.GA},
       adsurl = {https://scixplorer.org/abs/2026arXiv261203167H}
}

@article{Paine:2019vep,
    author = "Paine, Jennie and Darling, Jeremy and Graziani, Romain and Courtois, Helene M.",
    title = "{Secular Extragalactic Parallax: Measurement Methods and Predictions for Gaia}",
    eprint = "1912.11935",
    archivePrefix = "arXiv",
    primaryClass = "astro-ph.CO",
    doi = "10.3847/1538-4357/ab6f00",
    journal = "Astrophys. J.",
    volume = "890",
    pages = "146",
    year = "2020"
}

@article{Mihaylov:2018uqm,
    author = "Mihaylov, Deyan P. and Moore, Christopher J. and Gair, Jonathan R. and Lasenby, Anthony and Gilmore, Gerard",
    title = "{Astrometric Effects of Gravitational Wave Backgrounds with non-Einsteinian Polarizations}",
    eprint = "1804.00660",
    archivePrefix = "arXiv",
    primaryClass = "gr-qc",
    doi = "10.1103/PhysRevD.97.124058",
    journal = "Phys. Rev. D",
    volume = "97",
    number = "12",
    pages = "124058",
    year = "2018"
}

@article{Geyer:2026eck,
    author = "Geyer, Robin and Zschocke, Sven and Soffel, Michael and Klioner, Sergei and Lindegren, Lennart and Lammers, Uwe",
    title = "{Gravitational waves and small-field astrometry}",
    eprint = "2601.05754",
    archivePrefix = "arXiv",
    primaryClass = "gr-qc",
    doi = "10.1103/l59s-fz3z",
    journal = "Phys. Rev. D",
    volume = "113",
    number = "4",
    pages = "043021",
    year = "2026"
}

@misc{Roman_GBTDS,
howpublished = {\url{https://roman-docs.stsci.edu/roman-community-defined-surveys/galactic-bulge-time-domain-survey}},
year = "2025",
author = "RomanDocs",
note = {Last update: Nov 18, 2026}}

@misc{Roman_Touchstone_Fields,
howpublished = {\url{https://roman-docs.stsci.edu/roman-instruments/the-wide-field-instrument/wfi-characterization-activities/touchstone-fields}},
year = "2026",
author = "RomanDocs",
note = {Publication date: Nov 18, 2026}}

@misc{Roman_Calibration,
howpublished = {\url{https://roman-docs.stsci.edu/roman-instruments/the-wide-field-instrument/wfi-characterization-activities/on-orbit-calibration-plan/imaging-calibrations#ImagingCalibrations-RACal}},
year = "2026",
author = "RomanDocs",
note = {Publication date: Nov 18, 2026}}

@article{NANOGrav:2023hfp,
    author = "Agazie, Gabriella and others",
    collaboration = "NANOGrav",
    title = "{The NANOGrav 15 yr Data Set: Constraints on Supermassive Black Hole Binaries from the Gravitational-wave Background}",
    eprint = "2306.16220",
    archivePrefix = "arXiv",
    primaryClass = "astro-ph.HE",
    doi = "10.3847/2041-8213/ace18b",
    journal = "Astrophys. J. Lett.",
    volume = "952",
    number = "2",
    pages = "L37",
    year = "2023"
}

@article{rauer2025plato,
  title={The PLATO mission},
  author={Rauer, Heike and Aerts, Conny and Cabrera, Juan and Deleuil, Magali and Erikson, Anders and Gizon, Laurent and Goupil, Mariejo and Heras, Ana and Walloschek, Thomas and Lorenzo-Alvarez, Jose and others},
  journal={Experimental Astronomy},
  volume={59},
  number={3},
  pages={26},
  year={2025},
  publisher={Springer}
}

@INPROCEEDINGS{2024AAS...24421004D,
       author = {{Dressing}, Courtney and {Ansdell}, Megan and {Crooke}, Julie and {Feinberg}, Lee and {Mennesson}, Bertrand and {O'Meara}, John and {Pepper}, Joshua and {Roberge}, Aki and {Ziemer}, John and {Habitable Worlds Observatory Start},, Tag and et al.},
        title = "{The Habitable Worlds Observatory: Status, Plans, and Opportunities}",
    booktitle = {American Astronomical Society Meeting Abstracts \#244},
         year = 2024,
       series = {American Astronomical Society Meeting Abstracts},
       volume = {244},
        month = jun,
          eid = {210.04},
        pages = {210.04},
       adsurl = {https://scixplorer.org/abs/2024AAS...24421004D}
}

@ARTICLE{2019arXiv190205569A,
       author = {{Akeson}, Rachel and {Armus}, Lee and {Bachelet}, Etienne and {Bailey}, Vanessa and {Bartusek}, Lisa and {Bellini}, Andrea and {Benford}, Dominic and {Bennett}, David and {Bhattacharya}, Aparna and {Bohlin}, Ralph and et al.},
        title = "{The Wide Field Infrared Survey Telescope: 100 Hubbles for the 2020s}",
      journal = {arXiv e-prints},
         year = 2019,
        month = feb,
          eid = {arXiv:1902.05569},
        pages = {arXiv:1902.05569},
          doi = {10.48550/arXiv.1902.05569},
archivePrefix = {arXiv},
       eprint = {1902.05569},
 primaryClass = {astro-ph.IM},
       adsurl = {https://scixplorer.org/abs/2019arXiv190205569A}
}
\bibliographystyle{aasjournalv7}

\end{document}